\documentclass[12pt]{article}

\usepackage{tikz-feynman}
\tikzfeynmanset{compat=1.1.0}

\usepackage{amsmath,amssymb,amsfonts,amsthm,hyperref}
\usepackage{graphicx,multirow,caption,bbm,latexsym,epsfig}
\usepackage{cleveref,etoolbox,color,soul}
\usepackage{subcaption}
\usepackage{float}
\usepackage{pifont}
\usepackage[backend=biber,sorting=none,defernumbers=true,sortcites=false]{biblatex}
\usepackage{eso-pic}
\newcommand{\bs}{\begin{subequations}}
\newcommand{\es}{\end{subequations}}
\newcommand{\be}{\begin{equation}}
\newcommand{\ee}{\end{equation}}
\newcommand{\ba}{\begin{eqnarray}}
\newcommand{\ea}{\end{eqnarray}}

\newcommand{\half}{\tfrac{1}{2}}

\definecolor{KITgreen}{cmyk}{1,0,0.42,0.12}

\allowdisplaybreaks

\AddToShipoutPictureFG*{%
  \AtPageUpperLeft{%
    \hspace*{\dimexpr\paperwidth-6cm\relax}%
    \raisebox{-1cm}{%
      \parbox[t]{5cm}{%
        \raggedleft
        \small
        KA-TP-45-2026\\
      }%
    }%
  }%
}

\begin{document}

\title{
\LARGE 
Constraints of Top Quark Flavour-Changing Neutral Currents from Scalar and
Pseudoscalar Interactions
}

\author{
  \addtocounter{footnote}{2}
  P.~M.~Ferreira$^{(1,2)}$\thanks{\tt pmmferreira@fc.ul.pt}
,
  M.~M\"uhlleitner$^{(3)}$\thanks{\tt milada.muehlleitner@kit.edu},
  Maurice Sch\"u{\ss}ler$^{(3)}$\thanks{\tt maurice.schuessler@kit.edu}
  \\*[3mm]
  $^{(1)}\!$
  \small Instituto~Superior~de~Engenharia~de~Lisboa~---~ISEL,
  1959-007~Lisboa, Portugal
  \\[2mm]
  $^{(2)}\!$
  \small Centro~de~F\'\i sica~Te\'orica~e~Computacional,
  Faculdade~de~Ci\^encias, Universidade~de~Lisboa, \\
  \small Av.~Prof.~Gama~Pinto~2, 1649-003~Lisboa, Portugal
  \\[2mm]
  $^{(3)}\!$
  \small Institute for Theoretical Physics, Karlsruhe Institute of Technology,
 \\
  \small Wolfgang-Gaede-Str. 1, 76131 Karlsruhe, Germany
  \\*[2mm]
}

\date{\today}

\maketitle

\begin{abstract}
Flavor-changing neutral currents are highly suppressed in the Standard Model, but   
can be quite significant in more general models. 
While these processes for down-type quarks are strongly constrained experimentally, the same is not true for up-type quarks. In this
sector, and in particular in top-quark interactions, experimental data is much less restrictive on the possibility of 
flavour-violating interactions. 
In this work, we extend the Standard Model by an additional Higgs doublet and study the flavor-changing neutral currents of additional scalars, focusing on the top sector. Within this framework a scan of the possible parameter space is performed taking into account
theoretical and experimental constraints. In particular we study the possibility of extra scalar and pseudoscalar particles, heavier
than the SM-like  Higgs boson, having decays into a top quark plus another up-type quark. Such events can potentially have interesting experimental signatures 
at the LHC. We compute the signal rates for flavor-violating final states originating from gluon fusion into heavier scalar or pseudoscalar particles, and study their observability.
\end{abstract}

\section{Introduction}

The discovery of the Higgs boson in 2012 by the Large Hadron Collider (LHC) experiments ATLAS and CMS~\cite{ATLAS:2012yve,Chatrchyan:2012xdj}
was a milestone for the Standard Model (SM) of particle physics, since this was the last particle predicted in this theory that needed to be discovered.
In the years since, the LHC collaborations have done a remarkable job of measuring the Higgs interactions with increasing precision,
finding that the discovered 125 GeV scalar behaves in a manner that, within the current experimental uncertainties, it is
compatible with SM expectations~\cite{CMS:2022dwd,ATLAS:2022vkf}. Furthermore, both collaborations have undertaken a thorough 
search for extra scalars, predicted in Beyond the Standard Model (BSM) theories, thus far finding none. However, the current
LHC exclusion limits on BSM physics still leave a lot of room for, for instance, theories with extended scalar sectors. One
such model is the Two Higgs Doublet Model (2HDM), in which the field content of the SM is augmented by a second scalar $SU(2)$ 
doublet, thus enlarging the scalar spectrum of the model. The 2HDM was introduced in 1973 by T.D. Lee~\cite{Lee:1973iz}
to obtain CP violation from spontaneous symmetry breaking. The model has a rich phenomenology, predicting the
existence of three neutral scalars, which are  usually denoted $h$ and $H$, both CP-
even scalars, and $A$, a pseudoscalar, and a pair of charged Higgs bosons.  It is able to provide dark matter candidates and extra sources
of CP violation, both spontaneously and explicitly (see~\cite{Branco:2011iw} for a review). 

Although the fermion content of the 2HDM is (usually) taken to be the same as that of the Standard Model, there are considerable possible differences
in the phenomenology of the scalar-fermion interactions. For instance, while in the SM Yukawa interactions preserve 
the flavour of the fermions, within the 2HDM this is not necessarily so, and indeed it can only occur either from imposing 
an extra discrete symmetry on the model~\cite{Glashow:1976nt,Peccei:1977hh} or by forcing the proportionality of Yukawa matrices,
the so-called ``alignment model"~\cite{Pich:2009sp,Jung:2010ik,Jung:2010ab}. These models eliminate tree-level flavour-changing
neutral currents (FCNCs) mediated by scalars because these interactions are severely constrained by experimental data.
For example, scalar-mediated FCNCs can have large contributions to neutral kaon oscillation observables, such as
the mass difference between $K^0$ and $\bar{K}^0$, $\Delta m_K$, or the CP-violating phase $\epsilon_K$. Likewise, 
large scalar FCNCs contribute, within the most general 2HDM, to $B$ meson observables, such as $\Delta m_{B_d}$ and 
$\Delta m_{B_s}$, and many other observables~\cite{Branco:1999fs}. Indeed, if no such measures are taken,
{\em na\"{\i}ve} analysis would require the masses of the extra neutral scalars in the 2HDM to be of TeV order or
above, although in specific versions of the model there are cancellations between pseudoscalar and scalar contributions
which may lower these upper limits considerably~\cite{Nebot:2015wsa}. 

One observation to be made, though, is that these 
severe constraints on scalar mediated FCNCs arise from the down-quark sector. There are far less constraints for up-sector FCNCs. Regarding meson
oscillations involving up-type quarks, existing measurements on $D$ mesons
have large uncertainties~\cite{LHCb:2024hyb,ParticleDataGroup:2024cfk}, when compared with similar data with neutral mesons 
with down quarks: for comparison, the experimental uncertainties on $\Delta m_{B_s}$ are roughly 0.03\%, on $\Delta m_{B_d}$ 
about 0.4\% and on $\Delta m_{D}$ we have about 11\% uncertainty. 
Constraints from FCNC decays of the top, for example, $t\rightarrow uh$ 
or $t\rightarrow ch$, do exist, but end up not being too restrictive~\cite{ATLAS:2023ujo}, for two reasons: 
(a) as will be explained 
below, the closer the 125 GeV scalar , which we identify with $h$ in this contribution, behaves in a SM-like manner 
(the so-called {\em alignment limit}), the more its
FCNC interactions will be suppressed; and (b), FCNC decays of the top into extra neutral scalars, such as $t\rightarrow uH$
or $t\rightarrow cA$, are kinematically forbidden if these scalars are heavier than the top. As such, even if a given 2HDM
has FCNCs in the down sector which are very constrained, this still leaves open the possibility of sizable FCNCs in the up sector.  
Therefore, interesting decay channels become possible in models with FCNCs in the up sector, namely decays of 
heavy scalars or pseudoscalars into a single top quark and a lighter up quark. Such decays could provide a clear
experimental signature even for a hadronic machine like the LHC, and therefore be an effective tool for the discovery of new
spin-0 particles. This possibility has been studied; in particular, in~\cite{Altunkaynak_2015} the FCNC interactions 
of the heaviest scalars involving a single top quark were analysed for the LHC, see also~\cite{Hou:2019gpn}. We wish to generalise this work by considering
a larger scan of the 2HDM parameter space and studying how large these effects can be, and whether they could be detected at
the LHC via FCNC decays of the extra neutral scalars $H$ and $A$ into a single top quark.

This paper is organized as follows: in section~\ref{sec:Model} we review the basic formalism of the 2HDM and analyse in detail its
Yukawa sector, to fix notation specifically for the FCNC interactions of the different scalars. In section~\ref{sec:constraints}
we go through the  most relevant theoretical and experimental constraints on the 2HDM, with special emphasis
on existing restrictions on FCNC interactions of the top quark. We explain our work strategy in section~\ref{sec:work}, specifically
the computation of LHC production cross sections and the implementation of all constraints in our scan of the 2HDM parameter space,
using the \texttt{ScannerS} code. We also present the parameter intervals used in our scans and perform some early tests to verify the
quality of our coverage of the parameter space. In section~\ref{sec:res} we present our results for single-top production 
via FCNC interactions of heavy scalars at the LHC, discussing expected values for cross sections and the likelihood of its 
detection. We also show differential cross sections for this process for specific benchmarks and analyse their relevance
for future searches for this channel in section \ref{sec:ana}. We conclude in section~\ref{sec:conclusion}.

\section{The 2HDM and General FCNC Interactions in the Up Sector}
\label{sec:Model}

The 2HDM has two $SU(2)_L$ doublets, both with 
hypercharge $Y = 1$. The most general $SU(2)_L \times U(1)_Y$ scalar potential is given by
\ba
V &=& m_{11}^2\Phi_1^\dagger\Phi_1+m_{22}^2\Phi_2^\dagger\Phi_2
-[m_{12}^2\Phi_1^\dagger\Phi_2+{\rm h.c.}]+\nonumber\\[8pt]
&&\, \half \lambda_1(\Phi_1^\dagger\Phi_1)^2
+\half\lambda_2(\Phi_2^\dagger\Phi_2)^2
+\lambda_3(\Phi_1^\dagger\Phi_1)(\Phi_2^\dagger\Phi_2)
+\lambda_4(\Phi_1^\dagger\Phi_2)(\Phi_2^\dagger\Phi_1)
+\nonumber\\[8pt]
&&\,
\left\{\half\lambda_5(\Phi_1^\dagger\Phi_2)^2
+\big[\lambda_6(\Phi_1^\dagger\Phi_1)
+\lambda_7(\Phi_2^\dagger\Phi_2)\big]
\Phi_1^\dagger\Phi_2+{\rm h.c.}\right\}\,,
 \label{eq:pot}
\ea
where all parameters apart from $m^2_{12}$ and $\lambda_{5,6,7}$ are real. 
In the following we will impose a CP symmetry and obtain a scalar sector 
with neutral scalar particles which are CP-eigenstates: two CP-even scalars, $h$ and $H$, the first of which has mass equal to 125 
GeV and has SM-like properties; and a CP-odd pseudoscalar, $A$. This corresponds to a situation where all parameters
in Eq.~\eqref{eq:pot} are taken to be real, and no spontaneous CP breaking occurs. This may be seen as a limiting
case of the more general case where there is no CP conservation and all neutral scalars are CP admixtures. But we know, from
LHC observations, that the discovered Higgs boson at 125~GeV, and hence in our case the 
lighter scalar $h$, behaves very SM-like, {\em i.e.} very close to a CP-even particle. Furthermore, 
measurements from electric dipole moments also severely constrain possible CP-admixtures between the three neutral 2HDM 
states~\cite{Fontes:2017zfn,Boto:2026gzj}. 

The most general Yukawa Lagrangian in the 2HDM is given by
\be
\mathcal{L}_\mathrm{Yukawa} = - \sum_{j,k=1}^3 \sum_{a=1}^2
\bar Q_{L,j} \left[ \Phi_a \left( \Gamma_a \right)_{jk}
  n_{R,k} + \tilde \Phi_a \left( \Delta_a \right)_{jk} p_{R,k}
  \right] - \bar{L}_{L,j} \Phi_a \left(\Pi_a\right)_{jk} e_{R,k} + \mathrm{h.c.}\,,
  \label{eq:LY}
\ee
where the $p_R$/$n_R$ fields represent three positively/negatively charged or up-type and down-type right-handed quarks and $e_R$ represent the three charged right-handed leptons. 
Furthermore, there are three left-handed quark doublets, 
$\bar Q_{L,j} = \left( \begin{array}{cc}
  \bar p_{L,j}, & \bar n_{L,j} \end{array} \right)$,
and $\Gamma_a$ and $\Delta_a$ are four $3 \times 3$ complex Yukawa matrices in flavor space for, respectively, the down-type and up-type quarks. 
The three left-handed lepton doublets are given by $\bar L_{L,j} = \left( \begin{array}{cc}
  \bar \nu_{L,j}, & \bar e_{L,j} \end{array} \right)$ with corresponding $3 \times 3$ complex Yukawa matrices in flavor space $\Pi_a$. 
Extending the CP symmetry to the fermions implies that all matrices $\Gamma$, $\Delta$ and $\Pi$ have real entries.
  Note that the mass of the neutrinos is set to be zero and hence there is no term proportional to $\Tilde{\Phi}$ for the leptonic sector. 
  The $p$, $n$, $\nu$ and $e$ fields are not yet the physical fields -- those correspond to the mass eigenstates, which will emerge from the 
  diagonalization of the fermion mass matrices. We represent the doublets as
\be
\label{fmldpdi}
\Phi_a = \left( \begin{array}{c} \phi_a^+ \\
  \left( v_a + \rho_a + i \eta_a \right) \left/ \sqrt{2} \right.
  \end{array} \right),
\ee
where $v_a$ are the vacuum expectation values (vevs) of each doublet.
Without loss of generality we can consider them both positive, and since
we are considering a CP-conserving theory, both vevs are real~\footnote{Thus CP is preserved by the vacuum and the CKM matrix
of this model is real. CP violation would be achieved in a straightforward manner by considering CP-violating vevs, \textit{i.e.},
where $v_1$ and $v_2$ have a generic complex relative phase. We will work in the CP-conserving framework, as the most relevant
issues we wish to discuss do not involve CP-violation.}. 
As usual we have $v = \sqrt{v_1^2 + v_2^2} = 2 m_W / g = 246$\,GeV
and we define $\tan{\beta} \equiv v_2 / v_1 > 0$~\footnote{Since in this model there is no physical distinction between the doublets, the 
quantity $\tan\beta$ is not a physical quantity, since a field redefinition via a basis choice will change its value. Nevertheless we
will use it for convenience, knowing that the physical quantities we will deal with have no direct dependence on it.}, so that
\be
\frac{v_1}{v} = \cos{\beta}, \quad \frac{v_2}{v} = \sin{\beta}.
\ee
After spontaneous symmetry breaking there is one physical pseudoscalar $A$
and one massless Goldstone boson $G^0$, which result from the rotation of the imaginary neutral
components $\eta_a$ to their mass eigenstates,
\be
\left( \begin{array}{c} G^0 \\ A \end{array} \right) =
\left( \begin{array}{cc} c_\beta & s_\beta \\
  s_\beta & - c_\beta \end{array} \right)
\left( \begin{array}{c} \eta_1 \\ \eta_2 \end{array} \right)\,
\ee
where we use for simplicity the convention $c_x = \cos x$ and $s_x = \sin x$.
The angle $\beta$ is also the diagonalization angle of the charged components $\phi^+_a$,
from which results a charged scalar $H^\pm$ and a massless charged Goldstone boson $G^\pm$,
\be
\left( \begin{array}{c} G^\pm \\ H^\pm \end{array} \right) =
\left( \begin{array}{cc} c_\beta & s_\beta \\
  s_\beta & - c_\beta \end{array} \right)
\left( \begin{array}{c} \phi_1^\pm \\ \phi_2^\pm \end{array} \right).
\ee
Finally, the two real neutral components $\rho_a$ mix and yield the two CP-even mass
eigenstates $h$ and $H$, through a diagonalization angle $\alpha$,
\be
\left( \begin{array}{c} h \\ H \end{array} \right) =
\left( \begin{array}{cc} s_\alpha & - c_\alpha \\
  - c_\alpha & - s_\alpha \end{array} \right)
\left( \begin{array}{c} \rho_1 \\ \rho_2 \end{array} \right).
\ee
We choose $h$ to represent the SM-like 125 GeV scalar observed at LHC.

Let us recall that from the kinetic terms for the scalar doublets we obtain the interaction Lagrangian
between scalars and gauge bosons,
\ba
\mathcal{L}_{SG} &=&
\frac{g}{v}  \left( m_W W_\mu^- W^{\mu +}
+ \frac{m_Z}{2 c_{\theta_w}}\, Z_\mu Z^\mu \right)
\left( v_1 \rho_1 + v_2 \rho_2 \right) \nonumber
\\ &=&
- g \left( m_W W_\mu^- W^{\mu +}
+ \frac{m_Z}{2 c_{\theta_w}}\, Z_\mu Z^\mu \right)
\left( h s_{\beta - \alpha} + H c_{\beta - \alpha} \right),
\label{eq:LG}
\ea
where $\theta_w$ is the Weinberg angle. Since LHC has shown that $h$ behaves very much 
like the SM Higgs, we need $ s_{\beta - \alpha} \simeq 1$, which means $c_{\beta - \alpha} \simeq 0$
(with our conventions $ s_{\beta - \alpha}$ is taken positive, but $c_{\beta - \alpha}$ can have both signs).

From the Yukawa Lagrangian of Eq.~\eqref{eq:LY}, we obtain the fermionic mass matrices,
\ba
\Tilde{M}_n &=& \frac{v_1  \Gamma_1 + v_2  \Gamma_2}
{\sqrt{2}},  \nonumber
\\
\Tilde{M}_p &=& \frac{v_1 \Delta_1 + v_2  \Delta_2}
{\sqrt{2}},\label{eq:fmass}
\\
\Tilde{M}_l &=& \frac{v_1  \Pi_1 + v_2  \Pi_2}
{\sqrt{2}},  \nonumber
\ea
which are bi-diagonalized by unitary matrices $U_{L,R}^{n,p,l}$,
\ba
   {U_L^n}^\dagger \Tilde{M}_n U_R^n &=& M_d
   \equiv \mathrm{diag} \left( m_d,\ m_s,\ m_b \right), \nonumber
\\
  {U_L^p}^\dagger \Tilde{M}_p U_R^p &=& M_u
  \equiv \mathrm{diag} \left( m_u,\ m_c,\ m_t \right), \label{eq:diag}
\\
{U_L^l}^\dagger \Tilde{M}_{l} U_R^l & = &  M_l
   \equiv \mathrm{diag} \left( m_e,\ m_\mu,\ m_\tau \right)\,, 
   \nonumber
\ea
so that the CKM matrix is obtained through
\be
V = {U_L^p}^\dagger U_L^n.
\label{eq:CKM}
\ee
The rotation matrices $U_{L,R}^{n,p,l}$ take us from the $n$, $p$ and $l$ initial fields to the mass basis, with fields 
$u \equiv (u\,,\,c\,,\,t)$, $d \equiv (d\,,\,s\,,\,b)$ and $l \equiv (e\,,\,\mu\,,\,\tau)$. Let us now define the matrices $\Tilde{\rho}$, 
\ba
\label{arr:rhomatrices}
\Tilde{\rho}_{n} &=&  \frac{1}{v} \left(v_1 \Gamma_2 - v_2 \Gamma_1\right), \nonumber
\\
\Tilde{\rho}_{p} &=&\frac{1}{v} \left( v_1 \Delta_2   - v_2 \Delta_1\right)\, ,
  \\
\Tilde{\rho}_{l} &=& \frac{1}{v} \left( v_1 \Pi_2  - v_2 \Pi_1 \right)\, . \nonumber
\ea
If we now go to the mass basis we obtain
\ba
\label{arr:Nmatricesdiag}
\rho_d &=&  {U_L^n}^\dagger \Tilde{\rho}_n U_R^n, \nonumber
\\
\rho_u &=& {U_L^p}^\dagger \Tilde{\rho}_p U_R^p,
\\
\rho_l &=&  {U_L^l}^\dagger \Tilde{\rho}_l U_R^l. \nonumber
\label{eq:rhos}
\ea
These matrices $\rho_u$, $\rho_d$ and $\rho_l$ are proportional to the physical Yukawa couplings and are, in general, 
non-diagonal. Indeed, we can now write the Yukawa interaction Lagrangian between physical quarks $u$ and $d$, 
leptons $l$ and physical scalar fields, 
\ba
\mathcal{L}_\mathrm{physical}
& = &
 \frac{iA}{\sqrt{2}}\, \bar u \left( \rho_u P_R - \rho_u^{\dagger} P_L \right) u \,+\,
\frac{iA}{\sqrt{2}}\, \bar d \left( \rho_d^{\dagger} P_L - \rho_d P_R \right) d
 \, + \, \frac{iA}{\sqrt{2}}\, \bar l \rho_l \gamma_5 l
\label{eq:Arho}  \\ & &
 -\frac{h}{\sqrt{2}}\, \bar u \left[
  \left(s_{\beta - \alpha} \kappa_u  
  + c_{\beta - \alpha} \rho_u^{\dagger} \right) P_L
  + \left(s_{\beta - \alpha} \kappa_u  
  + c_{\beta - \alpha} \rho_u \right) P_R
  \right] u
  \label{eq:huurho}
\\ & &
 -\frac{h}{\sqrt{2}}\, \bar d \left[
  \left(s_{\beta - \alpha} \kappa_d 
  + c_{\beta - \alpha} \rho_d^{\dagger} \right) P_L
  + \left(s_{\beta - \alpha} \kappa_d  
  + c_{\beta - \alpha} \rho_d \right) P_R
  \right] d
\label{eq:hddrho} \\ & &
 \, - \, \frac{h}{\sqrt{2}}\, \bar l  \left(s_{\beta - \alpha} \kappa_l  
  + c_{\beta - \alpha} \rho_l \right) l
\label{eq:hllrho} \\ & &
 - \frac{H}{\sqrt{2}}\, \bar u \left[
  \left( c_{\beta - \alpha} \kappa_u 
  - s_{\beta - \alpha} \rho_u^{\dagger} \right) P_L
  + \left( c_{\beta - \alpha} \kappa_u 
  - s_{\beta - \alpha} \rho_u \right) P_R
  \right] u
  \label{eq:Huurho}
\\ & &
 - \frac{H}{\sqrt{2}}\, \bar d \left[
  \left( c_{\beta - \alpha} \kappa_d 
  - s_{\beta - \alpha} \rho_d^{\dagger} \right) P_L
  + \left( c_{\beta - \alpha} \kappa_d 
  - s_{\beta - \alpha} \rho_d \right) P_R
  \right] d
\label{eq:Hddrho} \\ & &
 \, - \, \frac{H}{\sqrt{2}}\, \bar l \left( c_{\beta - \alpha} \kappa_l
  - s_{\beta - \alpha} \rho_l \right) l
\label{eq:Hllrho} \\ & &
\, + \,H^+\,
\bar u \left( \rho^{\dagger}_u V P_L - V \rho_d P_R \right) d
\,+\, H^-\, \bar d \left( V^\dagger \rho_u P_R
- \rho^{\dagger}_d V^\dagger P_L \right) u,
\label{eq:chrho} \\ & &
 \, + \, H^+\,
\bar \nu \rho_l P_R l \,+\, H^-\, \bar l \rho_l P_L \nu,
\label{eq:chrhol}
\ea
where $P_L = \left. \left( 1 - \gamma_5 \right) \right/ 2$
and $P_R = \left. \left( 1 + \gamma_5 \right) \right/ 2$ 
are the left and right projectors, respectively. The diagonal matrices $\kappa_F$ are defined to be 
\be
\kappa_F \,= \,\frac{\sqrt{2}}{v}\,M_F
\ee%
for $F \in \{u,d,l\}$. In the SM these would be the Higgs Yukawa couplings themselves.  

For the leptonic sector no FCNCs are assumed~\footnote{This is not necessarily a fine-tuning, since it can be accomplished 
by implementing  a symmetry in which the left- and right-handed leptonic fields of each generation change sign, independently of 
the other generations. To prevent a diagonal PMNS matrix and give mass to the neutrinos, this would presumably require extending the model field content 
by heavy Majorana neutrinos.}  which implies that the $\rho_l$ matrix has to be diagonal. Hence the corresponding terms in the Lagrangian 
above simplify. Note, that in the rest of this work we will refer to the coupling modifiers $\kappa_X$ whenever we mention $\kappa$ without further context.

Let us now consider the coupling modifiers $\kappa_X$: if in the SM the coupling between the Higgs boson and a pair of
particles $X,Y$ is $g_{hXY}^{\mathrm{SM}}$, the corresponding 2HDM coupling $g_{hXY}$ is defined as
\ba
g_{hZZ} &=& \kappa_Z\, g_{hZZ}^\mathrm{SM} , \nonumber \\
g_{hWW} &=& \kappa_W\, g_{hWW}^\mathrm{SM} , \nonumber \\
g_{ht\bar{t}} &=& \kappa_t\, g_{ht\bar{t}}^\mathrm{SM} , \nonumber \\
g_{hb\bar{b}} &=& \kappa_b\, g_{hb\bar{b}}^\mathrm{SM} \,.
\ea
In the 2HDM $\kappa_Z = \kappa_W \equiv \kappa_V$ and Eqs.~\eqref{eq:LG}-\eqref{eq:huurho} 
and~\eqref{eq:huurho}-\eqref{eq:hllrho} give us 
\ba
 \kappa_V &=& s_{\beta - \alpha} , \nonumber \\
\kappa_t 
  \,&=&\,
  s_{\beta - \alpha}
  + \frac{\rho_{tt} v}{\sqrt{2} m_t}\,c_{\beta - \alpha} 
  , \nonumber \\
 \kappa_b 
  \,&=&\,
  s_{\beta - \alpha}
  + \frac{\rho_{bb} v}{\sqrt{2} m_b}\,c_{\beta - \alpha}  ,
  \nonumber \\
 \kappa_\tau 
  \,&=&\,
  s_{\beta - \alpha}
  + \frac{\rho_{\tau\tau} v}{\sqrt{2} m_\tau}\,c_{\beta - \alpha} 
  ,
  \label{eq:coup}
\ea
Here we denoted the (3,3)-entries of the different $\rho$-matrices with the particles that are part of the coupling, e.g. $\left(\rho_u\right)_{33} \rightarrow \rho_{tt}$. 
We will stick to this notation in the following. Additionally, note that the same equations for coupling modifiers $\kappa$ in the previous equation can be found for the 
fermions of the second generation by changing the $\rho$ entry and the mass accordingly.
A few observations are in order:
\begin{itemize}
\item Current LHC results~\cite{CMS:2022dwd} show that the Higgs couplings to gauge bosons are SM-like, namely $\kappa_{Z,W} = 0.99 \pm 0.05$.
Thus we see that we may have, at 1$\sigma$, $0.94\leq s_{\beta - \alpha} \leq 1$.
\item Likewise, from LHC data, we know that the measured Higgs couplings to the fermions are also rather SM-like. Therefore, we will require that
\be
\kappa_t \simeq 1 \quad\quad , \quad \quad \kappa_b \simeq 1 \quad \quad, \quad \quad \kappa_{\tau} \simeq 1 \,.
\ee   
The exact variation intervals for these three coupling modifiers can be established from current experimental
bounds, see table~\ref{tab:kapparanges}.
\item It should be observed, then, that when comparing to a 2HDM Type-I or II, the quantities $\rho_{tt}$
and $\rho_{bb}$  are functions of $\tan\beta$~\footnote{To wit, in a Type-I model we would have $\rho_{tt} = \sqrt{2}m_t/(v\tan\beta)$ and
$\rho_{bb} = \sqrt{2}m_b/(v\tan\beta)$; in a Type-II model $\rho_{tt}$ does not change but now $\rho_{bb} = -\sqrt{2}m_b \tan\beta/v$.},  but in a model without the $\mathbb{Z}_2$ symmetry they can be varied independently,
and ``tuning" the bottom and top quarks to be close to SM-expected values can be achieved separately for each quark. This
gives us further freedom compared to Type-I or II analyses. Once  $\rho_{tt}$ and $\rho_{bb}$ are chosen, though, 
the production cross sections for $H$ and $A$ via gluon-gluon fusion will also be fixed.
\item Flavour-changing neutral currents mediated by neutral scalars correspond to the off-diagonal 
elements of the matrices $\rho_d$ and $\rho_u$. Observe that FCNC interactions of the SM-like $h$ are automatically suppressed
by a factor of $c_{\beta - \alpha}$, but such suppression does not occur for the analogous interactions for $A$ and $H$.
\item We can assume that the off-diagonal elements of $\rho_d$ are as small as needed to comply with all existing data
on $B$ and $K$ meson oscillations, but the FCNC interactions involving the top quark are not \textit{a priori} very constrained.
\end{itemize}

The presence of these scalar FCNCs introduces some interesting phenomenology not present in the SM. The main goal of this
paper is to analyse one such possibility: that the heavier scalar and pseudoscalar, $H$ and $A$, may decay to a top quark and another up quark of a 
different flavour: $H,A\to t\bar{c}$ and the corresponding charge-conjugate final states. Likewise we can have final states where the $c$ quark is 
replaced by a $u$ quark. Such processes require $m_{H,A} > m_t$ and therefore are not kinematically allowed for the SM-like Higgs boson. They also may provide
an unusual signature for these BSM particles: while single-top production is possible in the SM, it mostly occurs associated with a $b$ quark, 
not an up-type one, as it originates from the process $pp\to W \to tb$. FCNC decays of $H$ and $A$ would therefore involve a search strategy at the 
LHC wherein one would look for a top quark \textit{without} a bottom quark associated with it, rather one would require a (in principle)
highly energetic non-top, non-bottom jet associated with the top one~\footnote{$c$-tagging algorithms have been developped (see, for
instance,~\cite{Lapertosa:2016gsj,Mondal:2024nsa}). An ATLAS study for the HL-LHC estimates a c-jet tagging efficiency of 
41\%~\cite{ATLAS:2018tmw}.}. 
Also, SM single top production occurs for a continuum of top+jet invariant mass values, whereas the FCNC single top decays of $H$
and/or $A$ would only  occur for specific values of the invariant mass, to wit, the mass of the decaying particle. As such, the
top quark differential distribution may be substantially different in the 2HDM with FCNCs when compared to the SM. Indeed this is the
case, as we will show in section~\ref{sec:ana}.

Our work will therefore require the FCNC decay widths for scalars and pseudoscalars. 
These decays have been computed before. Let us consider a generic scalar $S$, with decays to 
two different quarks, $S \to \bar i j$, ruled by a Lagrangian of the form
\be
S \bar i \left( a P_R + b P_L \right) j,
\label{hij}
\ee
where $a$ and $b$ are dimensionless coefficients. Then, we have
\ba
\Gamma \left( S \to \bar i j \right) &=&
\frac{\sqrt{m_h^4 + m_i^4 + m_j^4
- 2 \left( m_h^2 m_i^2 + m_h^2 m_j^2 + m_i^2 m_j^2 \right)}}{16 \pi m_h^3}
\label{kin} \\ & &
\times 3 \, \left[ \left( \left| a \right|^2 + \left| b \right|^2 \right)
\left( m_h^2 - m_i^2 - m_j^2 \right)
- 4 m_i m_j \mathrm{Re} \left( a b^\ast \right) \right],
\hspace*{8mm}
\label{dyn}
\ea
where the factor of three accounts for the color of the quarks. In our case $a$ and $b$ will be elements of $\rho_u$/$\rho_d$ divided by $v$,
as may easily be obtained from Eqs.~\eqref{eq:Arho}--\eqref{eq:Hddrho}.

\section{Constraints on Top-Quark FCNC}
\label{sec:constraints}

There are several experimental results which constrain the possibility of the top quark having FCNC. These range from 
direct measurements at the LHC to bounds arising from $B$ physics observables. Let us now discuss these different bounds on
top-quark observables.

\subsection{Direct LHC Searches}

In~\cite{Hayrapetyan_2024} the CMS collaboration presented results for associated production of $H$ or $A$ and a single top
quark, within the context of the \textit{general 2HDM (g2HDM)}, the name they use to describe a CP-conserving 2HDM without a $\mathbb{Z}_2$ symmetry, which
is to say, the same model we are considering in the present work. This analysis was able to impose limits on the allowed values for
the $\rho_{tc}$ and $\rho_{tu}$ flavour-violating entries of the $\rho_u$ matrix of Eq.~\eqref{eq:rhos}, from the production 
cross section (the final states considered in that paper are leptonic). The authors of~\cite{Hayrapetyan_2024} considered two different
scenarios: in the first one, no interference between the heavy scalar and the pseudoscalar is assumed; in the second scenario  
interference between $A$ and $H$ is considered, but their mass difference is considered to be $m_A - m_H = 50$ GeV. The LHC searches then show exclusion limits -- see their Figs. 6 and 7 -- for $\rho_{tc}$ and $\rho_{tu}$ as function of $m_A$. In all our analysis, these limits 
have been checked for all parameter points used. However, since we performed a general scan of our model, mass differences between $A$ and $H$ 
were typically quite different from those considered in~\cite{Hayrapetyan_2024}, and therefore these constraints  ended up affecting only a small
portion of our scanned points.

\subsection{Constraints from Top-Quark Decays}

If FCNCs in the up sector can occur, the possibility of flavour-violating top-quark decays emerges, namely the decay of
$t$ to a Higgs boson and an up-type quark of a different flavour: $t\rightarrow c h$ and $t\rightarrow u h$. Since top properties
are well measured by LHC, constraints from the non-observation of FCNC decays will
directly constrain the corresponding entries of the $\rho$-matrix of the up-sector. 
In particular, the ATLAS collaboration has established upper limits for the branching ratios of the aforementioned 
decays~\cite{ATLAS:2023ujo}:
\begin{equation}
    \text{BR}(t \rightarrow ch) \leq 5.8 \cdot 10^{-4} \;\;\; , \;\;\; 
    \text{BR}(t \rightarrow uh) \leq 4.0 \cdot 10^{-4} \quad .
\end{equation}
To implement these limits we use the well known expressions for the decay widths of these processes  (see~\cite{Chen:2023eof}),
and check them for all generated parameter space points. In our model, the formula for calculating these branching ratios 
is given by
\ba
\mathrm{BR}(t \rightarrow qh) &=&
\frac{m_t}{64\pi \Gamma_{t}}
c_{\beta-\alpha}^2
\left(|\rho_{qt}|^2 + |\rho_{tq}|^2\right) 
\left[
\left(1+\frac{m_q}{m_t}\right)^2
-
\frac{m_h^2}{m_t^2}
\right] \nonumber \\ & &
\sqrt{
1
+\frac{m_h^4}{m_t^4}
+\frac{m_q^4}{m_t^4}
-2\frac{m_q^2}{m_t^2}
-2\frac{m_h^2}{m_t^2}
-2\frac{m_q^2m_h^2}{m_t^4}
} \; ,
\ea
where the index of $\rho$ was chosen as the flavor it corresponds to so $q \in \{ u,c \}$. Here, $\Gamma_t$ is the total top-quark decay width. 
Note that, since the mass $m_u$ is very small, 
the above formula will simplify considerably. Notice as well that in the \textit{alignment limit} (in which $h$ behaves very much like the SM Higgs boson)
we have $c_{\beta-\alpha} \to 0$ and therefore the constraints on top-quark FCNC branching ratios do \textit{not} translate on restrictive upper bounds
on $|\rho_{qt}|^2 + |\rho_{tq}|^2$. This will inform our decision to consider dedicated scans in section~\ref{sec:ded}.

\subsection{Restrictions from $b\to s\gamma$}

Another process that sets constraints on BSM models is the $b\to s\gamma$ decay. It is a one-loop process in the SM 
where the $b$---$s$ transition is mediated by a $W$ boson involving off-diagonal entries of the CKM matrix. Any theory 
which has charged scalars will~\footnote{Unless the charged scalar-quark interactions are, for some reason, 
diagonal in quark flavour space.} also generate contributions to the amplitude of this process. The parameter space 
of the flavour-preserving 2HDMs is heavily constrained from this process, specially the Type-II model. In the 2HDM we
are considering that FCNCs occur and the $b\to s\gamma$ decay amplitude will need to take that into account. 

Let us begin by remarking that the SM prediction for the branching ratio of this process 
derived in~\cite{Misiak:2026sqy} is
\be
 {\rm BR}(b \to s \gamma)^{\mathrm{SM}}_{E_\gamma > E_0=1.6~{\rm GeV}} = (3.54 \pm 0.14) \times 10^{-4}\,,
 \label{eq:SMBSGVal}
 \ee
which must be compared with the current best experimental value of~\cite{HFLAV:2022esi}
\be  
 {\rm BR}(b \to s \gamma)^{\rm Exp}_{E_\gamma > E_0=1.6~{\rm GeV}} = (3.49 \pm 0.19) \times 10^{-4}\,.
 \ee
We will consider deviations from the SM prediction and the experimental value,
\be
   {\rm BR}(b \to s \gamma)_{E_\gamma > E_0}= {\rm BR}(b \to s \gamma)^{\rm SM}+\delta {\rm BR}(b \to s \gamma)\,.
\ee
The difference is calculated by using the following expressions from \cite{Ferreira:2019aps}
\be
    \delta{\rm BR}(b \to s \gamma) = \left( 2.47 \times 10^{-3} \right) \left[ |\Delta C (m_b/2) |^2 + |C'(m_b/2)|^2 - 0.706 {\rm Re}[\Delta C(m_b/2)]\right] \; .
\ee
Here, the $C$s are given by
\ba
\Delta C \left( m_b/2 \right)
&=& \eta^{16/23}\, \Delta C_7 \left( 2 m_W \right)
+ \frac{8}{3} \left( \eta^{14/23} - \eta^{16/23} \right)
\Delta C_8 \left( 2 m_W \right),
\\
C^\prime \left( m_b/2 \right) &=& \eta^{16/23}\, C^\prime_7 \left( 2 m_W \right)
+ \frac{8}{3} \left( \eta^{14/23} - \eta^{16/23} \right)
C^\prime_8 \left( 2 m_W \right),
\ea
where $\eta = \alpha_S(2 m_W)/\alpha_S(m_b/2) =0.4009$, with $\alpha_S$ the strong coupling constant~\footnote{The choice of upper and lower renormalization 
scales, i.e.~here $2 m_W$ and $m_b/2$, is typical of $b\to s \gamma$ calculations.}. 
The coefficients $C^{\prime}_i$ and $\Delta C_i$, $i \in \{7,8\}$, are given by
\ba
C^\prime_7 \left( \mu \right) &=& - \frac{v^2}{4 V_{ts}^\ast V_{tb} m_{H^+}^2} \sum_{\alpha = u, c, t}
{R^C_{\alpha s}}^\ast
\left[ R^C_{\alpha b}\, I_5 \left( \frac{m_\alpha^2}{m_{H^+}^2} \right)
  + L^C_{\alpha b}\, \frac{m_\alpha}{m_b}\,
  I_6 \left( \frac{m_\alpha^2}{m_{H^+}^2} \right) \right], 
  \label{eq:C7p} \\
\Delta C_7 \left( \mu \right) &=& - \frac{v^2}{4 V_{ts}^\ast V_{tb} m_{H^+}^2} \sum_{\alpha = u, c, t}
{L^C_{\alpha s}}^\ast
\left[ L^C_{\alpha b}\, I_5 \left( \frac{m_\alpha^2}{m_{H^+}^2} \right)
  + R^C_{\alpha b}\, \frac{m_\alpha}{m_b}\,
  I_6 \left( \frac{m_\alpha^2}{m_{H^+}^2} \right) \right], 
\label{eq:dC7} \\
C^\prime_8 \left( \mu \right) &=& - \frac{v^2}{4 V_{ts}^\ast V_{tb} m_{H^+}^2} \sum_{\alpha = u, c, t}
{R^C_{\alpha s}}^\ast
\left[ R^C_{\alpha b}\, I_3 \left( \frac{m_\alpha^2}{m_{H^+}^2} \right)
  + L^C_{\alpha b}\, \frac{m_\alpha}{m_b}\,
  I_4 \left( \frac{m_\alpha^2}{m_{H^+}^2} \right) \right], 
  \label{eq:C8p} \\
\Delta C_8 \left( \mu \right) &=& - \frac{v^2}{4 V_{ts}^\ast V_{tb} m_{H^+}^2} \sum_{\alpha = u, c, t}
{L^C_{\alpha s}}^\ast
\left[ L^C_{\alpha b}\, I_3 \left( \frac{m_\alpha^2}{m_{H^+}^2} \right)
  + R^C_{\alpha b}\, \frac{m_\alpha}{m_b}\,
  I_4 \left( \frac{m_\alpha^2}{m_{H^+}^2} \right) \right]
  \label{eq:dC8} \;,
\ea
and 
\ba
L^C_{\alpha j} &=& -\sum_{\beta = u, c, t}
\left( \rho_u^\ast \right)_{\beta \alpha} V_{\beta j},
\\
R^C_{\alpha j} &=& \sum_{l = d, s, b}
V_{\alpha l} \left( \rho_d \right)_{l j} \; .
\ea
The integrals $I_3, I_4, I_5$ and $I_6$ are defined in App.~\ref{app:IntegralFormulae}. Note that these formulae include all different quarks of 
the up-type sector, and the $L^C$ and $R^C$ quantities above are such that the flavour-changing general interactions of our model are 
taken into account in the computation of the quantity $\delta{\rm BR}(b \to s \gamma)$. As a cross-check, we also calculated $\delta{\rm BR}(b \to s \gamma)$ 
with the formulae implemented in \cite{Enomoto:2015wbn}, having found agreement with that paper. The details of that comparison may be found  
in App.~\ref{app:EnomotoFormula}. 

With all variables of the above expressions clarified, we apply 
2$\sigma$ uncertainties in both theoretical calculations and experimental results. Then a plausible 
way to implement  $b\rightarrow s \gamma$ constraints is to consider
\be
|\delta {\rm BR}(b\to s\gamma)|\leq 4\times 10^{-5}\,.
\label{eq:bsgdeviationrange}
\ee
To verify the consistency of this procedure, we applied it to the case of a Type-I and Type-II 2HDM and verified that 
the choice of the above upper
bound reproduces the known constraints~\cite{Arbey:2017gmh} on the $\tan\beta$---$m_{H^\pm}$ plane in those cases. We should 
also remark that there are contributions to the $b\to s\gamma$ amplitude stemming from the FCNC interactions of the neutral
scalar and pseudoscalar. These come from FCNC couplings in the down sector, though, which in this study we are taking to be 
either zero or extremely small, in order to comply with all experimental constraints from the down-quark sector.

\subsection{$B_q-\bar{B_q}$ Mixing  Constraints}

The 2HDM contributes to $B_q-\bar{B_q}$ mixing, and this yields powerful constraints on the parameter space of the model~\cite{Arbey:2017gmh}. 
Within the SM, the amplitude $M_{12}^q$ describing this process comes from 1-loop box diagrams with internal $W$ boson lines, and is proportional
to $V_{tb}^* V_{tq}$. Within the 2HDM these internal $W$ lines are replaced by one or two charged Higgs bosons. These  
 modifications to the amplitude $M_{12}^q$ are shown in Eq.~(4) and Eq.~(5) in \cite{Altunkaynak_2015}, and are given by 
\ba
\frac{M_{12}^q}{[M_{12}^q]_{\rm SM}} & =
 1+ \displaystyle{\frac{I_{WH}(y^W,y^H,x) +I_{HH}(y^H)}{I_{WW}(y^W)}}, \label{eq:B-mix}
\ea
where $y^W=m_t^2/m_W^2$, $y^H=m_t^2/m_{H^+}^2$, 
$x = m_{H^{+}}^2/m_W^2$ and the several $I$ functions are
\be
\begin{split}
&I_{WW}
 = 1+\frac{9}{1-y^W}-\frac{6}{(1-y^W)^2}
 -\frac{6}{y^W}\left(\frac{y^W}{1-y^W}\right)^3\ln y^W, \\
&I_{WH}
\simeq
 \left(\frac{\rho_{tt}^*}{\kappa_t}+\frac{V_{cb}\rho_{ct}^*}{V_{tb}\kappa_t}\right)
 \left(\frac{\rho_{tt}}{\kappa_t}+\frac{V_{cq}^*\rho_{ct}}{V_{tq}^*\kappa_t}\right)y^H \\
& \hspace{3cm} \times
  \left[ \frac{(2x-8)\ln y^H}{(1-x)(1-y^H)^2} +\frac{6x\ln y^W}{(1-x)(1-y^W)^2}
  -\frac{8-2y^W}{(1-y^W)(1-y^H)} \right], \\
&I_{HH}
\simeq
 \left(\frac{\rho_{tt}^*}{\kappa_t}+\frac{V_{cb}\rho_{ct}^*}{V_{tb}\kappa_t}\right)^2
 \left(\frac{\rho_{tt}}{\kappa_t}+\frac{V_{cq}^*\rho_{ct}}{V_{tq}^*\kappa_t}\right)^2 y^H
 \left[ \frac{1+y^H}{(1-y^H)^2}+\frac{2y^H\ln y^H}{(1-y^H)^3} \right].
\label{eq:B-mix-loop}
\end{split}
\ee
Notice that, due to the CKM matris elements $V_{cq}$ and $V_{tq}$, this expression will  give different contributions
for the $B_d$ and $B_s$ mass differences. Since the quantity in Eq.~(\ref{eq:B-mix}) is in general complex, it can be written as
\be
    C_{B_q}e^{2i\phi_{B_q}}\equiv M_{12}^q/[M_{12}^q]_{\rm SM} \;.
\ee
According to Eq.~(6) of \cite{Altunkaynak_2015} the amplitude $C_{B_q}$ and the phase $\phi_{B_q}$ are measured to be \cite{Bona_2008}
\ba
     C_{B_d} & \in [0.76,~1.43], \quad \phi_{B_d}\in [-8.0^\circ,~4.4^\circ], \notag\\
     C_{B_s} & \in [0.9,~1.23], \quad \phi_{B_s}\in [-3.0^\circ,~4.7^\circ]. 
\ea
Note that complex CKM-matrix elements are required as inputs in order to get a phase different from zero. Since we are only using the absolute values of the CKM matrix \cite{Ahn:2011fg}, the restrictions on the phase are trivially fulfilled. 

\begin{figure}[h]
\begin{tabular}{cc}
\includegraphics[height=6cm,angle=0]{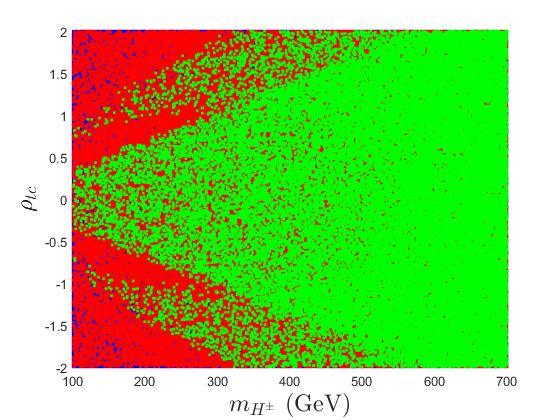}&
\includegraphics[height=6cm,angle=0]{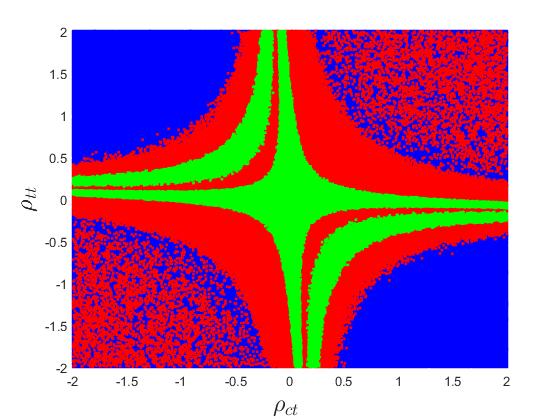}\\
 (a) & (b)
\end{tabular}
\caption{Impact of flavour constraints on the available parameter space. The scatter plots over 2 million points show (a) $\rho_{tc}$ \textit{vs} $m_{H^\pm}$ and
(b) $\rho_{tt}$ \textit{vs} $\rho_{ct}$. Blue points represent the totality of the parameter space. Red points are those for which only
the $b\to s \gamma$ constraint was implemented, green points also consider constraints from $B_q-\bar{B_q}$ mixing and are therefore allowed. 
}
\label{fig:const}
\end{figure}

The results of these constraints are shown in Figs.~\ref{fig:const}, where we considered 2 million points in parameter space to specifically study the impact of these
bounds. Obviously these plots show us 2-D slices of a 5-D parameter space (the variables that affect
these particular observables are $m_{H^\pm}$, $\rho_{tt}$,  $\rho_{tc}$, $\rho_{ct}$ and $c_{\beta-\alpha}$), but we see emerging trends: lower values of the charged mass 
tend to privilege lower absolute values of $\rho_{tt}$, for instance. And the  combination of $b\to s \gamma$ and $B_q-\bar{B_q}$ mixing constraints
selects a very specific region in the $\rho_{tt}$--$\rho_{ct}$ plane.

\section{Workflow}
\label{sec:work}

This section will describe the workflow for producing our results. First, the procedure to obtain parameter scans including the different parameter ranges is discussed. Then the independence of these parameters is investigated and the computation of the production cross sections for 
the several scalars studied is presented.

\subsection{Scan Procedure}
\label{sec:scan}

The model presented in Sec.~\ref{sec:Model} has a sizeable parameter space, thus an efficient scanning procedure is necessary, to avoid 
very specific and unrepresentative combinations of couplings.  In order to find valid parameter points, the model was implemented in 
\texttt{ScannerS} \cite{Coimbra:2013qq,Costa:2015llh,Muhlleitner:2020wwk}. This code provides the possible branching ratios (BRs) for the
several scalar particles through a modified implementation of \texttt{HDECAY} \cite{Djouadi:1997yw, Djouadi_2019}.
The parameter points thus produced have been verified against all top-quark constraints detailed in Sec.~\ref{sec:constraints}, in addition to 
the usual bounds stemming from the $\rho$-parameter \cite{Olive_2014} or electroweak precision constraints from the $S$, $T$ and $U$ 
variables~\cite{Peskin:1991sw,PhysRevD.50.529,Baak:2014ora}. Furthermore, within \texttt{ScannerS} the compatibility of all combinations of parameters with current Higgs 
signal data (both Higgs precision data and experimental constraints from searches for heavy scalars) is checked via 
\texttt{HiggsTools}~\cite{Bahl_2023}. Since we also want to consider $\lambda_6$ and $\lambda_7$ different from zero in this work,
checks on the scalar potential such as requiring perturbative unitarity~\cite{Kanemura:2015ska}, that the model be bounded 
from below~\cite{Ivanov:2006yq, Ferreira:2015rha} and has a stable global minimum~\cite{Ivanov:2015nea} were modified to account for that
possibility. 

The current experimental results for the Higgs interactions yield the allowed ranges for the several coupling modifiers
 listed in Tab.~\ref{tab:kapparanges}. Recalling Eqs.~\eqref{eq:coup}, these will imply restrictions on $\beta - \alpha$, $\rho_{tt}$, $\rho_{bb}$
 and $\rho_{\tau\tau}$. In particular, the ranges are calculated by inverting these equations and testing for the largest possible value of $|\rho|$ by taking the extreme
 values of $\cos(\beta - \alpha)$ and the upper and lower bounds of the several $\kappa$.
\begin{table}[h!]
\centering
\begin{tabular}{ccc}
\hline
\textbf{Particle} & \textbf{$\kappa$-Range} & \textbf{$\rho$-Range}  \\
\hline
 & & \\
 $b$ & $1.02^{+0.15}_{-0.17}$ \cite{CMS:2022dwd} &  $\pm 8.32\times 10^{-3}$\\
 & & \\
$t$ & $0.84^{+0.30}_{-0.46} $ \cite{ATLAS:2023cbt} & $\pm 0.614$ \\
 & & \\
$\tau$ & $0.94^{+0.07}_{-0.07}$ \cite{ATLAS:2022vkf} & $\pm 2.85\times 10^{-3}$\\
 & & \\
\hline
\end{tabular}
\caption{Scan ranges for $\kappa$ and $\rho$.}
\label{tab:kapparanges}
\end{table}

As for the remaining 2HDM parameters in the scalar potential of Eq.~(\ref{eq:pot}), they can be related to the scalar masses, vevs, $\beta - \alpha$, the $m^2_{12}$
term and $\lambda_6$ and $\lambda_7$ (which for convenience we keep as inputs) via the minimization conditions and explicit form of the scalar mass matrices.
Thus, the parameters we will be varying in \texttt{ScannerS} are given by the set
\be
    \{ m_H,m_A,m_{H^\pm}, \cos (\beta - \alpha), \tan(\beta), m_{12}^2,\rho_{bb},\rho_{tt},\rho_{\mu \mu},\rho_{\tau \tau},\rho_{ct},\rho_{tc}, \lambda_6 , \lambda_7\} \;.
    \label{eq:inputParams}
\ee
As we mentioned earlier we restrict FCNCs to the top quark, therefore all other entries of the $\rho$ matrices not listed above, such as $\rho_{bs}$ and 
$\rho_{sb}$, 
are set to  zero. It should be mentioned that higher-order corrections to these couplings are expected to be very small and therefore also negligible.
Notice that the 2HDM scalar potential we are considering has 10 real parameters, and in the above set it would seem like there are only 8
used to describe the scalar sector. However, the parameter counting is correct since there are 2 extra parameters implicitly considered, $v = 246.22$ GeV
and $m_h = 125.09$ GeV. 
Note, too, that, as already mentioned, there are \textit{a priori} no FCNCs in the leptonic sector and hence only $\rho_{\mu \mu}$ and $\rho_{\tau \tau}$ are taken as 
variables. 
In Tab.~\ref{tab:scanRanges} we present the ranges chosen for the input parameters~\footnote{The second generation ranges for the $\rho$ parameters shown in this table
were obtained using the interval of values for $\cos(\beta-\alpha)$ and requiring $0.9 \leq \kappa_x \leq 1.1$, for a particle of mass $m_x$. This is a conservative choice, but has no
considerable impact on our results.}. Notice that only positive values of 
$m_{12}^2$ were considered. This is due to two reasons, (a) the squared scalar masses scale with $m_{12}^2$ and thus negative values of
this parameter are disfavoured; and (b), vacuum stability conditions also favour $m_{12}^2 > 0$.
\begin{table}[h!]
\centering
\begin{tabular}{cc}
\hline
\textbf{Parameter} & \textbf{Scan Range}  \\
\hline
$m_H$ & $\left[ 100, 1000 \right]$ GeV \\
$m_A$ & $\left[ 100, 1000 \right]$ GeV \\
$m_{H^{+}}$ & $\left[ 100, 1000 \right]$ GeV \\
$\cos{(\beta-\alpha)}$ & $\left[ -0.3, 0.3 \right]$ \\
$\tan{(\beta)}$ & $\left[ 0.8, 25 \right]$ \\
$m_{12}^2$ & $\left[ 10^{-3}, 5 \times 10^{5} \right]$ GeV² \\
$\lambda_6$ & $\left[ -5, 5 \right]$ \\
$\lambda_7$ & $\left[ -5, 5 \right]$ \\
$\rho_{cc}$ & 
$\left[ -1.13, 1.13 \right]\times 10^{-3}$ \\
$\rho_{ct}$ & $\left[ -0.29, 0.29 \right] $ \\
$\rho_{tc}$ & $\left[ -0.29, 0.29 \right] $ \\
$\rho_{tt}$ & $\left[ -0.62, 0.62 \right]$ \\
$\rho_{ss}$ & $\left[ -0.83, 0.83 \right] \times 10^{-4}$ \\
$\rho_{bb}$ & $\left[ -0.83, 0.83 \right] \times 10^{-2}$ \\
$\rho_{\mu \mu}$ & $\left[ -0.73, 0.73 \right] \times 10^{-4}$ \\
$\rho_{\tau \tau}$ & $\left[ -0.29, 0.29 \right] \times 10^{-2}$ \\
\hline
\end{tabular}
\caption{Scan ranges for non-constant parameters. See also Table~\ref{tab:DedscanRanges}.}
\label{tab:scanRanges}
\end{table}
Within these ranges, there are a total of about 4500 scan points that went through all constraints.

\subsection{Independence of Scan Parameters}

\begin{figure}[h!]
    \centering
    \begin{subfigure}{0.47\textwidth}
        \centering
        \includegraphics[width=\textwidth]{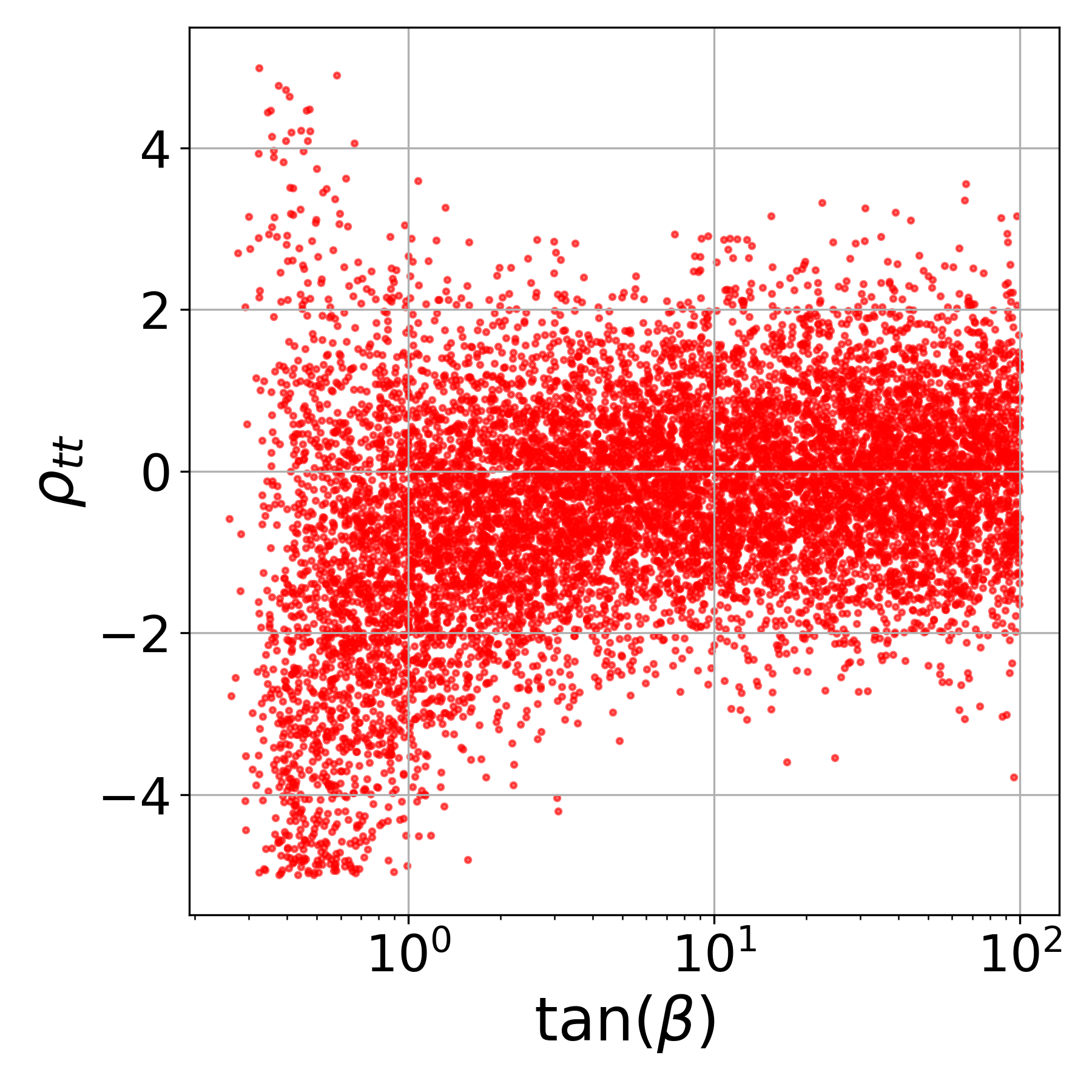}
        \caption{$\rho_{tt}$ as a function of $\tan{(\beta)}$.}
        \label{fig:Indep_rho_tt}
    \end{subfigure}
    \hfill
    \begin{subfigure}{0.47\textwidth}
        \centering
        \includegraphics[width=\textwidth]{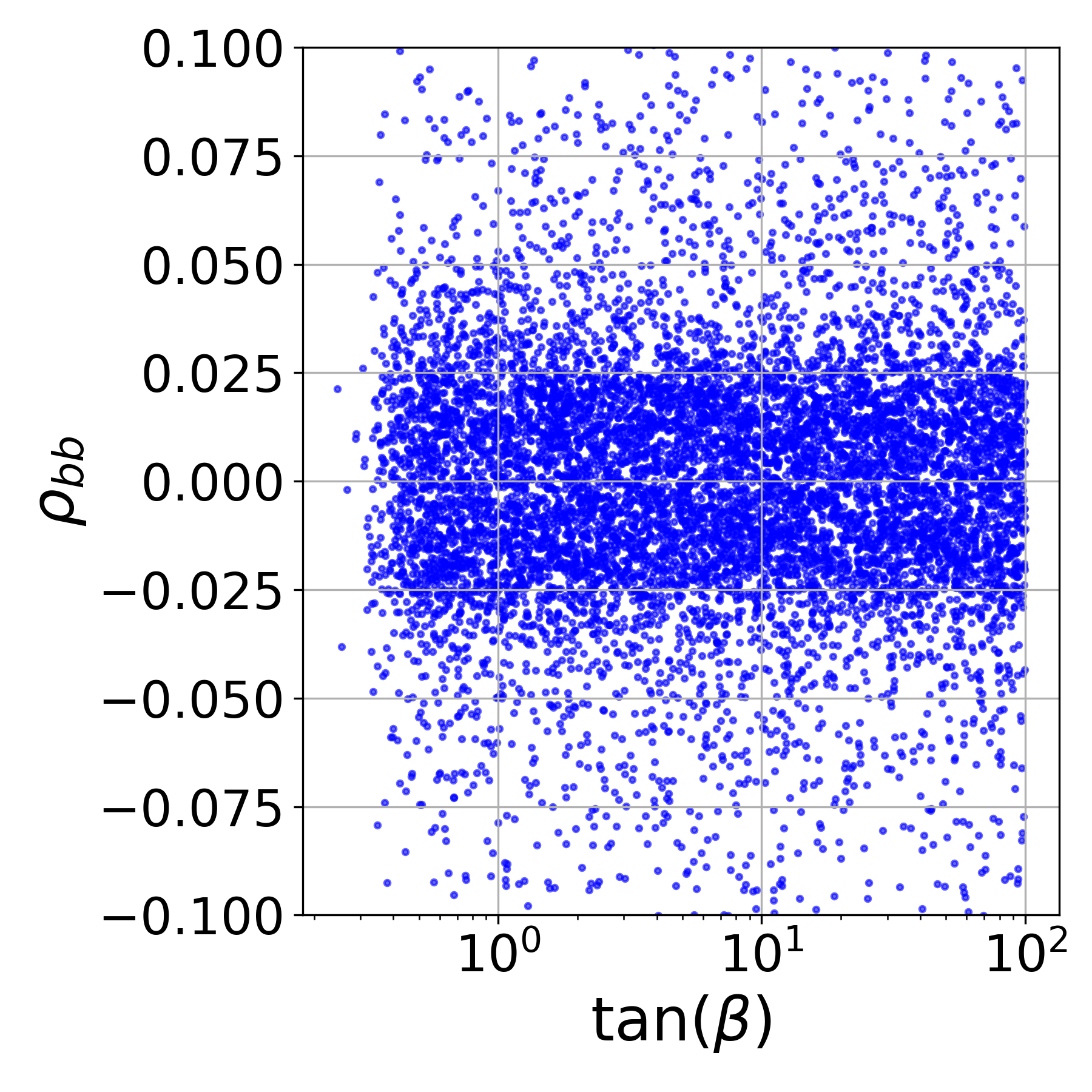}
        \caption{$\rho_{bb}$ as a function of $\tan{(\beta)}$.}
        \label{fig:Indep_rho_bb}
    \end{subfigure}
    \vspace{0.5em}
    \begin{subfigure}{0.65\textwidth}
        \centering
        \includegraphics[width=0.9\textwidth]{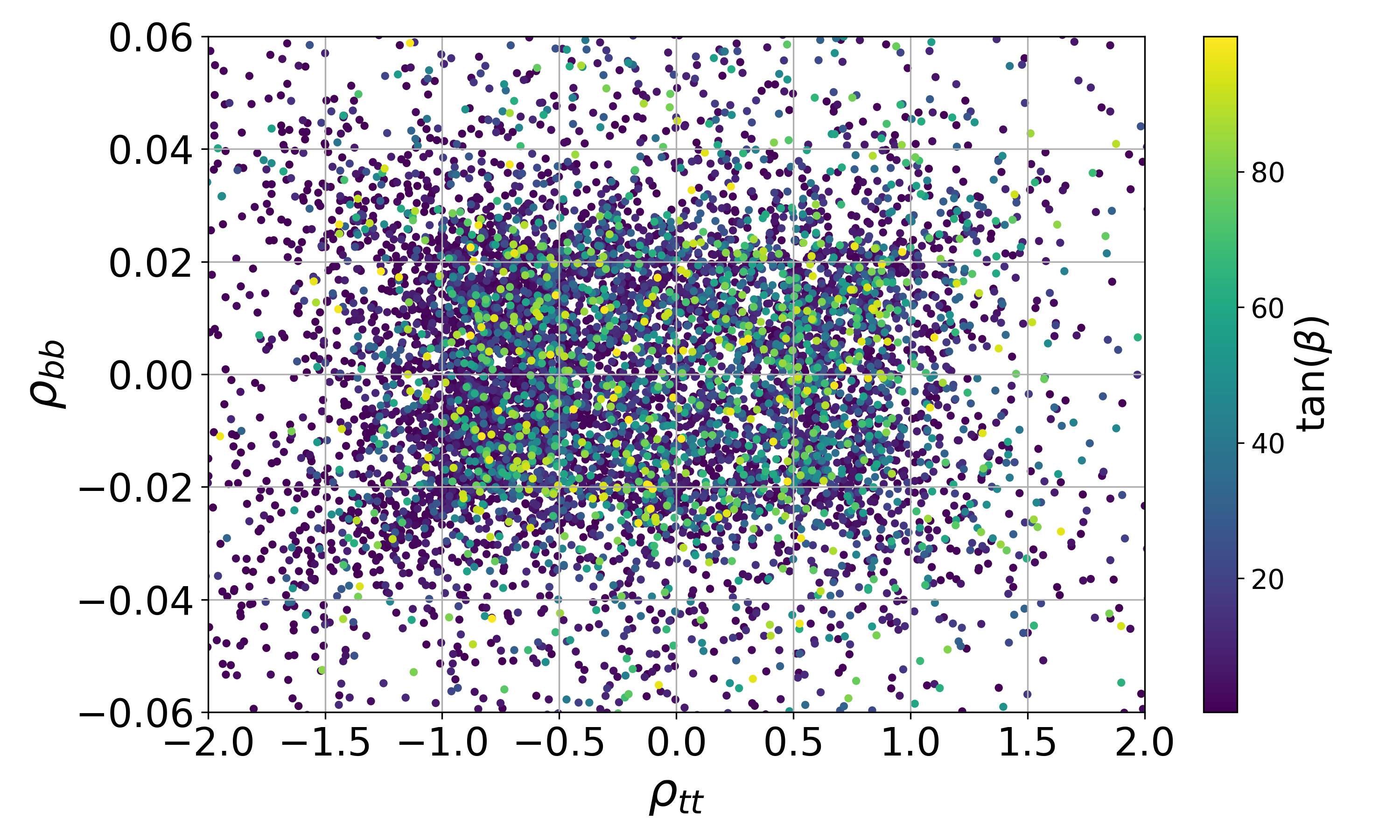}
        \caption{$\rho_{tt}$ as a function of $\rho_{bb}$. The color code denotes the value of $\tan{(\beta)}$.}
        \label{fig:Indep_both_rho1}
    \end{subfigure}
    \caption{Correlation plots of $\rho^F$ and $\tan{(\beta)}$.}
    \label{fig:all_rho_combined}
\end{figure}

\texttt{ScannerS} treats its different input parameters as independent which, for the non-$\rho$ inputs, is known 
to be true (cf.~\cite{Branco:2011iw} and the expressions in App.~\ref{sec:potp}). However, the same is not obviously true for the entries of the $\rho$ matrices --
they are derived from the Yukawa matrices from which one obtains the fermion masses and the CKM matrix, so non-trivial relations between the
$\rho_{ij}$ are in theory possible. Further, we know that in models such as 2HDMs Type I and II the coefficients $\rho_{bb}$ and $\rho_{tt}$  are
not independent of one another, as both are at least implicit functions of $\tan(\beta)$. Indeed, one may expect from the relations in Eqs.~(\ref{arr:rhomatrices}) 
and (\ref{arr:Nmatricesdiag}) that the $\rho$'s cannot be independent from $\tan{(\beta)}$ in general. However, in a given range for the $\rho$'s, it may well
be that they can be varied independently of one another and also of $\tan{(\beta)}$. To verify this we undertook a study of the correlations between 
these parameters~\footnote{For extra clarity, we should emphasise that the parameter scans in this subsection are entirely separate from the scan over the 
parameter space of the full model, \textit{i.e.}~\texttt{ScannerS} was not used in this verification. Our purpose here is to show that the parameters
in~Eq.~\eqref{eq:inputParams} can be varied independently, and in this subsection we are only scanning over the Yukawa couplings and $\tan(\beta)$.}
in the following manner: we began by generating random real numbers in the interval betweeen -3 and 3. 
From the definition
of the fermion mass matrices in Eq.~\eqref{eq:fmass}, their bi-diagonalization in Eq.~\eqref{eq:diag} and the definition of the CKM matrix from Eq.~\eqref{eq:CKM}, 
it is easy to obtain
\ba
\Gamma_2 &=& \frac{1}{v_2}\,\left( \sqrt{2}\,U^p_L V M_d {U^n_R}^\dagger \,-\, v_1 \Gamma_1\right)\,, \nonumber \\
\Delta_2 &=& \frac{1}{v_2}\,\left( \sqrt{2}\,U^p_L M_u {U^p_R}^\dagger \,-\, v_1 \Delta_1\right)\,.
\label{eq:yuk2}
\ea
We then use as inputs the quark masses (contained in the diagonal mass matrices $M_d$ and $M_u$), the CKM matrix $V$ and scan over values
of $\tan{(\beta)}$ within a range of $10^{-3}$ to $10^{2}$. In the following step, we take random 
rotation angles $\theta_{1,\text{L}}, \theta_{2,\text{L}}$ and $\theta_{3,\text{L}}$ for the rotation matrix $U^p_L$, and likewise for the $U^p_R$ and $U^n_R$ 
diagonalization matrices~\footnote{Since the Yukawa matrices and vevs are real the rotation matrices $U$ are $3\times 3$ orthogonal instead of unitary, 
thus they can each indeed be characterized by three arbitrary angles.}. The above equations then make it  straightforward to calculate $\Gamma_2$ and $\Delta_2$ and therefore also the matrices $\rho_u$ and $\rho_d$, all the while ensuring that the Yukawa matrices of the model yield the correct quark mass spectrum 
and the correct magnitudes of the CKM matrix. For each value of $\tan{(\beta)}$ and  entries of $\Gamma_1$ and $\Delta_1$, the rotation angles are
varied randomly such that the top and bottom quark coupling modifiers yield SM-like behavior,
\begin{equation}
    | \kappa_t - 1 | < 0.2 \quad \wedge \quad | \kappa_b - 1 | < 0.2 \; .
\end{equation}
In addition we demand
\begin{equation}
    | \rho^F_{ij} | < 5 \quad \forall i,j \in \{1,2,3\} \wedge \forall F \in \{u,d\} \;,
\end{equation}
to make sure the Yukawa couplings themselves are not too large. If there are rotation angles such that all these conditions are fulfilled, then we can investigate
the corresponding regions of parameter space and check for correlations between $\tan(\beta)$, $\rho_{tt}$ and $\rho_{bb}$. 
This is indeed what the results of our scan show: 
in Fig.~\ref{fig:Indep_rho_tt} we plot $\rho_{tt}$ as a function of $\tan{(\beta)}$, and we observe that within the range $-2.0\leq \rho_{tt} \leq 2.0$ 
there is an uniform distribution of both variables. The same is verified in Fig.~\ref{fig:Indep_rho_bb} for $-0.025 \leq \rho_{bb} \leq 0.025$.
No correlation is observed between $\rho_{tt}$ and $\rho_{bb}$, which also has a uniform distribution in Fig.~\ref{fig:Indep_both_rho1}, where the colour 
 coding further reinforces that neither of these variables have a strong dependence on $\tan{(\beta)}$.
\begin{figure}[h!]
    \centering
    \begin{subfigure}{0.47\textwidth}
        \centering
        \includegraphics[width=\textwidth]{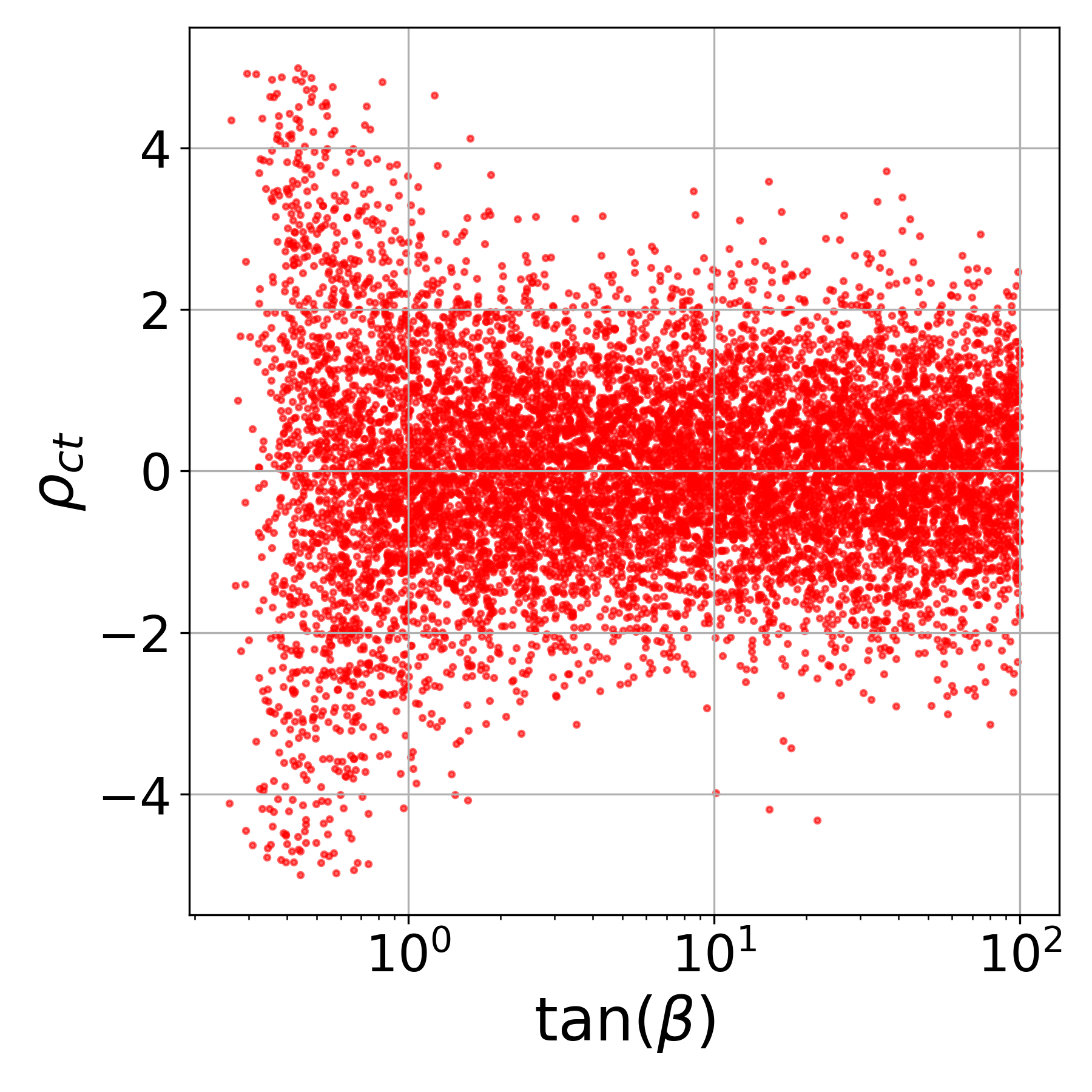}
        \caption{$\rho_{ct}$ as a function of $\tan{(\beta)}$.}
        \label{fig:Indep_rho_ct}
    \end{subfigure}
    \hfill
    \begin{subfigure}{0.47\textwidth}
        \centering
        \includegraphics[width=\textwidth]{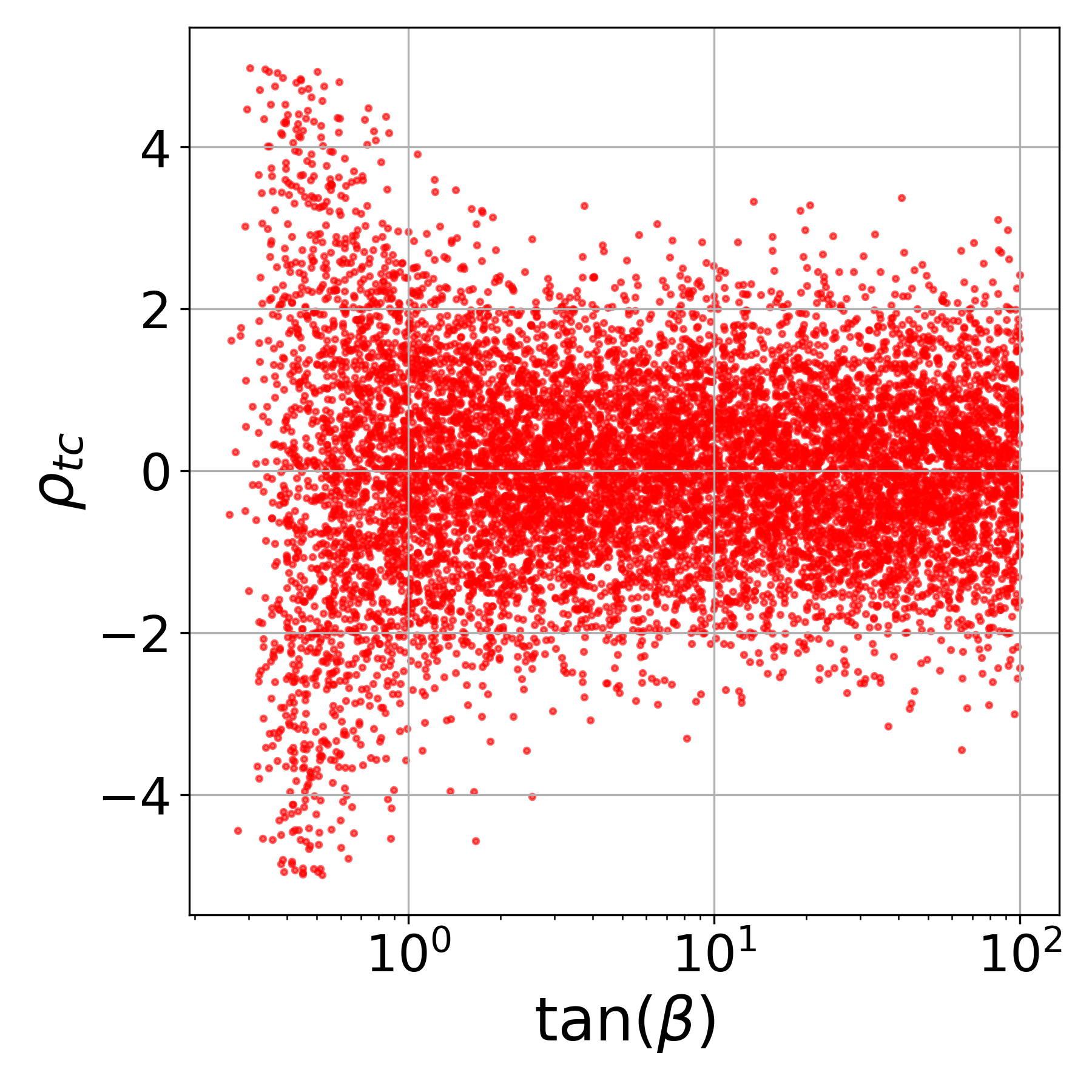}
        \caption{$\rho_{tc}$ as a function of $\tan{(\beta)}$.}
        \label{fig:Indep_rho_tc}
    \end{subfigure}
    \vspace{0.5em}
    \begin{subfigure}{0.65\textwidth}
        \centering
        \includegraphics[width=0.9\textwidth]{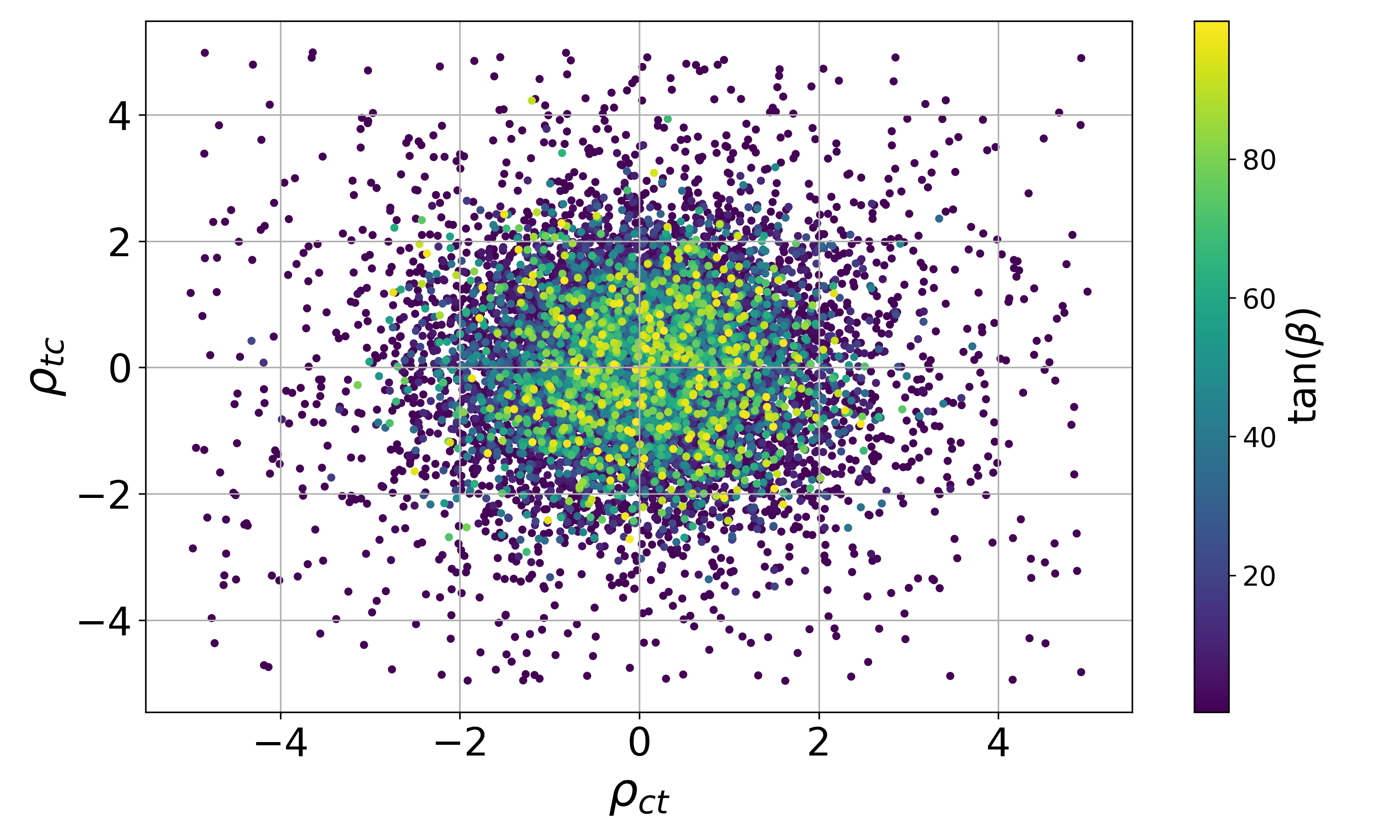}
        \caption{$\rho_{tc}$ as a function of $\rho_{ct}$. The color code denotes the value of $\tan{(\beta)}$.}
        \label{fig:Indep_both_rho}
    \end{subfigure}
    \caption{Correlation plots of $\rho^F$ and $\tan{(\beta)}$.}
    \label{fig:off_diag_rho_combined}
\end{figure}

The same conclusions hold for the FCNC off-diagonal entries of the $\rho$ matrices, as seen in Figs.~\ref{fig:off_diag_rho_combined}. Indeed,
Figs.~\ref{fig:Indep_rho_ct},~\ref{fig:Indep_rho_tc} and~\ref{fig:Indep_both_rho} clearly show that, within the scanned ranges displayed
in Tab.~\ref{tab:scanRanges}, there are no visible correlations between $\rho_{tc}$, $\rho_{ct}$ and $\tan{(\beta)}$. Moreover, it is possible to widen then range for these couplings reaching values of $-2.0 \leq \rho_{ct}, \rho_{tc} \leq 2.0$. Thus we confirm that indeed
one may vary independently all the parameters in that table. 

An observation is in order: since in our model there is no physical distinction between $\Phi_1$ and $\Phi_2$ one would expect that very low or very
high values of $\tan(\beta)$ would be equally likely in our scans. However, 
Figs.~\ref{fig:Indep_rho_tt},~\ref{fig:Indep_rho_bb},~\ref{fig:Indep_rho_ct} and~\ref{fig:Indep_rho_tc} clearly show that, despite input values of
$\tan(\beta)$ as low as $10^{-3}$, only higher values of this variable appear. This enhancement of $\tan(\beta)$ is a relic of the generation of points
in our scan. These were produced by randomly generating values for the Yukawa matrices $\Gamma_1$ and $\Delta_1$, then calculating the corresponding 
$\Gamma_2$, $\Delta_2$ matrices using Eq.~\eqref{eq:yuk2}. If instead we give random values to $\Gamma_2$, $\Delta_2$ and calculate $\Gamma_1$,  
$\Delta_1$ in an analogous manner, we observe that smaller values of $\tan{(\beta)}$ are then obtained, and larger ones do not appear. This feature is therefore
a consequence of our numerical procedure and no physics is involved, nor indeed does it imply lack of generality in our calculation~\footnote{As already
mentioned, within this model $\tan(\beta)$ is not a physical parameter since no distinction exists between both doublets~\cite{Davidson:2005cw}. 
It is, however, a useful ``placeholder" variable for numerical scans.}.
We should also remark that the ranges of $\rho$'s for which we found no correlations are much larger than those displayed in Table~\ref{tab:scanRanges},
but recall that those latter intervals of variation are those for which all Higgs precision constraints and top quark bound are satisfied. 

\subsection{Dedicated Parameter Scans}
\label{sec:ded}

As has been observed before, the closer we are to the alignment limit ($c_{\beta - \alpha} \to 0$) the less stringent are the bounds on the
FCNC top couplings $\rho_{tq}$ and $\rho_{qt}$. In the course of our scan we also realised that $b\to s \gamma$ or $B-\bar{B}$ mixing constraints also
allowed for high values of those FCNC couplings. The model allows us then to perform a dedicated scan to obtain the largest contribution to the $t \bar c$- or 
$c \bar t$-final state. In particular, we see that we have the possibility (which would not occur within a Type-I, II, etc model) to ``switch off"
many decays of $A$ or $H$, making the single top FCNC final state the dominant decay channel, all the while keeping a high production cross section via gluon-gluon fusion. The reasoning goes like this:
\begin{itemize}
\item Taking $c_{\beta - \alpha} \simeq 0$ Higgs precision constraints for the 125 GeV scalar are automatically satisfied, regardless
    of the values of the $\rho$ parameters. It also suppresses the decays $H\to ZZ$, $H\to WW$ and $H\to hh$ when kinematically allowed.
\item By then setting $\rho_{bb}$, $\rho_{\tau\tau}$, $\rho_{cc}$, $\rho_{\mu\mu}$ to zero -- or with extremely small values -- suppresses the 
decays of $A$ or $H$ to those final states.
\item Taking $\rho_{tt}$ as large as allowed by the several constraints then allows us to have large gluon-gluon production cross sections
for both $A$ or $H$ as the top quark contribution to this process is dominant and grows with $|\rho_{tt}|^2$.
\item For $m_t + m_c \leq m_{A} \leq 2 m_t$ the ditop decay channel is kinematically closed, and the FCNC decay to a single top plus a $c$
quark may yield the dominant branching ratio. Likewise for $H$.
\end{itemize}
The large $\rho_{tt}$ values considered mean that loop decays, such as the $\gamma\gamma$ and $gg$ ones, may become very relevant and must be taken into account. 
These are rather extreme regions of the parameter
space, but they raise a very interesting possibility within this model, namely that the FCNC single top + $c$ decay becomes the dominant channel for either
$A$ or $H$, with large production cross sections possible. 
In this possibility, the main channels wherein one searches for extra scalars, i.e.~ditau, dibottom,
$ZZ$ or $WW$ decays, would be highly suppressed and only the FCNC channel would allow for the discovery of $A$ or $H$. We therefore undertook a dedicated scan in
this region of the parameter space, taking the mass of $A$ or $H$ (not necessarily both) to be between $m_t +m_c$ and $2 m_t$. We then follow the philosophy
outlined above and consider the scan ranges for the $\rho$ parameters given in Tab.~\ref{tab:DedscanRanges}.
\begin{table}[h!]
\centering
\begin{tabular}{cc}
\hline
\textbf{Parameter} & \textbf{Scan Range}  \\
\hline
$m_H$ & $\left[ 100, 1000 \right]$ / $\left[ 174, 340 \right]$ GeV \\
$m_A$ & $\left[ 174, 340 \right]$ / $\left[ 100, 1000 \right]$ GeV \\
$m_{H^{+}}$ & $\left[ 100, 1000 \right]$ GeV \\
$\cos{(\beta-\alpha)}$ & $\left[ -1,1 \right] \times 10^{-5}$ \\
$\tan{(\beta)}$ & $\left[ 0.8, 25 \right]$ \\
$m_{12}^2$ & $\left[ 10^{-3}, 5 \times 10^{5} \right]$ GeV² \\
$\lambda_6$ & $\left[ -1, 1 \right]$ \\
$\lambda_7$ & $\left[ -1, 1 \right]$ \\
$\rho_{cc}$ & 
$\left[ -1,1 \right] \times 10^{-5}$ \\
$\rho_{ct}$ & $\left[ -2.0, 2.0 \right] $ \\
$\rho_{tc}$ & $\left[ -2.0, 2.0 \right] $ \\
$\rho_{tt}$ & $\left[ -2.0, 2.0 \right]$ \\
$\rho_{ss}$ & $\left[ -1,1 \right] \times 10^{-5}$ \\
$\rho_{bb}$ & $\left[ -1,1 \right] \times 10^{-5}$ \\
$\rho_{\mu \mu}$ & $\left[ -1,1 \right] \times 10^{-5}$ \\
$\rho_{\tau \tau}$ & $\left[ -1,1 \right] \times 10^{-5}$ \\
\hline
\end{tabular}
\caption{Dedicated scan ranges for non-constant parameters.}
\label{tab:DedscanRanges}
\end{table}
In this way another 10.000 points were scanned and will be put together with the previous, more general scan when analyzing the results. 

\begin{figure}[h!]
    \centering
    \begin{subfigure}{0.49\textwidth}
        \centering
        \includegraphics[width=\textwidth]{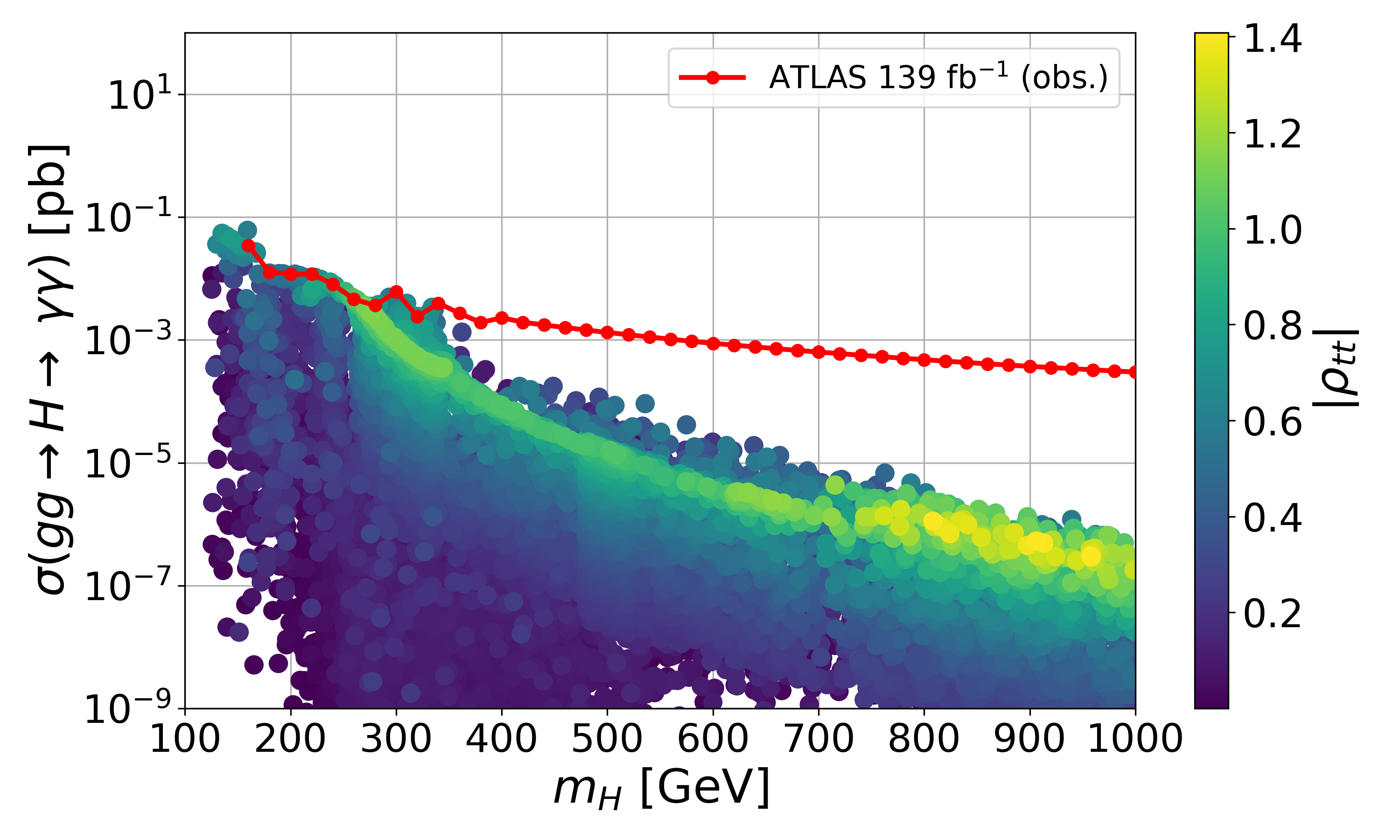}
        \caption{Cross section for the $\gamma \gamma$ final state with an intermediate non-SM-like CP-even scalar $H$ as a function of its mass $m_{H}$.}
        \label{fig:gamgamconsH}
    \end{subfigure}
    \hfill
    \begin{subfigure}{0.49\textwidth}
        \centering
        \includegraphics[width=\textwidth]{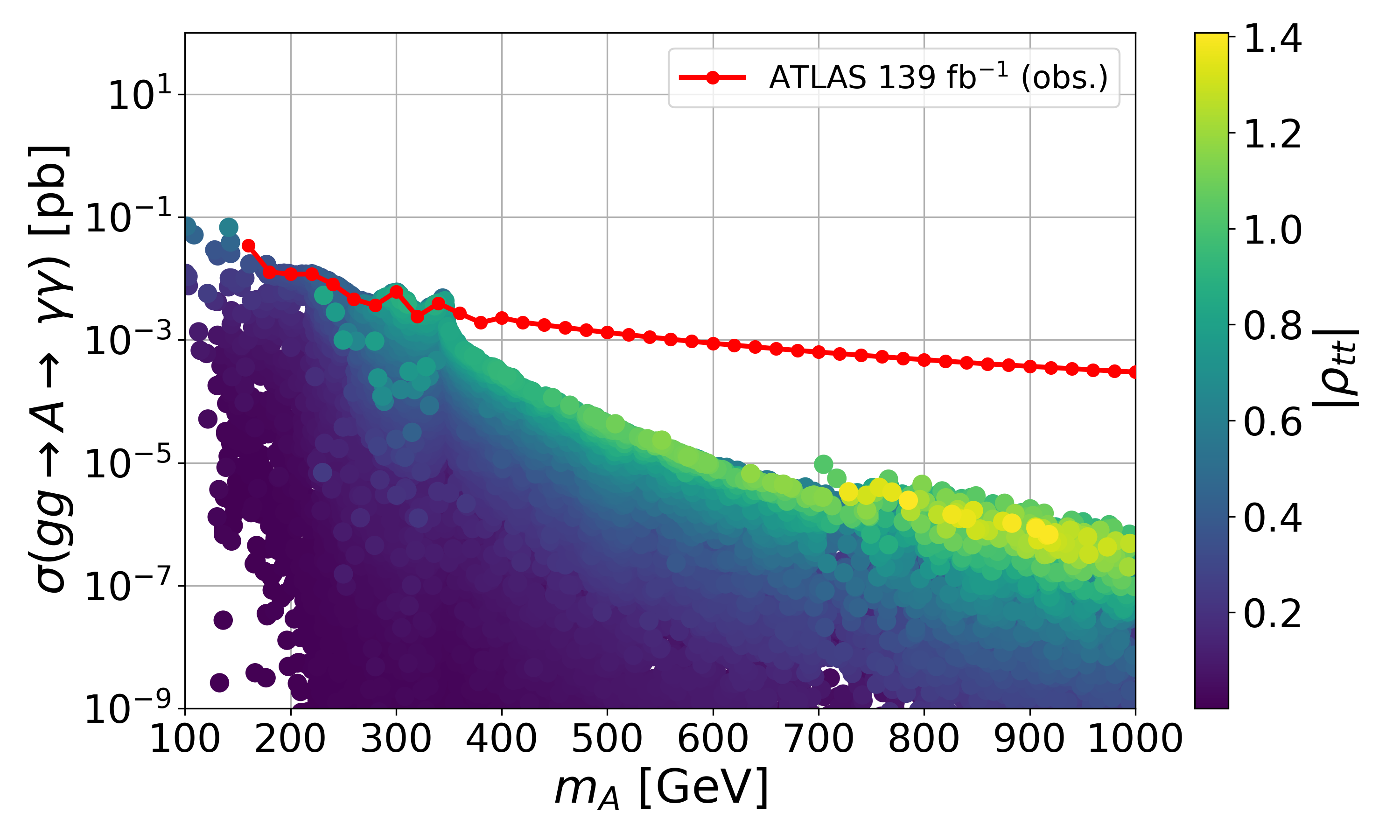}
        \caption{Cross section for the $\gamma \gamma$ final state with an intermediate non-SM-like CP-odd scalar $A$ as a function of its mass $m_{A}$.}
        \label{fig:gamgamconsA}
    \end{subfigure}
    \caption{Cross section for CP-even and CP-odd intermediate scalars and the $\gamma \gamma$ final state. The color bar indicates $\rho_{tt}$ that enters the cross section quadratically. Limits taken from \cite{2021136651}.}
    \label{fig:xs_gamgam}
\end{figure}

An interesting aspect arises when one considers the following question: is there an upper bound for the $\rho_{tt}$ parameter? Given that it
determines how large are the gluon-gluon production cross sections, how high can we push it? The answer turns out to be, at most about $\rho_{tt}=1.133$. 
This is due to experimental limits arising from searches for $H$ or $A$ in the diphoton channel. Indeed, in the dedicated scan range we are discussing, the 
signal rate in the diphoton channel, $\sigma(g g \rightarrow H/A \rightarrow \gamma \gamma )$, will grow as $\sim \rho_{tt}^4$.
In order to visualize this we show in Fig.~\ref{fig:gamgamconsH} and 
Fig.~\ref{fig:gamgamconsA} the values of the cross sections for the $\gamma\gamma$ final state from $H$ (left) and $A$ (right) production in gluon fusion compared to the ATLAS limits from \cite{2021136651}. 
As it can be observed, this mainly restricts the points that are in the mass range of interest of our dedicated scan. We still included a wider scanning range for $\rho_{tt}$ 
in Tab.~\ref{tab:DedscanRanges} to be certain we were probing the possibility of some unexpected suppressions. 
Finally, a comment about the magnitude of these $\rho$ couplings is in order. It may seem odd to investigate the possibility of them being larger than one as they 
seem to be essentially Yukawa couplings. But recall that in the Type-I and II 2HDM these couplings may be enhance by factors of $\tan\beta$ or $1/\tan\beta$, and scans on values 
of $\tan\beta$ up to 50 are common in the literature. Therefore, we will take these couplings as large as allowed by the current constraints.
Notice that one then expects possible enhancements of the cross sections for $bbH$ and $bbA$ production, but we will not study those channels in this paper.  

\subsection{Scalar Production Cross Sections}

In order to compute signal rates for the full processes $\sigma(gg \rightarrow h/H/A \rightarrow t \bar c /  \bar t c)$, the production can be split 
into the production cross section $\sigma(gg \rightarrow h / H / A)$ of the various Higgs bosons and the branching ratios 
BR$(h/H/A \rightarrow t \bar c /  \bar t c)$.
In the narrow-width approximation these quantities are then multiplied for each scalar particle. We have verified that in all of our scan results the
widths of the scalar particles are much smaller than their masses~\footnote{When studying the interactions of $A$ or $H$ in this model, we only 
accepted points for which $\Gamma_X/m_X \lesssim 15$\% for $X = A, H$.}, 
and therefore multiplying cross sections by branching ratios is a valid
approximation for this work. The production cross sections are computed with \texttt{SusHi-1.7.0} 
\cite{Harlander:2012pb,Harlander:2016hcx,Harlander:2002wh,Aglietti:2004nj,Harlander:2005rq,Bonciani:2010ms,Chetyrkin:2000yt} 
at next-to-next-to-leading-order (NNLO). 
Since \texttt{SusHi-1.7.0} does not have an implementation of the model considered in this work, the initial calculation was done within the
framework of the Type-I 2HDM which was then rescaled appropriately. This is done in the usual manner. Consider the diagram of the production of a Higgs boson as shown in Fig.~\ref{fig:ggHtriangle}:
\begin{figure}[ht]
    \centering

\begin{tikzpicture}
\begin{feynman}

\vertex (v1) at (0,1);
\vertex (v2) at (0,-1);
\vertex (v3) at (1.8,0);

\vertex[left=1.6cm of v1] (g1);
\vertex[left=1.6cm of v2] (g2);
\vertex[right=1.6cm of v3] (H);

\diagram*{
    (g1) -- [gluon, edge label=\(g\)] (v1),
    (g2) -- [gluon, edge label=\(g\)] (v2),

    (v1) -- [fermion, edge label'=$t/b$] (v2)
         -- [fermion, edge label'=$t/b$] (v3)
         -- [fermion, edge label'=$t/b$] (v1),

    (v3) -- [scalar, edge label={$h/H/A$}] (H),
};

\end{feynman}
\end{tikzpicture}

    \caption{Example of a Feynman diagram for Higgs production via gluon fusion.}
    \label{fig:ggHtriangle}
\end{figure}
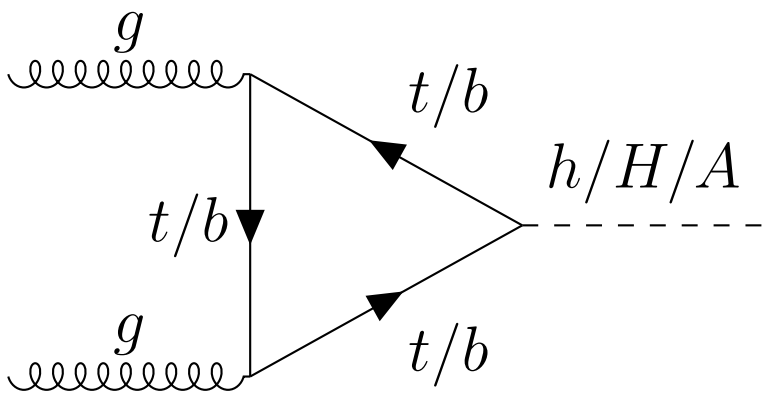
Since gluons do not change flavor in the Type-I 2HDM or in the model we are studying here, we only have to modify the couplings
of $t/b $ and $\bar t /\bar b$ to a  scalar $h/H/A$ via the respective coupling modifiers. The interference between top and bottom contributions to the 
total cross section is then also rescaled appropriately. 
In order to take into account the different Yukawa couplings, the additional coupling modifiers for $t$- and $b$-quarks are chosen 
such that the respective Type-I-2HDM-coupling is canceled and the correct coupling is multiplied. Namely, both coupling modifiers for the scalars 
used in \texttt{SusHi} are calculated via
\be
        \kappa_{hbb}^{\texttt{SusHi}} = \left( \frac{c_{\alpha}}{s_{\beta}} \right)^{-1} \left( s_{\beta - \alpha} + \frac{c_{\beta - \alpha} \rho_{bb} v}{\sqrt{2} m_b}\right) \; ,
        \label{eq:hbb_coupmod}
\ee
\be
        \kappa_{htt}^{\texttt{SusHi}} = \left( \frac{c_{\alpha}}{s_{\beta}} \right)^{-1} \left( s_{\beta - \alpha} + \frac{c_{\beta - \alpha} \rho_{tt} v}{\sqrt{2} m_t}\right) \; ,
        \label{eq:htt_coupmod}
\ee
\be
        \kappa_{Hbb}^{\texttt{SusHi}} = \left( \frac{s_{\alpha}}{s_{\beta}} \right)^{-1} \left( c_{\beta - \alpha} - \frac{s_{\beta - \alpha} \rho_{bb} v}{\sqrt{2} m_b}\right) \; ,
        \label{eq:Hbb_coupmod}
\ee
\be
        \kappa_{Htt}^{\texttt{SusHi}} = \left( \frac{s_{\alpha}}{s_{\beta}} \right)^{-1} \left( c_{\beta - \alpha} - \frac{s_{\beta - \alpha} \rho_{tt} v}{\sqrt{2} m_t}\right) \; ,
        \label{eq:Htt_coupmod}
\ee
\be
        \kappa_{Abb}^{\texttt{SusHi}} = \left( - \cot{(\beta)} \right)^{-1} \left( - \frac{v \rho_{bb}}{\sqrt{2}m_b} \right) \; ,
        \label{eq:Abb_coupmod}
\ee
\be
        \kappa_{Att}^{\texttt{SusHi}} = \left( \cot{(\beta)} \right)^{-1} \frac{v \rho_{tt}}{\sqrt{2}m_t} \; .
        \label{eq:Att_coupmod}
\ee
This computation is done for each parameter point individually to ensure we calculate the production cross section correctly within the presented model.
Therefore, though we use the \texttt{SusHi} Type-I implementation, both top and bottom coupling modifiers are scaled differently, as required in 
our model.

\section{Scan Results}
\label{sec:res}

In this section we analyse the results of the parameter scan of our model, following the procedure described in the previous sections.
We remind the reader that all figures from now on include points in the parameter space which satisfy all theoretical and experimental constraints,
including Higgs precision data and extra scalar search bounds taken from \texttt{HiggsTools}~\cite{Bahl_2023}. We will concentrate on FCNC interactions mixing the top and charm quarks, disregarding those involving the up quark. With this we will probe regions of the parameter space for which the branching ratios
BR$(A\to tc)$ or BR$(H\to tc)$~\footnote{From  now on, we use the notation $X\to tc$ to denote both decays $X\to \bar{t}c$ and $X\to c\bar{t}$. Given that 
we are considering no CP violating interactions, the branching ratios for both of these decays are equal.} are maximal, which would imply suppressed decays to a top plus an up quark. Further, we wish to consider the possibility of $c$-tagging being used in the analyses of our results.

\subsection{FCNC Branching Ratios}
\label{sec:BRs}

\begin{figure}[h]
\begin{tabular}{cc}
\includegraphics[height=5cm,angle=0]{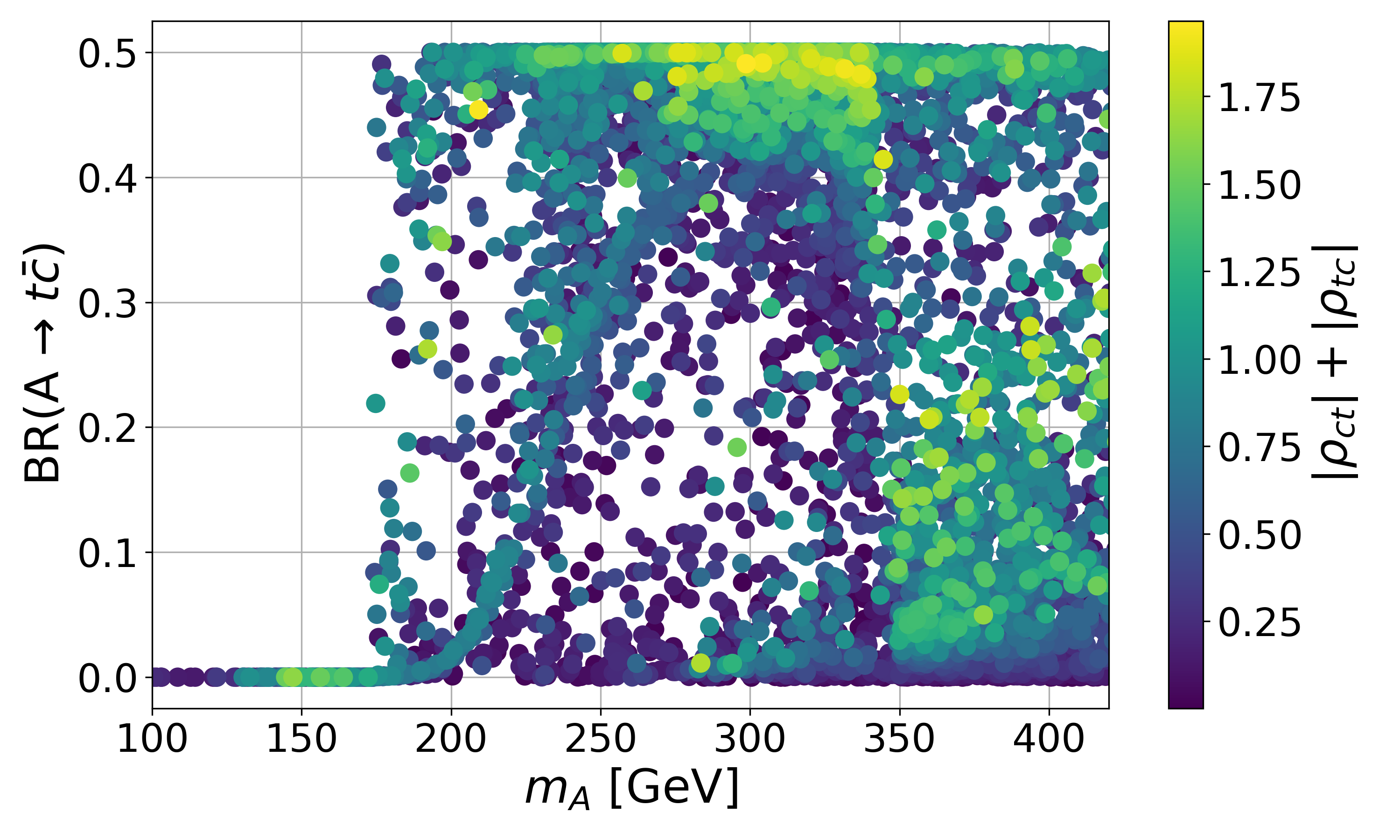}&
\includegraphics[height=5cm,angle=0]{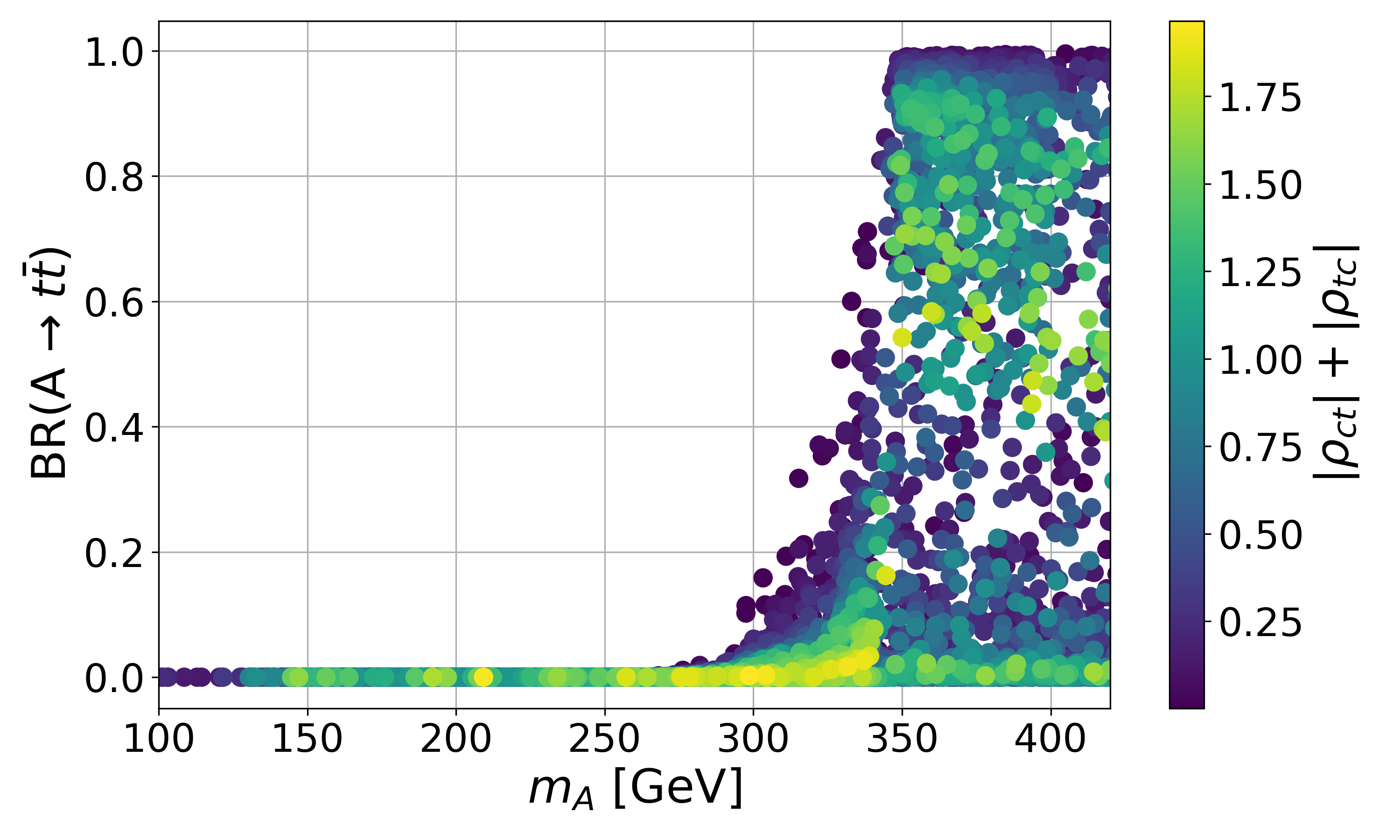}\\
 (a) & (b)
\end{tabular}
\caption{Branching ratios for the decays 
(a) $A\to t\bar{c}$ and (b) $A\to t\bar{t}$, as a function of the pseudoscalar mass $m_{A}$.
}
\label{fig:BRA}
\end{figure}

We are interested in the possibility of FCNC interactions of neutral scalars within the 2HDM being observed at the LHC, therefore we need
to understand how large they can be. In Fig.~\ref{fig:BRA}(a) we show the FCNC branching ratio for the decay $A\to t\bar{c}$ as a function of the
pseudoscalar mass; for comparison, in Fig.~\ref{fig:BRA}(b) the branching ratio for $A\to t\bar{t}$ is shown for the same set of points.
As expected, and even if we allowed for off-shell quarks being produced, non-zero points for BR$(A\to t\bar{c})$ only become meaningful for $m_A$ values 
larger than $m_t + m_c$, and in the same way BR$(A\to t\bar{t})$ only increases significantly for $m_A>2 m_t$. The colour bars in both plots show that 
larger values of BR$(A\to t\bar{c})$ are obtained, as expected, for larger values of the FCNC couplings $\rho_{tc}$ and $\rho_{ct}$. And as
expected, points with BR$(A\to t\bar{t})$ closer to 1 correspond to smaller values for these same couplings (corresponding obviously to larger values for
the coupling $\rho_{tt}$). We see that we can reach, for any mass $m_A \geq m_t + m_c$, a maximum value of 0.5 for BR$(A\to t\bar{c})$. Since there is
no CP violation in the FCNC interactions studied, the branching ratio BR$(A\to c\bar{t})$ is identical to the one plotted, thus justifying that maximum
value reached. 

\begin{figure}[h]
\begin{tabular}{cc}
\includegraphics[height=5cm,angle=0]{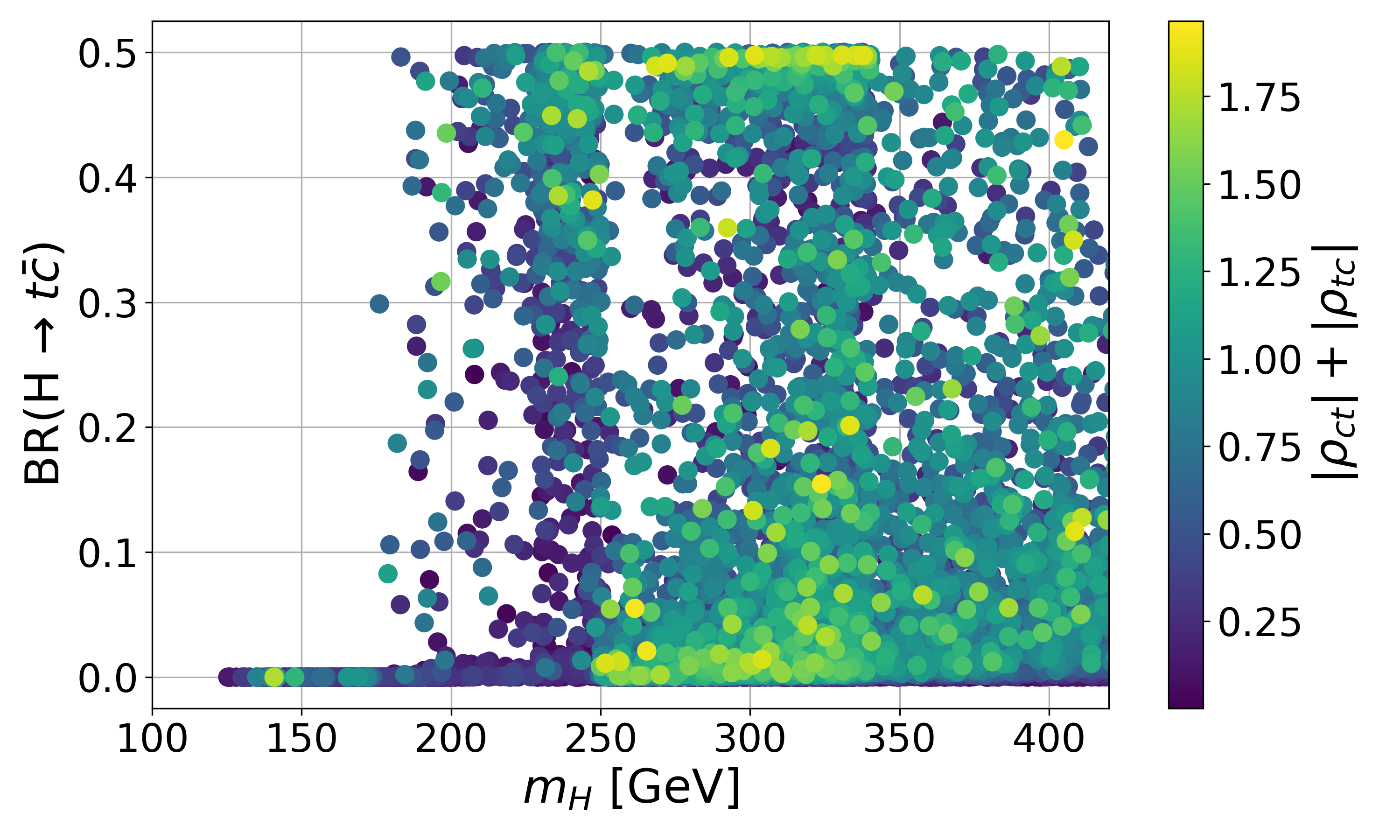}&
\includegraphics[height=5cm,angle=0]{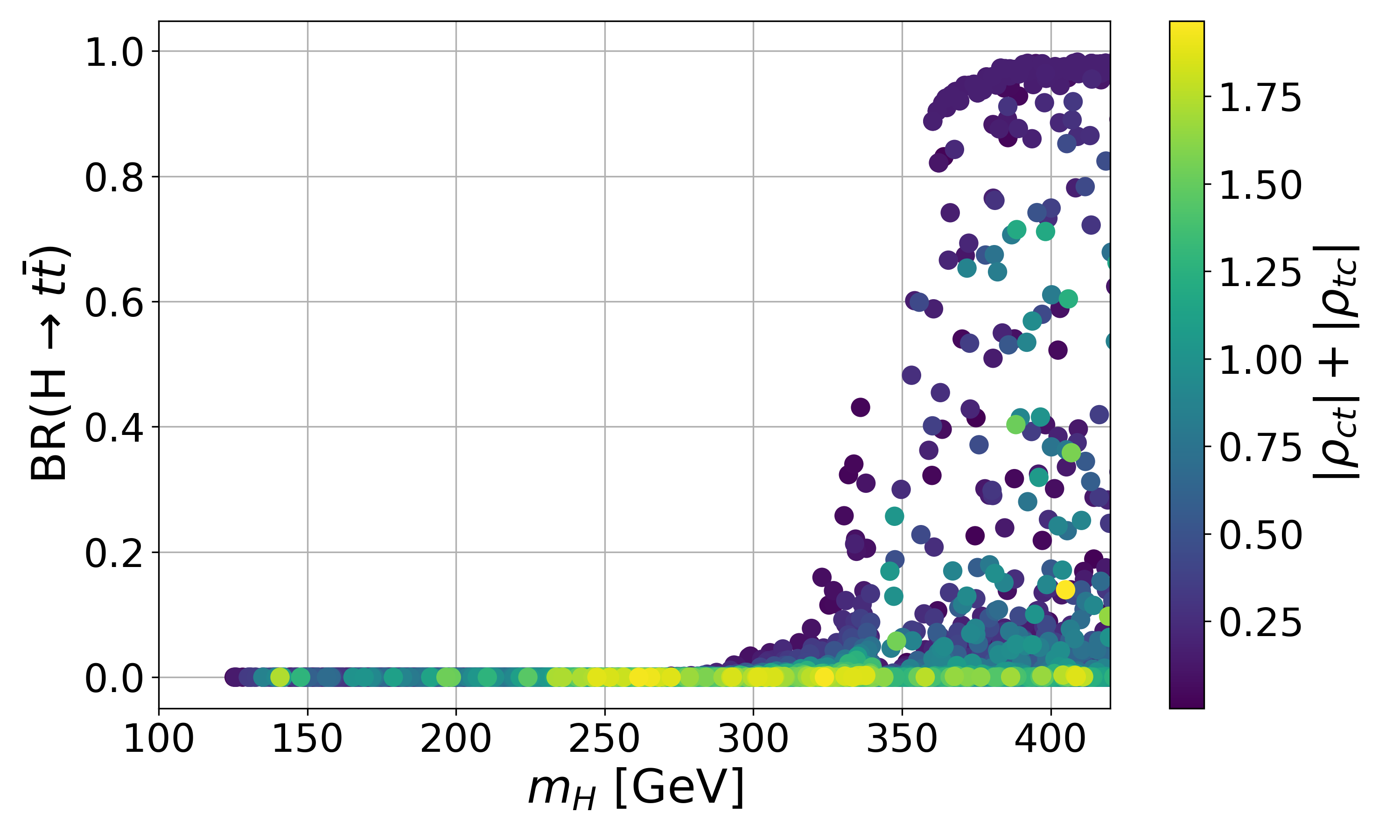}\\
 (a) & (b)
\end{tabular}
\caption{Branching ratios for the decays 
(a) $H\to t\bar{c}$ and (b) $H\to t\bar{t}$, as a function of the heavier CP-even mass $m_{H}$.
}
\label{fig:BRH}
\end{figure}

The same conclusions are reached for the decays of the heavier CP-even particle, $H$, shown in Figs.~\ref{fig:BRH} (a) and (b). 
Again, a wide region of the parameter space of the model is able to saturate the FCNC branching ratios. For completeness, we observe that saturated
FCNC branching ratios for $A$ or $H$ do not even necessitate very high values for the FCNC couplings $\rho_{tc}$ and $\rho_{ct}$. As discussed in 
section~\ref{sec:ded} when describing the dedicated scan, it is possible to choose regions of the parameter space for which all decay channels except $A/H\to tc$ 
are highly suppressed, thus making this the dominant branching ratio. 

\subsection{Signal Rates for $A$ and $H$}

Let us now look at the predicted signal rates for both the pseudoscalar $A$ and the heavier CP-even $H$ within this model, for non-FCNC 
final states. Recalling what we have already 
explained, the scan is performed with \texttt{ScannerS} including non-zero values for $\lambda_6$ and $\lambda_7$. Gluon fusion cross sections are 
computed with \texttt{SusHi} and decay widths/branching ratios computed with \texttt{HDECAY}. Signal rates for a given channel are obtained by multiplying 
the gluon fusion production cross section by the corresponding scalar branching ratio, an application of the narrow width approximation which we verified
is valid for all of our parameter space. Having passed the constraints from \texttt{HiggsTools}, we can be 
certain that all signal rates shown below conform to the latest experimental results.

In Fig.~\ref{fig:xs_A_various_final_states} we look at non-FCNC signal rates for the pseudoscalar $A$ for five interesting final states: 
$\mu^+\mu^-$, $t\bar{t}$, $\tau^+\tau^-$, $b\bar{b}$ and $Zh$.
\begin{figure}[h]
    \centering
    \begin{subfigure}[t]{0.49\textwidth}
        \centering
        \includegraphics[width=\textwidth]{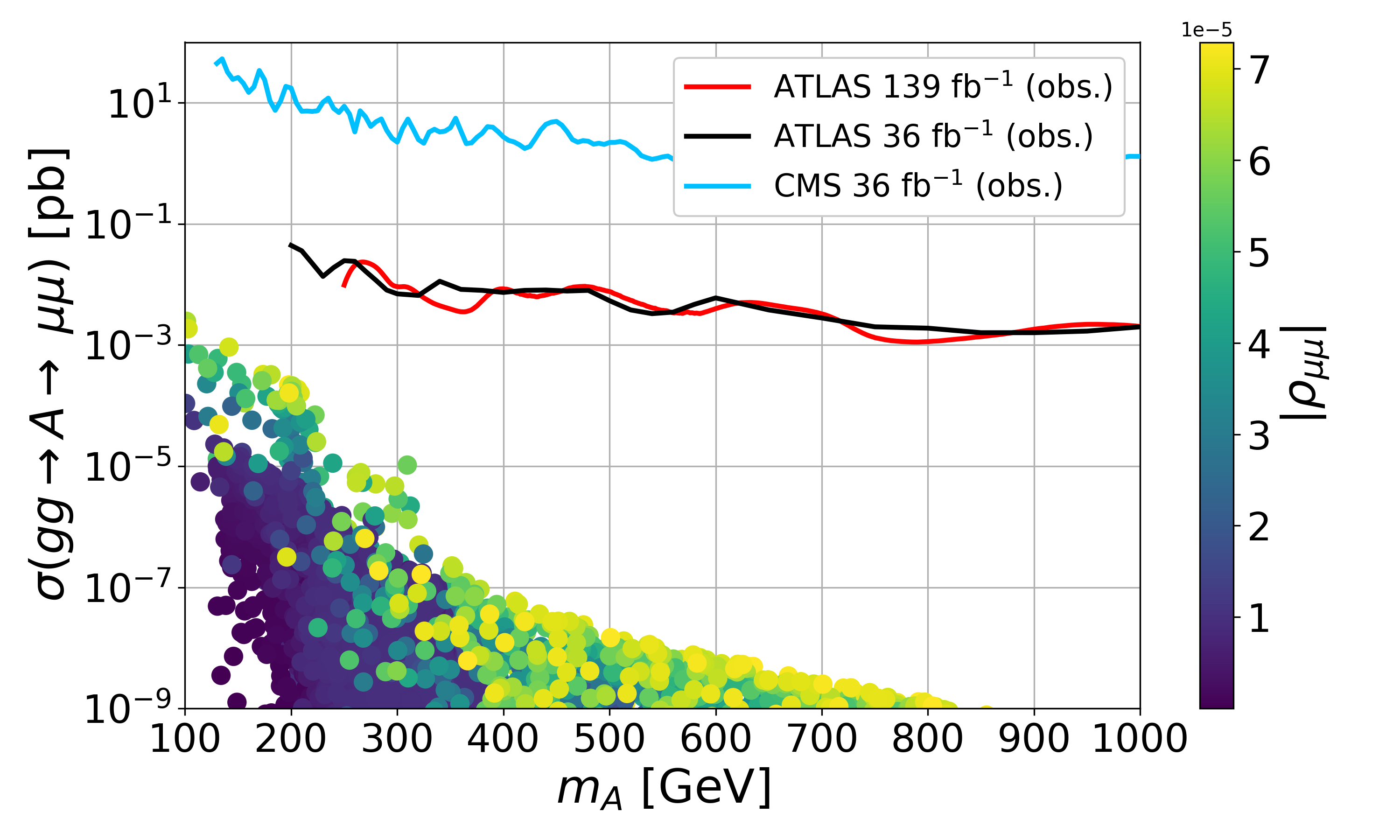}
        \caption{Pseudoscalar $\mu^{+} \mu^{-}$ signal rate as a function of $m_{A}$. The limits in red, black and blue are taken from \cite{Sirunyan_2019,2019,Aad_2019}, respectively.}
        \label{fig:xs_A_mumu}
    \end{subfigure}
    \hfill
    \begin{subfigure}[t]{0.49\textwidth}
        \centering
        \includegraphics[width=\textwidth]{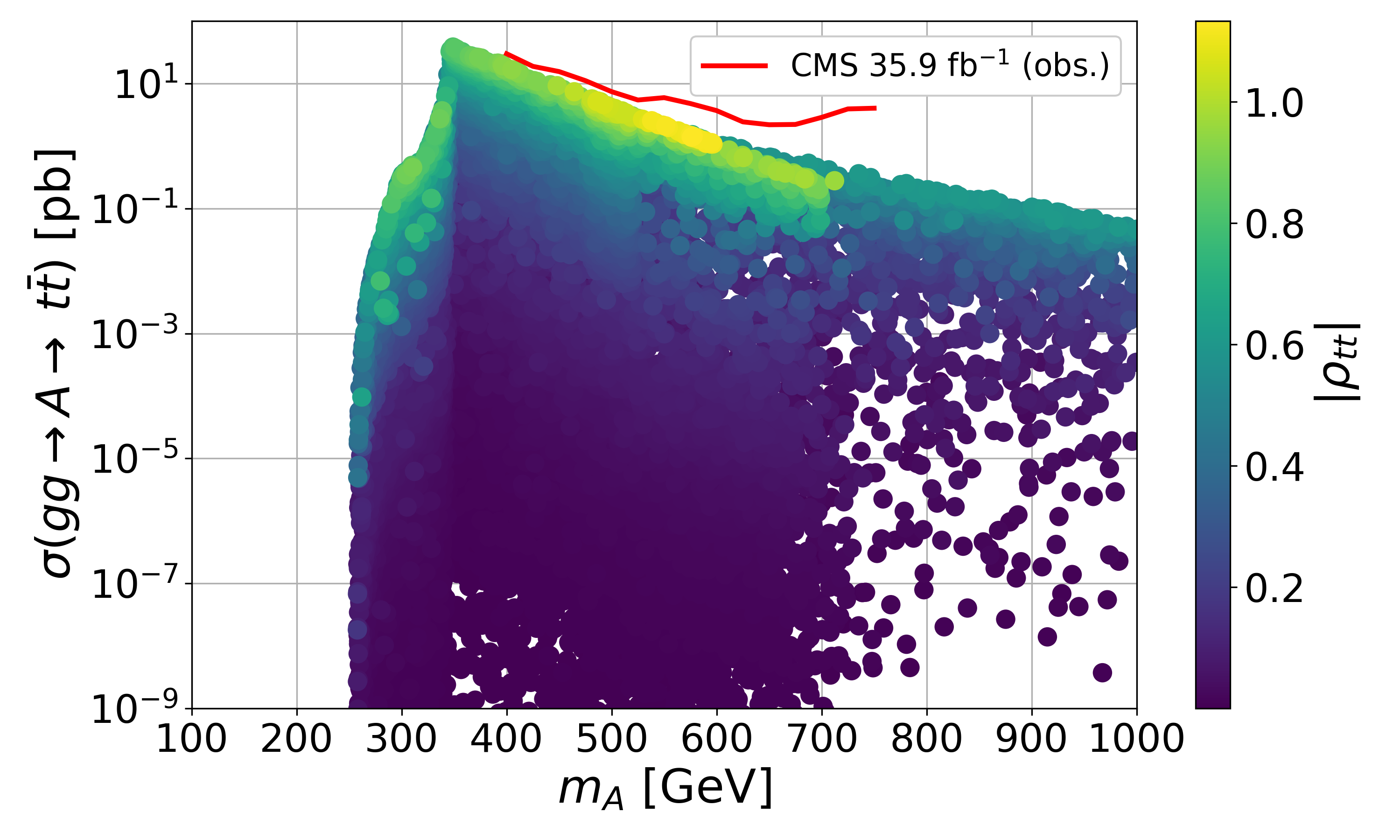}
        \caption{Pseudoscalar $t\bar{t}$ signal rate as a function of $m_{A}$. The limit is taken from \cite{CMS:2019pzc}.}
        \label{fig:xs_A_tt}
    \end{subfigure}
    \begin{subfigure}[t]{0.49\textwidth}
        \centering
        \includegraphics[width=\textwidth]{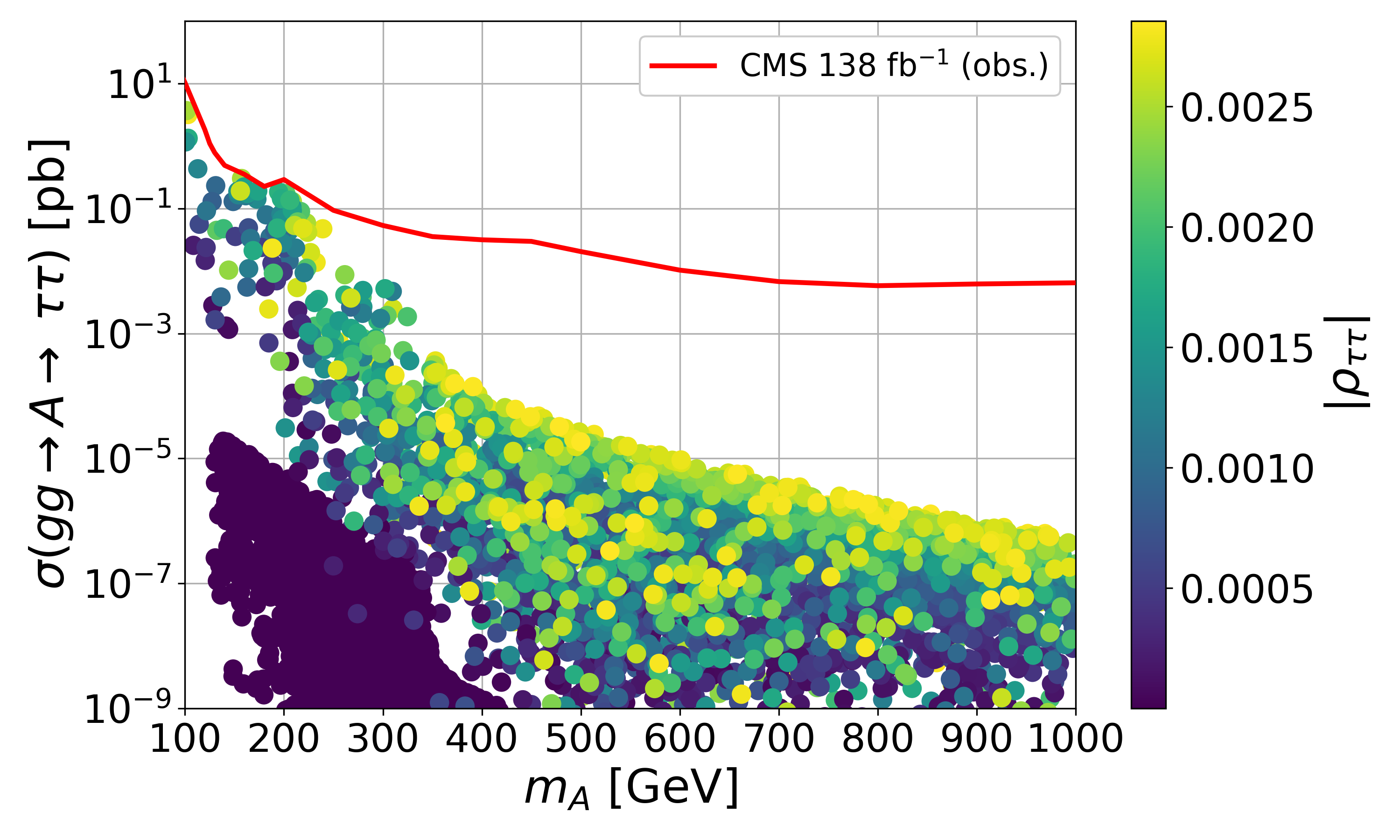}
        \caption{Pseudoscalar $\tau^{+} \tau^{-}$ signal rate as a function of  $m_{A}$. The limit is taken from \cite{CMS:2022goy,hepdata.128147}.}
        \label{fig:xs_A_tautau}
    \end{subfigure}
    \hfill
    \begin{subfigure}[t]{0.49\textwidth}
        \centering
        \includegraphics[width=\textwidth]{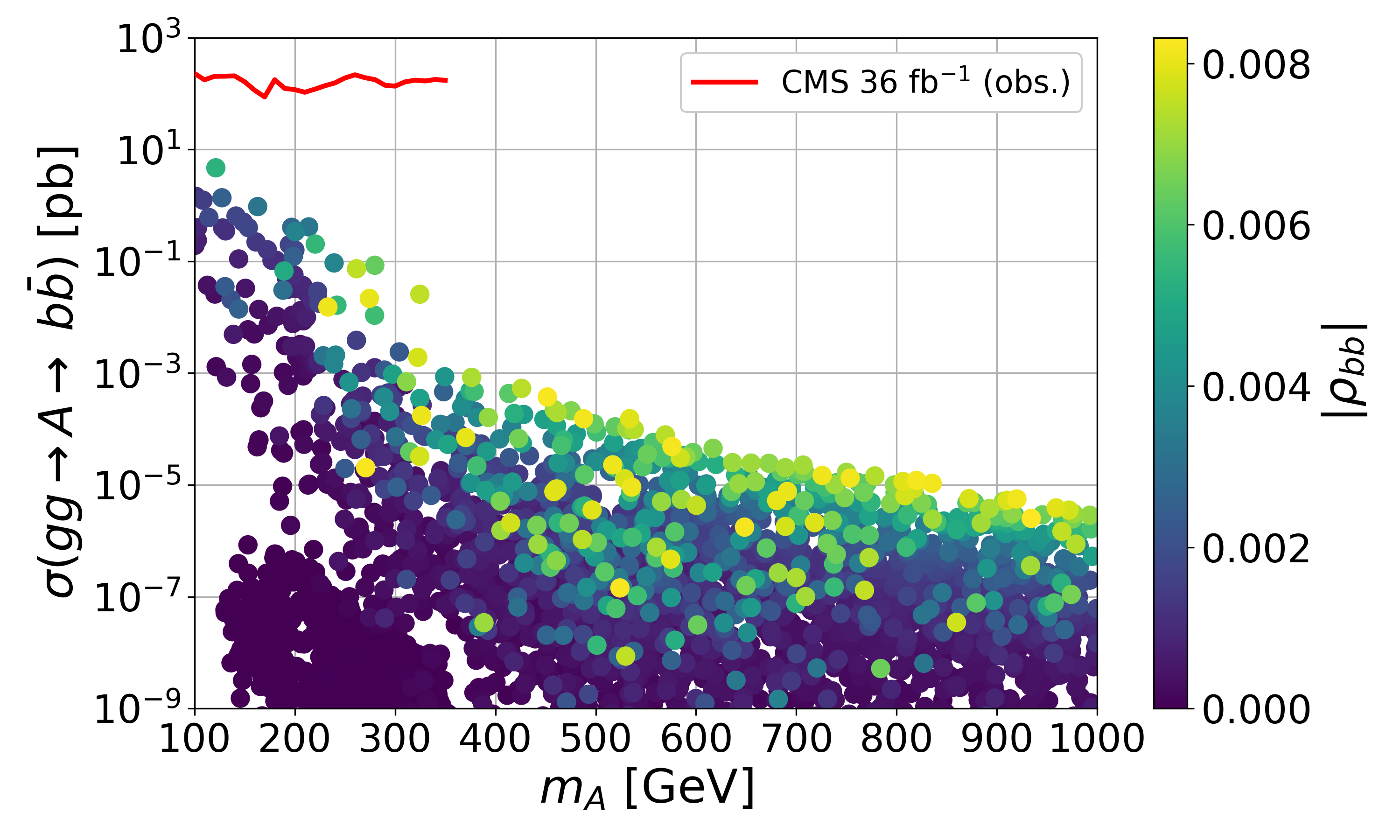}
        \caption{Pseudoscalar $b\bar{b}$ signal rate as a function of  $m_{A}$. The limit is taken from \cite{CMS:2018pwl}.}
        \label{fig:xs_A_bb}
    \end{subfigure}
\end{figure}
\begin{figure}[H]\ContinuedFloat 
    \centering
    \begin{subfigure}[t]{0.49\textwidth}
        \centering
        \includegraphics[width=\textwidth]{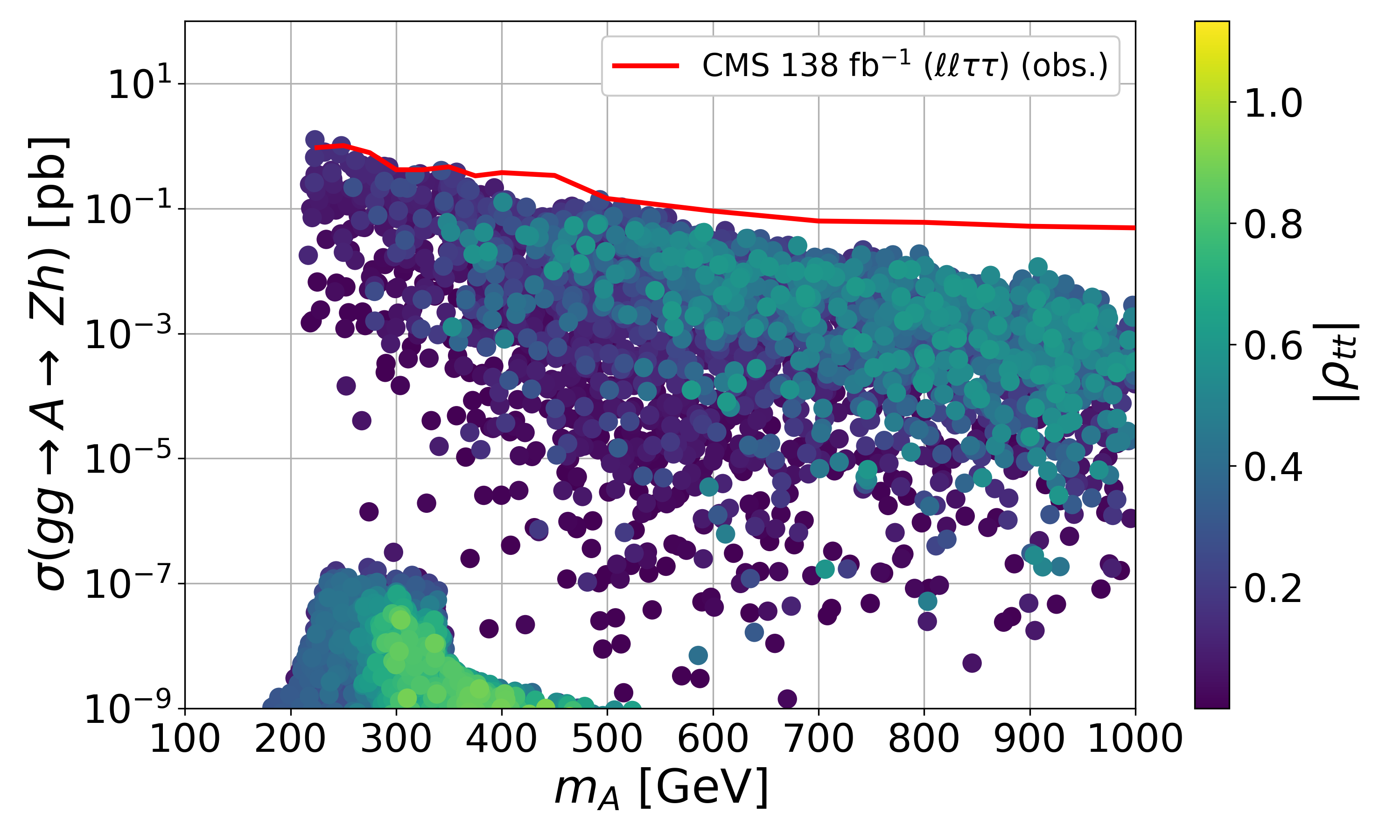}
        \caption{Pseudoscalar $Zh$ signal rate as a function of $m_{A}$. The limit is taken from \cite{CMS:2025bvl,hepdata.155628}.}
        \label{fig:xs_A_ZHl}
    \end{subfigure}
\caption{Scatter plots for signal rates for different non-FCNC final states with an intermediate non-SM-like CP-odd scalar $A$. 
The color bar indicates the value of the corresponding Yukawa coupling $\rho$.}
    \label{fig:xs_A_various_final_states}
\end{figure}
As expected, for the low mass region ($m_A \lesssim 200$ GeV) the most relevant signal rates are those for lighter final state particles, 
namely $\mu^{+} \mu^{-}$, $\tau^{+} \tau^{-}$ and $b \bar b$. We also observe that these signal rates grow with the mass of the particles in the final 
state, a consequence of the fact that the Yukawa interactions of $A$ to these fermions is directly proportional to their mass. The signal rates
also grow with the $\rho$ coupling corresponding to each of the final states represented. For the $t\bar{t}$ final state, Fig.~\ref{fig:xs_A_tt},
notice that the signal rate has non-zero values for $m_A < 2m_t$, due to \texttt{HDECAY} including off-shell top quarks in the decays of $A$.  
This signal rate grows with $\rho_{tt}^4$, with maximum values of $38.31$ pb at the $t\bar{t}$ threshold. Finally, the $Zh$ 
final state, Fig.~\ref{fig:xs_A_ZHl}, also includes non-zero values for $m_A < m_Z + m_h$ due to off-shell contributions being considered,
but only becomes meaningful above that mass threshold. This channel includes some sizeable signal rates for pseudoscalar masses 
below $\sim 350$ GeV, though the branching ratio BR$(A\to Zh)$ is suppressed in the alignment limit, due to the $AZh$ vertex being 
proportional to $c_{\beta -\alpha}$. See~\cite{Dutta:2026tbc} for an in-depth analysis of this channel in a Type-I and II 2HDM. 

Finally, note that the isolated points with very small signal rates in Figs.~\ref{fig:xs_A_tautau},~\ref{fig:xs_A_bb} and \ref{fig:xs_A_ZHl} correspond to the 
dedicated parameter space scan, for which the corresponding decays are highly suppressed (such a region would also be present in the dimuon
plot if not for the lower limit imposed in the vertical axis). 

\begin{figure}[!h]
    \centering
    \begin{subfigure}[t]{0.49\textwidth}
        \centering
        \includegraphics[width=\textwidth]{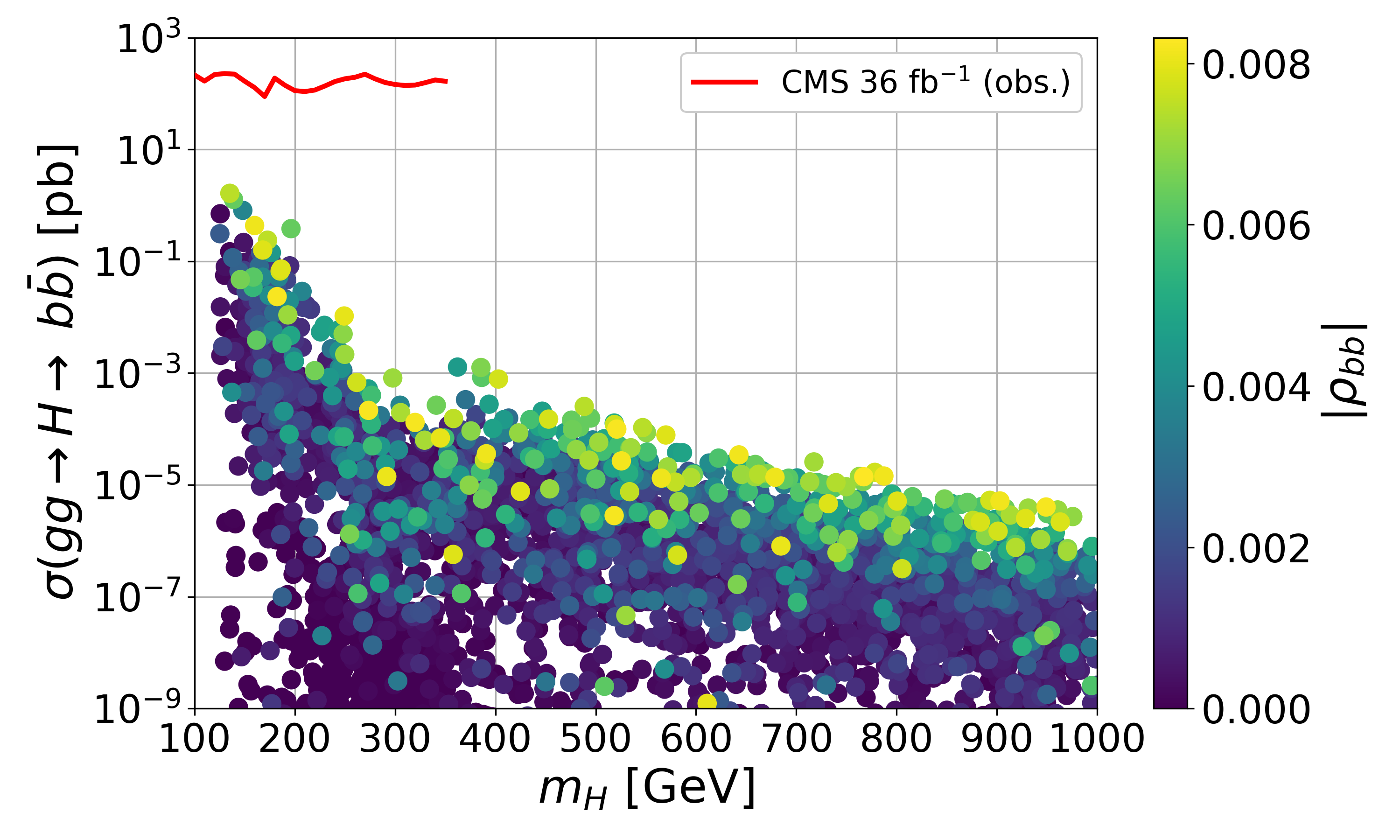}
        \caption{Heavier CP-even scalar $b\bar{b}$ signal rate as a function of $m_{H}$. The limit is taken from \cite{CMS:2018pwl}.}
        \label{fig:xs_H_bb}
    \end{subfigure}
    \hfill
    \begin{subfigure}[t]{0.49\textwidth}
        \centering
        \includegraphics[width=\textwidth]{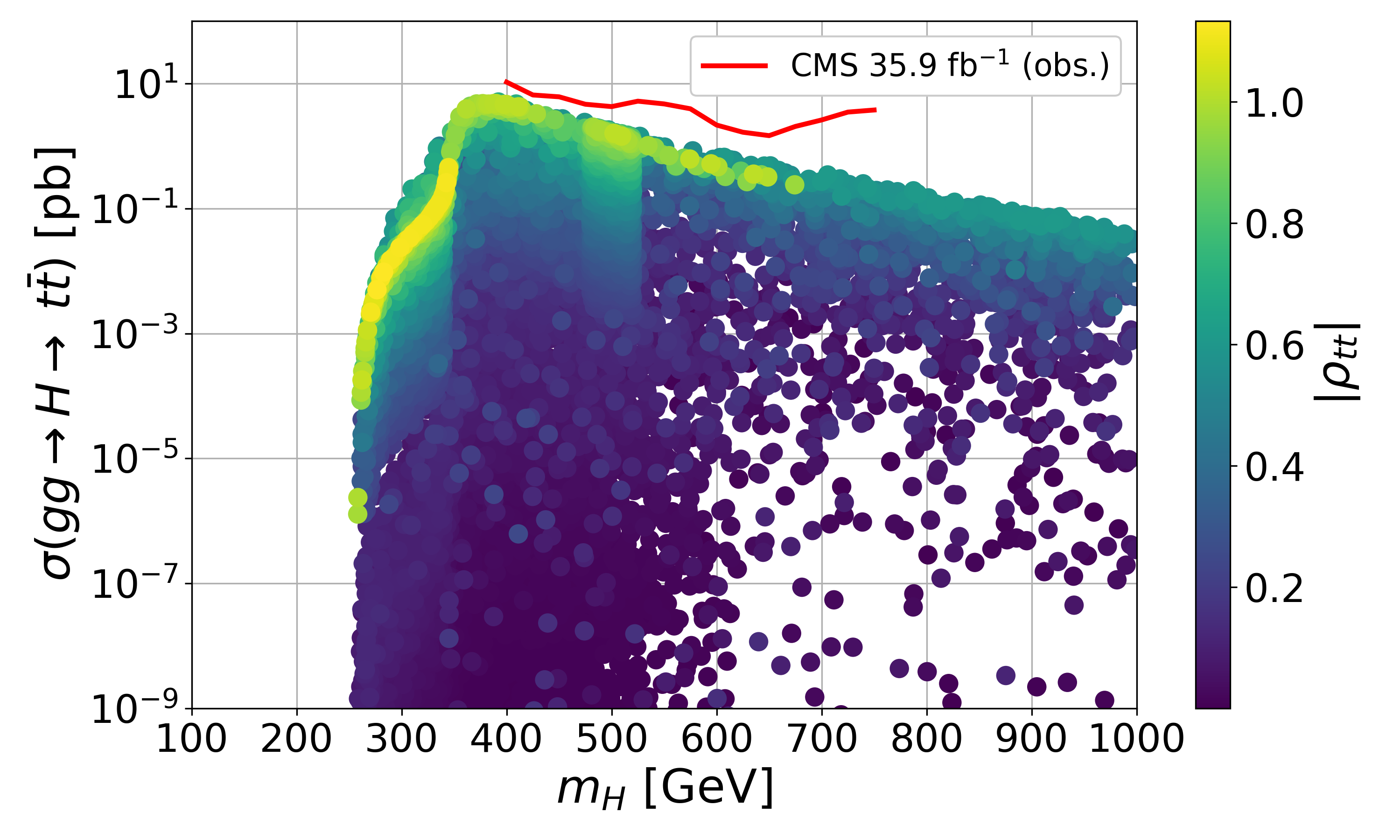}
        \caption{Heavier CP-even scalar $t\bar{t}$ signal rate as a function of $m_{H}$. The limit is taken from \cite{CMS:2019pzc}.}
        \label{fig:xs_H_tt}
    \end{subfigure}
    \begin{subfigure}[t]{0.49\textwidth}
        \centering
        \includegraphics[width=\textwidth]{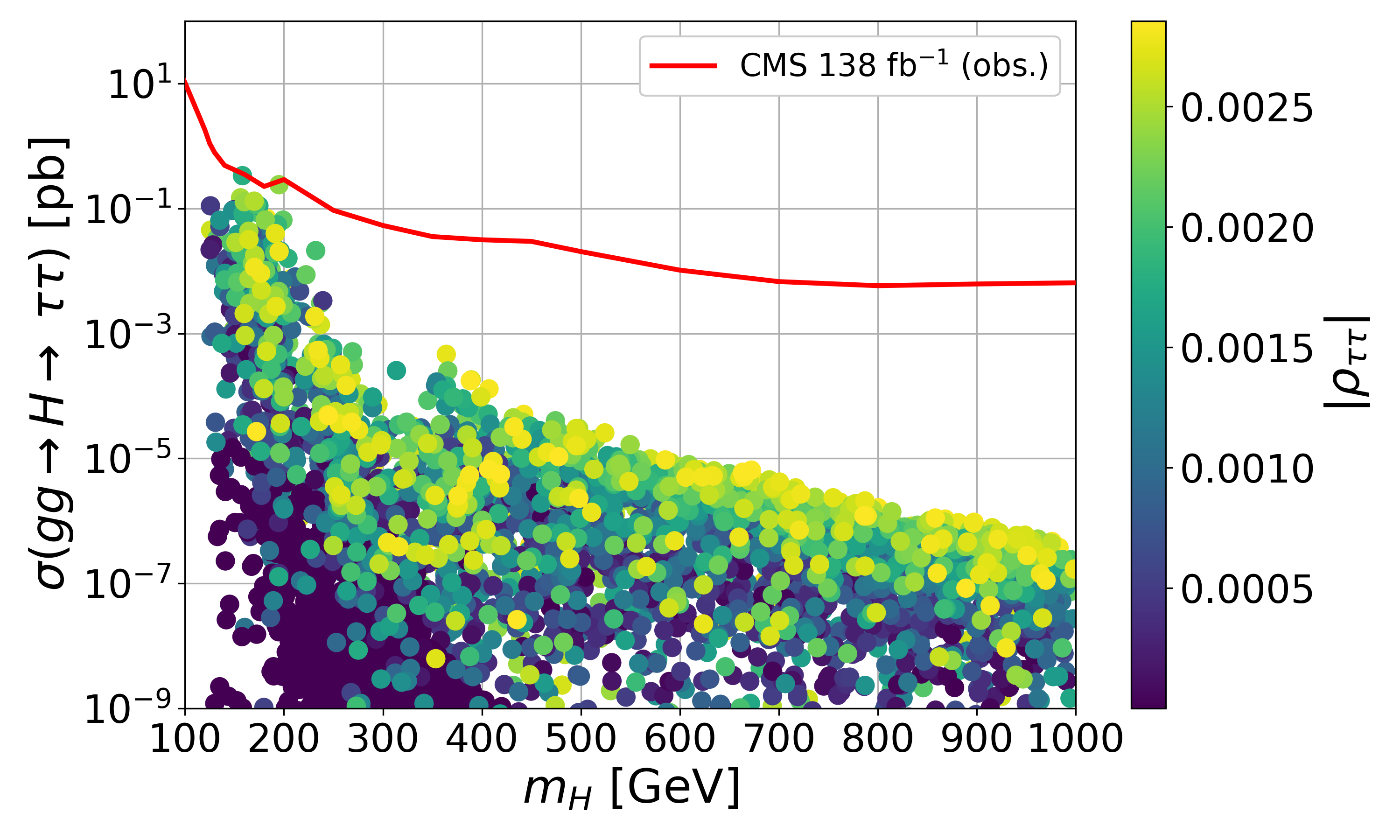}
        \caption{Heavier CP-even scalar $\tau^+\tau^-$ signal rate as a function of $m_{H}$. The limit is taken from \cite{CMS:2022goy,hepdata.128147}.}
        \label{fig:xs_H_tautau}
    \end{subfigure}
    \hfill
    \begin{subfigure}[t]{0.49\textwidth}
        \centering
        \includegraphics[width=\textwidth]{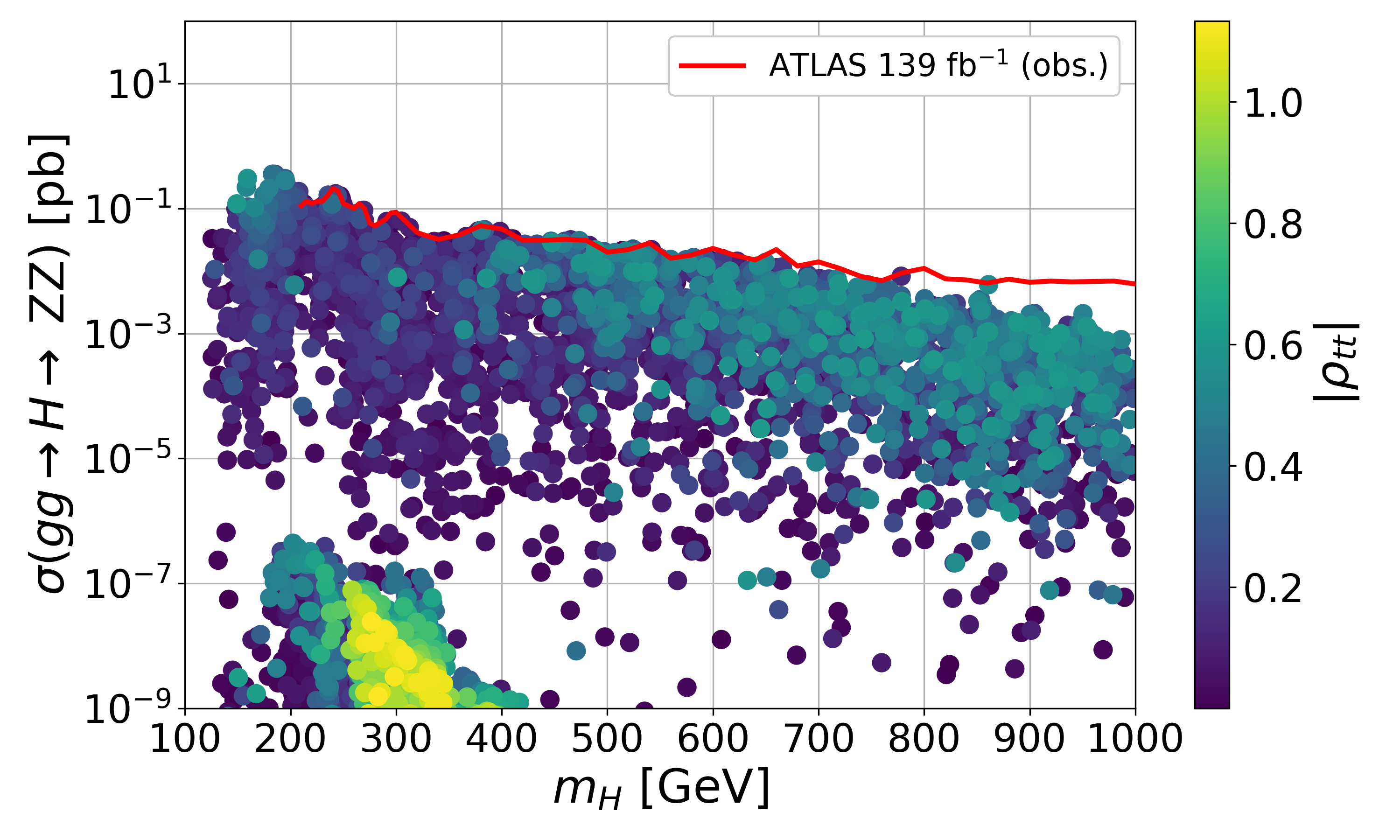}
        \caption{Heavier CP-even scalar $ZZ$ signal rate as a function of $m_{H}$. The limit is taken from \cite{ATLAS:2020tlo}.}
        \label{fig:xs_H_ZZ}
    \end{subfigure}
    \begin{subfigure}[t]{0.49\textwidth}
        \centering
        \includegraphics[width=\textwidth]{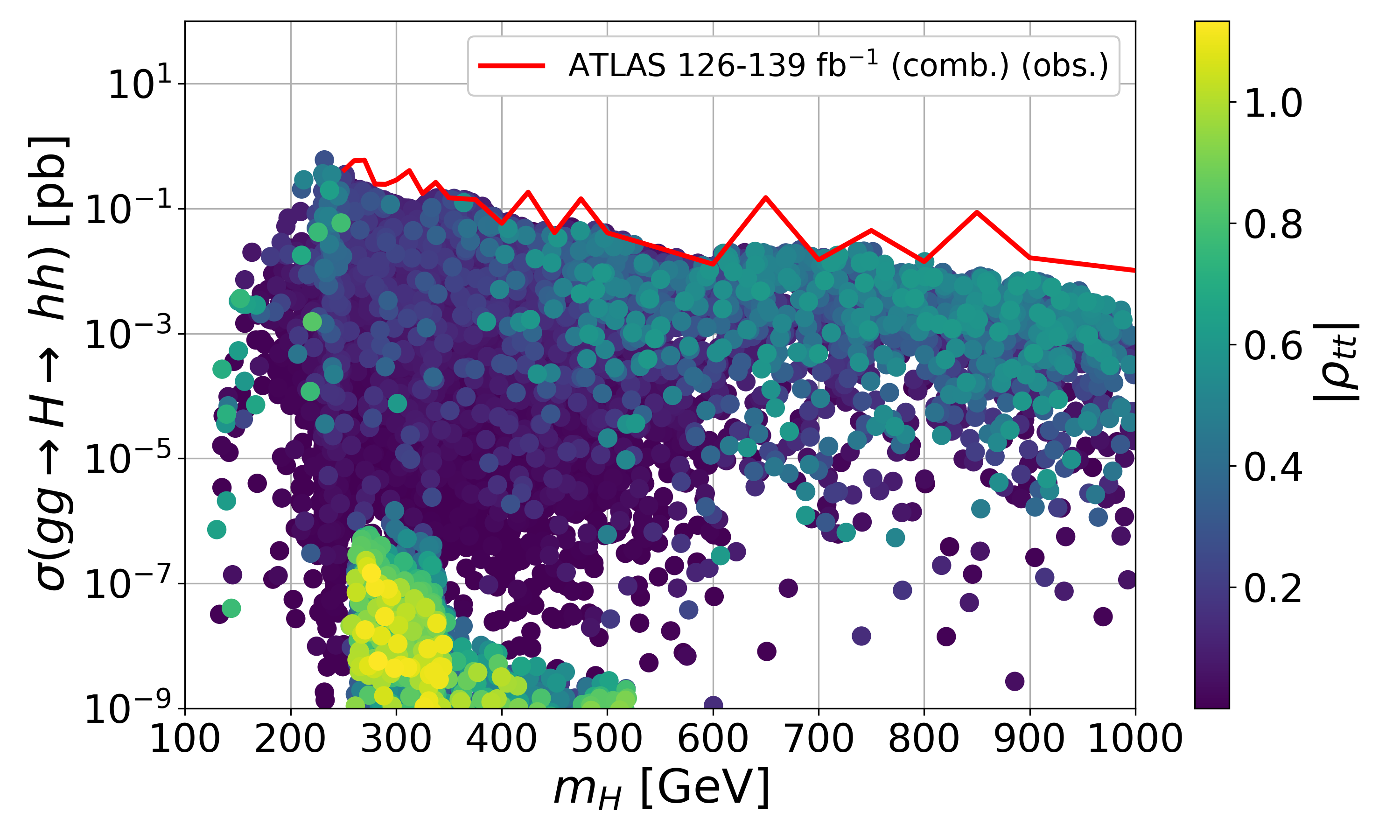}
        \caption{Heavier CP-even scalar $hh$ signal rate as a function of $m_{H}$. The limit is taken from \cite{ATLAS:2023vdy}.}
        \label{fig:xs_H_hh}
    \end{subfigure}
    \hfill
    \begin{subfigure}[t]{0.49\textwidth}
        \centering
        \includegraphics[width=\textwidth]{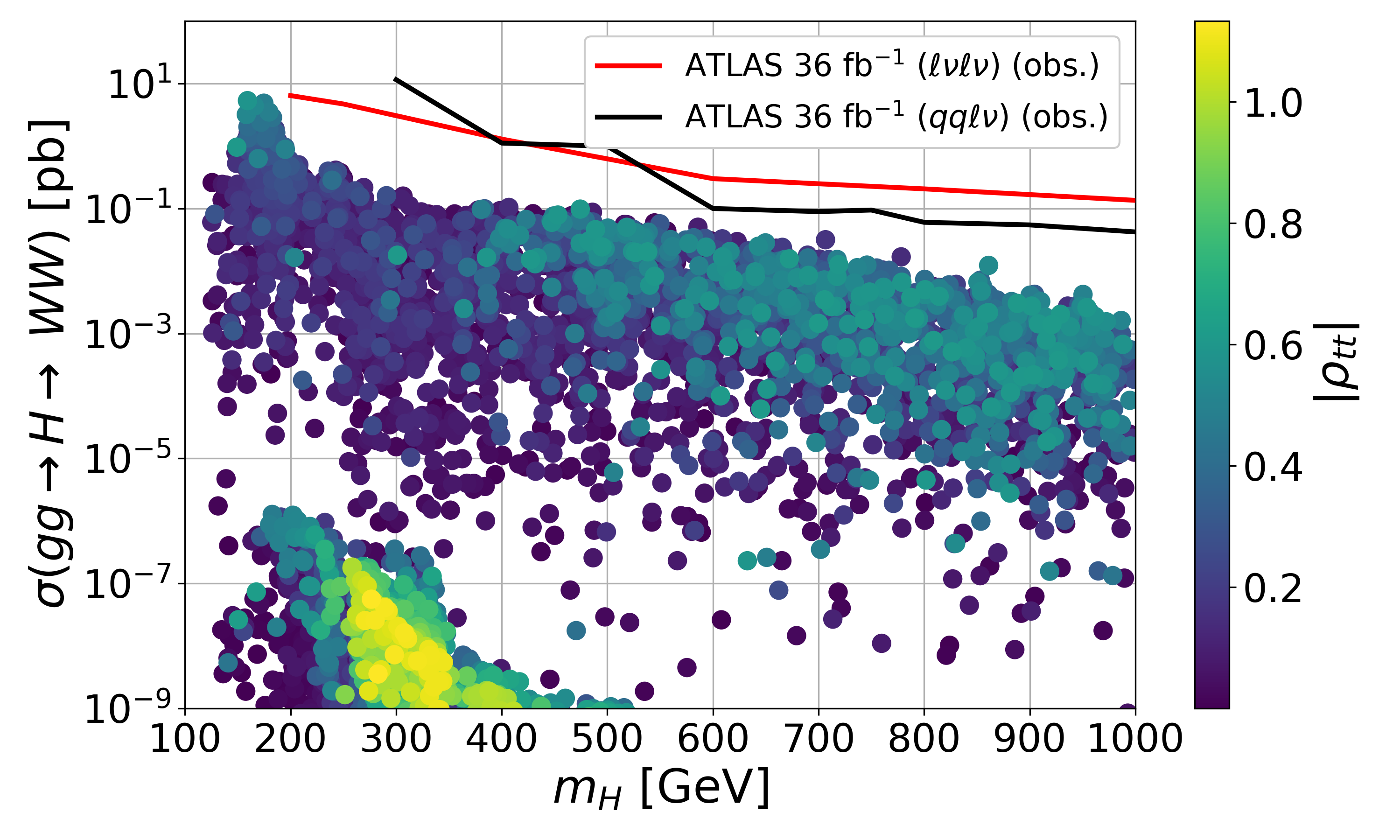}
        \caption{Heavier CP-even scalar $W^+W^-$ signal rate as a function of its mass $m_{H}$. The limits in red and black are taken from \cite{2018_,2018}, respectively.}
        \label{fig:xs_H_WW}
    \end{subfigure}
    \caption{Scatter plots for signal rates for different non-FCNC final states with an intermediate non-SM-like CP-even scalar $H$. 
The color bar indicates the value of the corresponding Yukawa coupling $\rho$.}
\label{fig:xs_H_various_final_states}
\end{figure}

Analogous results are shown in Fig.~\ref{fig:xs_H_various_final_states} for the heavier CP-even $H$ signal rates for several final states,
to wit $b\bar{b}$, $t\bar{t}$, $\tau^+\tau^-$ and $ZZ$.
We observe the same features -- low mass region with signal rates dominated by lighter particle final states; off-shell decays suppressing
cases where $m_H$ is inferior to final particle masses; and signal rates for a given channel growing with the corresponding $\rho$ 
coupling. It is worth comparing the maximum values of the signal rates for $A$ and $H$ for common channels ($b\bar{b}$, $t\bar{t}$ and
$\tau^+\tau^-$). We find consistently larger maximum values for the pseudoscalar signal rates, as was to be expected 
from the fact that the gluon fusion production cross section is larger for $A$ than for an $H$ particle of identical mass.
This is a well-known feature of pseudoscalar phenomenology, caused by the $\gamma_5$ matrix present in $A\bar{f}f$ Yukawa vertices, enhancing the value of the fermion triangle shown in Fig.~\ref{fig:ggHtriangle}.

\subsection{FCNC Signal Rates for $A$ and $H$}

\begin{figure}[h]
\begin{tabular}{cc}
\includegraphics[height=5cm,angle=0]{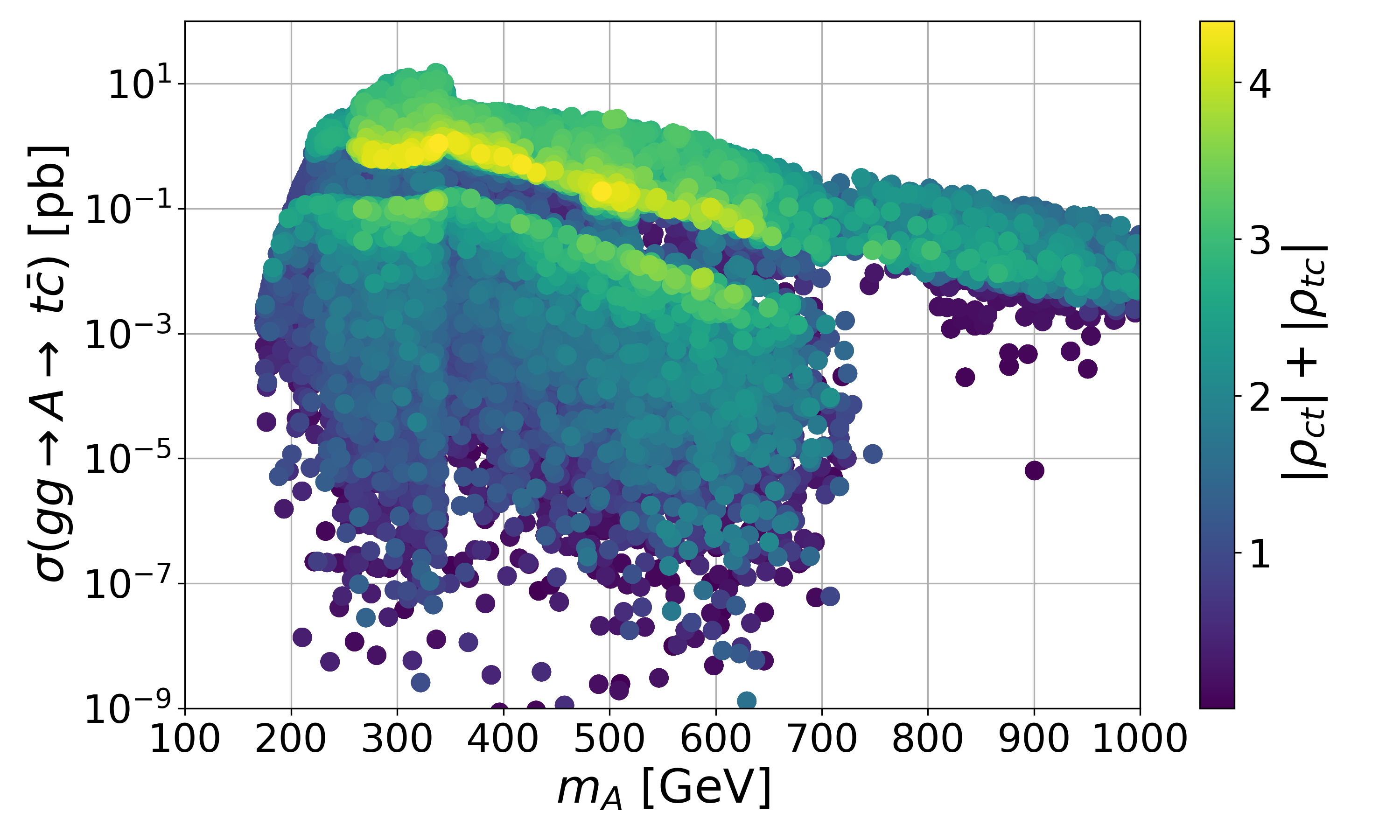}&
\includegraphics[height=5cm,angle=0]{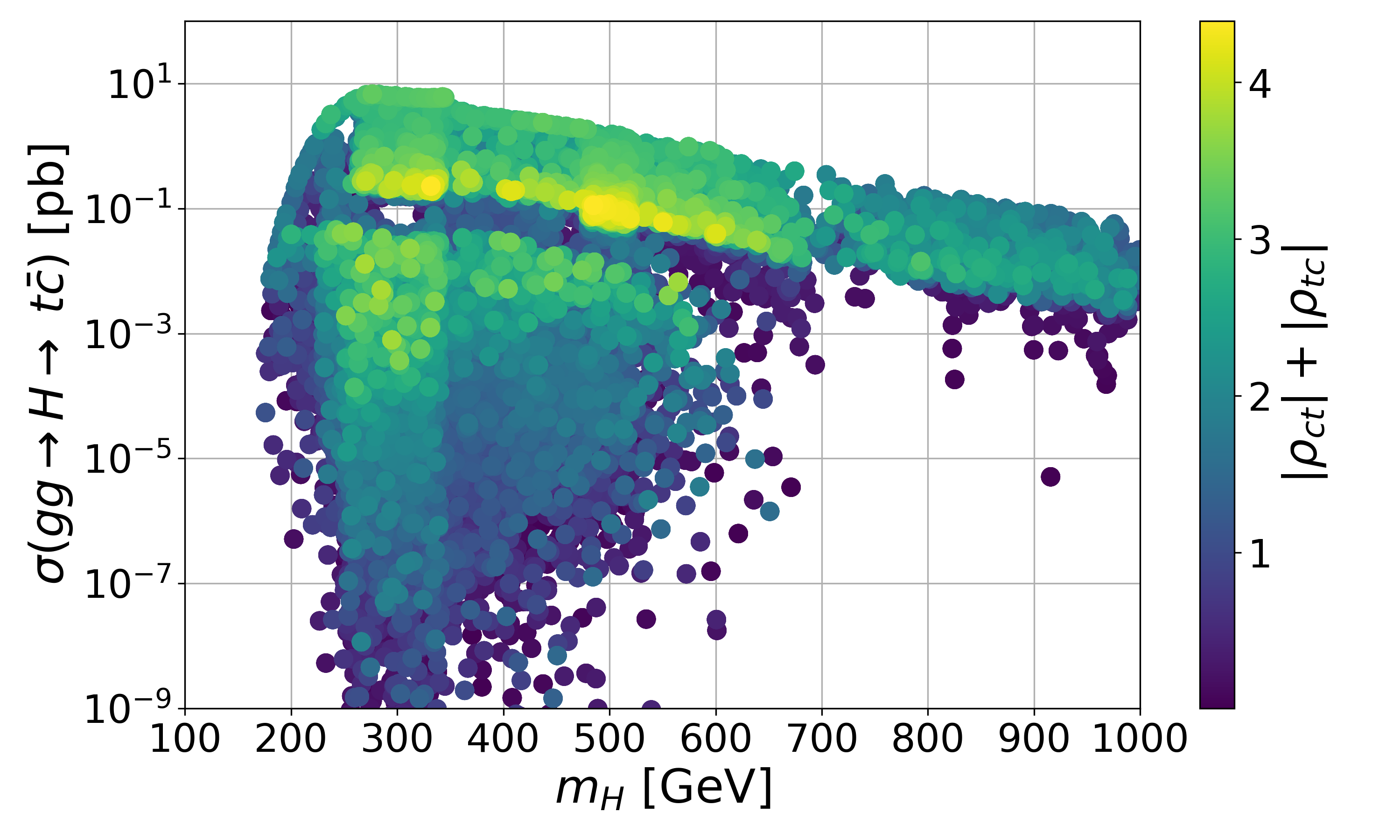}\\
 (a) & (b)
\end{tabular}
\caption{FCNC signal rates for the final state $t\bar{c}$ for (a) the pseudoscalar $A$, as a function of $m_A$, and (b) the heavier CP-even
scalar $H$, as a function of $m_H$. The scatter plots include the wider scan and the dedicated one, described in sections~\ref{sec:scan} and~\ref{sec:ded}.}
\label{fig:FCNCsr}
\end{figure}

Let us finally investigate the FCNC signal rates for the pseudoscalar $A$ and heavier CP-even $H$. FCNC interactions do not affect
the gluon fusion cross section, so only the $A\to tc$ and $H\to tc$ branching ratios analysed in section~\ref{sec:BRs} will 
affect the plots below. In Fig.~\ref{fig:FCNCsr} we plot the signal rates $\sigma(gg\to A) \mbox{BR}(A\to t\bar{c})$ and $\sigma(gg\to H) \mbox{BR}(H\to t\bar{c})$
as a function of the corresponding masses. The scatter plots in this figure include the parameter space from the wider scan described in 
section~\ref{sec:scan}, as well as that stemming from the dedicated scan of section~\ref{sec:ded}. We recall that in this scan larger values of
$\rho_{tc}$ and $\rho_{ct}$ were considered, as well as very small values for all remaining $\rho$ couplings, with the exception of $\rho_{tt}$
(to obtain a large gluon fusion cross section). As a result, in this dedicated scan the FCNC branching ratios tend to be the dominant ones, since 
the remaining decay channels are highly suppressed, for both $A$ and $H$. 

We observe maximum values for $\sigma \times $BR of $14.84$ pb for $A$ and $6.825$ pb for $H$. The higher value for the pseudoscalar-mediated
signal rate was to be expected, due to the enhancement of the gluon fusion cross section for the $A$ particle explained in the previous section. 
The signal rate values are comparable with other more orthodox search channels, such as $\tau^+\tau^-$ or $t\bar{t}$. Indeed, they may even be
\textit{higher}:  the maximum value for $\sigma(gg\to A)BR(A\to t\bar{t})$ is 38.31 pb from Fig.~\ref{fig:xs_A_tt} and 
14.84 pb for $\sigma(gg\to A)BR(A\to t\bar{c})$ from Fig.~\ref{fig:FCNCsr}(a); and the maximum value for $\sigma(gg\to H)BR(H\to t\bar{t})$ is 5.056 pb from Fig.~\ref{fig:xs_H_tt} and 6.825 pb for $\sigma(gg\to H)BR(H\to t\bar{c})$ from Fig.~\ref{fig:FCNCsr}. This occurs for the mass window $[m_t+m_c\,,\,2 m_t]$,
wherein an interesting interplay occurs between cross section and branching ratios: high values of $\rho_{tt}$ increase the gluon fusion production 
cross section but the ditop decay channel is kinematically suppressed. In the region of the parameter space wherein all other decay channels are 
suppressed (the dedicated scan region, a possibility within this model), the FCNC decays becomes therefore the only channel of observation of either
$A$ or $H$. Let us further comment that the maximum values for these FCNC signal rates are not necessarily obtained for maximum values 
of the FCNC Yukawa couplings, $\rho_{tc}$ and $\rho_{ct}$, as can be appreciated by the colour coding in Fig.\ref{fig:FCNCsr}. This is presumably due to 
constraints from both $b\to s \gamma$ and $B$-$\bar{B}$ mixing, which induce some correlation between $\rho_{tt}$ and the FCNC Yukawa couplings.
This was observed in Ref.~\cite{Altunkaynak_2015}, and we verified that we are in agreement with their results in our calculations.

\begin{figure}[h]
\begin{tabular}{cc}
\includegraphics[height=5cm,angle=0]{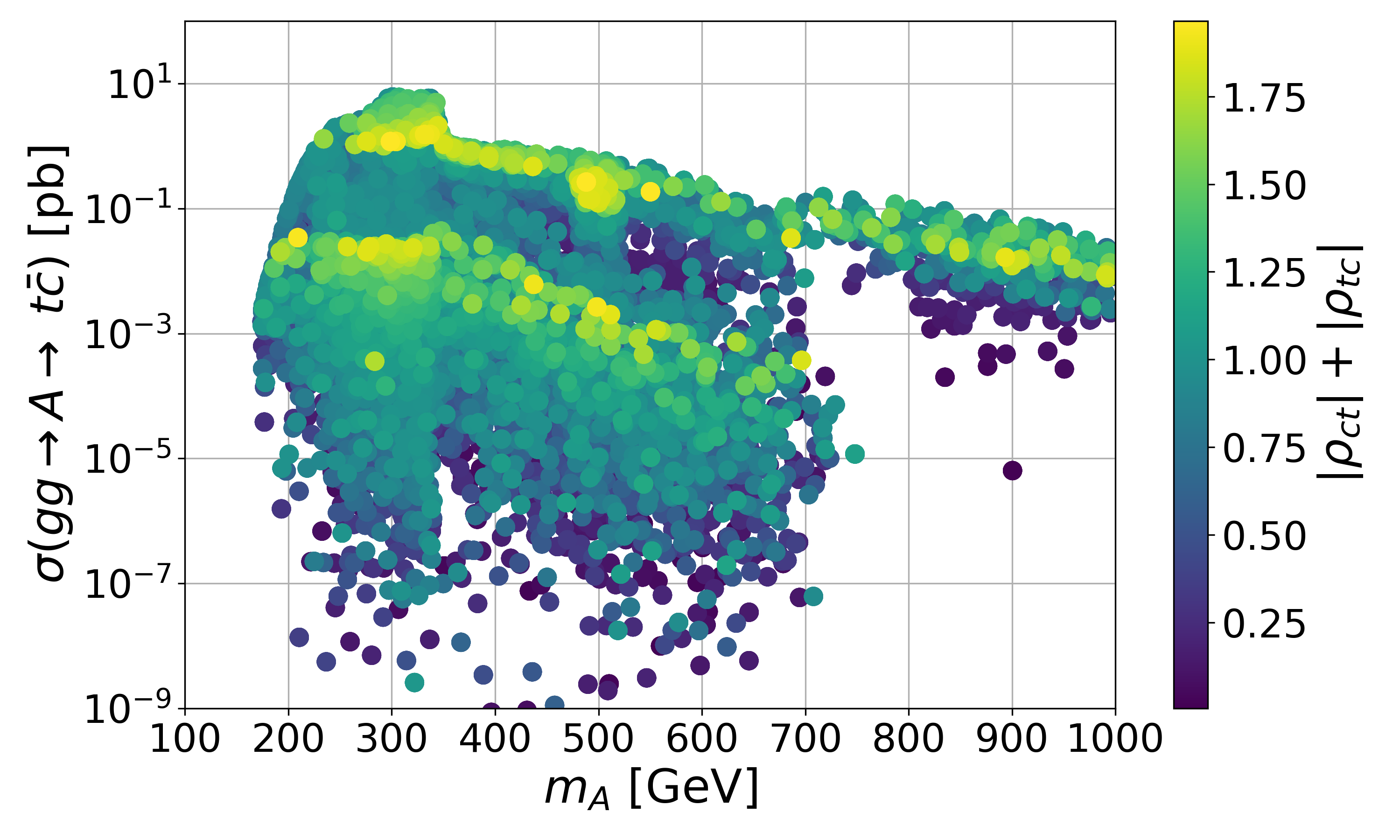}&
\includegraphics[height=5cm,angle=0]{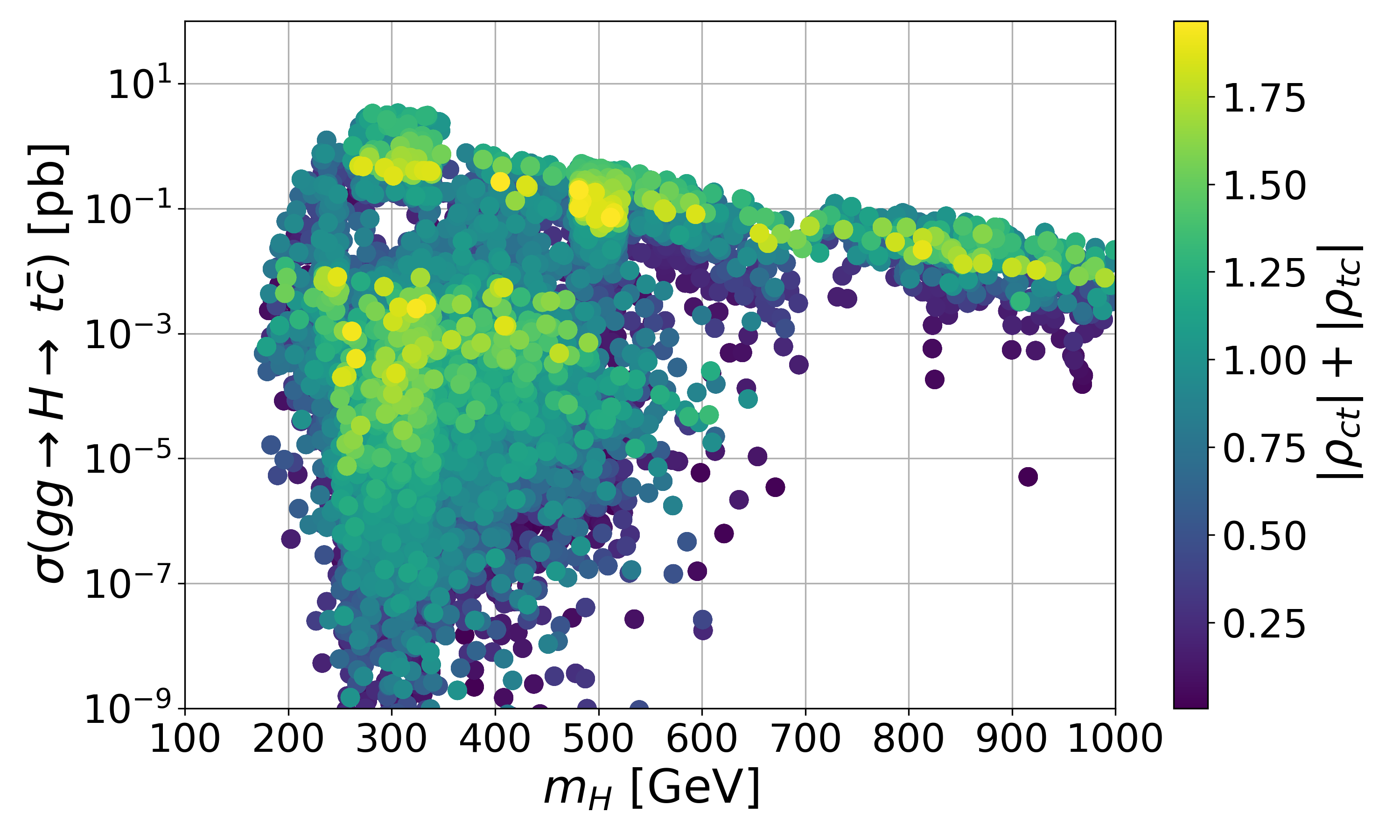}\\
 (a) & (b)
\end{tabular}
\caption{FCNC signal rates for the final state $t\bar{c}$ for (a) the pseudoscalar $A$, as a function of $m_A$, and (b) the heavier CP-even
scalar $H$, as a function of $m_H$. The data set is the same as of Fig.~\ref{fig:FCNCsr} with the cut $|\rho_{xy}|\leq 1$.}
\label{fig:FCNCsr_rhocut}
\end{figure}

How would these results look like for smaller values of the FCNC couplings? Though, as explained, higher values of these couplings are allowed
from top FCNC decays in the alignment limit (even when $b\to s \gamma$ and $B$-$\bar{B}$ mixing are taken into account) we should look into 
more ``sensible" values for these quantities. In Fig.~\ref{fig:FCNCsr_rhocut} we show the result of requiring all Yukawa couplings $\rho$ to obey
$|\rho_{xy}|\leq 1$.
We immediately observe a drop in the maximum values of the signal rates, as could be expected; and a sharper drop in the signal rates when
the ditop channel becomes kinematically allowed, signaling that, for lower values of the FCNC Yukawa couplings, the branching ratio for $t\bar{t}$
becomes dominant after the $2m_t$ threshold. 

Higher values for the total cross section times branching ratio are important, but an analysis of the differential cross sections for the
FCNC final states is crucial. Before showing these results, however, let us briefly comment on the importance of non-zero values for 
the scalar couplings $\lambda_6$ and $\lambda_7$.

\subsection{Impact of $\lambda_6$ and $\lambda_7$}

Previous analyses of these FCNC interactions~\cite{Altunkaynak_2015} considered zero values for the quartic couplings $\lambda_6$ and $\lambda_7$. Since 
these parameters belong to the scalar sector, they do not affect directly the Yukawa interactions responsible for the FCNC decays we are studying here,
so setting them to zero is a good strategy to save time. But since we wish to explore the entirety of the allowed parameter space of the model 
we included non-zero values for them in all calculations. This required, as explained earlier, generalising unitarity and bounded from below constraints. 
What then is the possible contribution from non-zero $\lambda_6$ and $\lambda_7$? Other than enlarging the parameter space of the model and allowing
for more easily evading the aforementioned constraints on the quartic couplings of the scalar potential, the two extra parameters have direct 
contributions to the trilinear scalar couplings.  
\begin{figure}[h!]
    \centering
    \begin{subfigure}{0.49\textwidth}
        \centering
        \includegraphics[width=\textwidth]{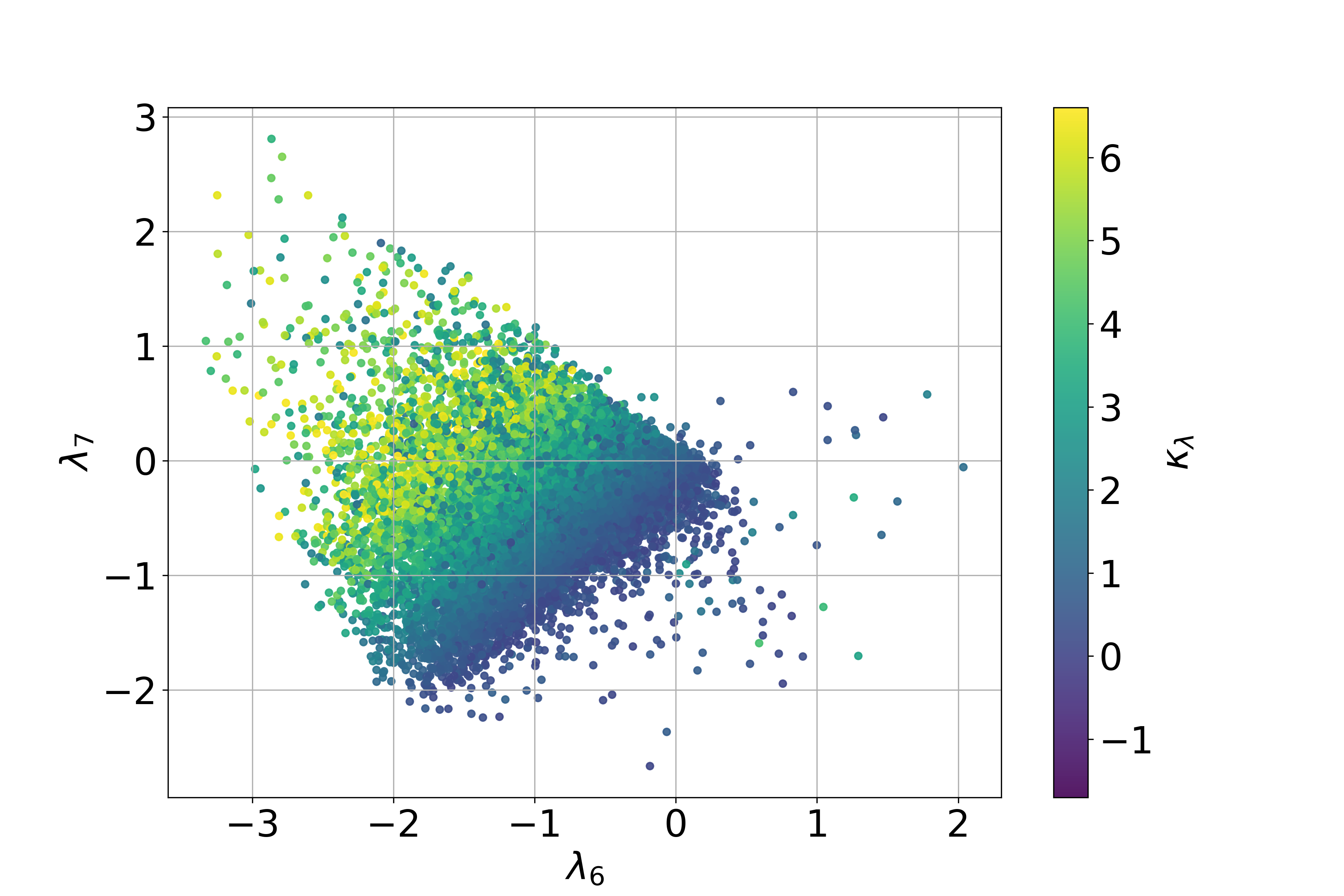}
        \caption{Variation of $\lambda_6$ and $\lambda_7$ for a random scan of points. The color bar indicates the trilinear coupling $\lambda_{hhh}$ 
        of the SM-like Higgs boson $h$ normalized to the value $\lambda_{hhh}^{\mathrm{SM}}$.}
        \label{fig:l6l7_kl}
    \end{subfigure}
    \hfill
    \begin{subfigure}{0.49\textwidth}
        \centering
        \includegraphics[width=\textwidth]{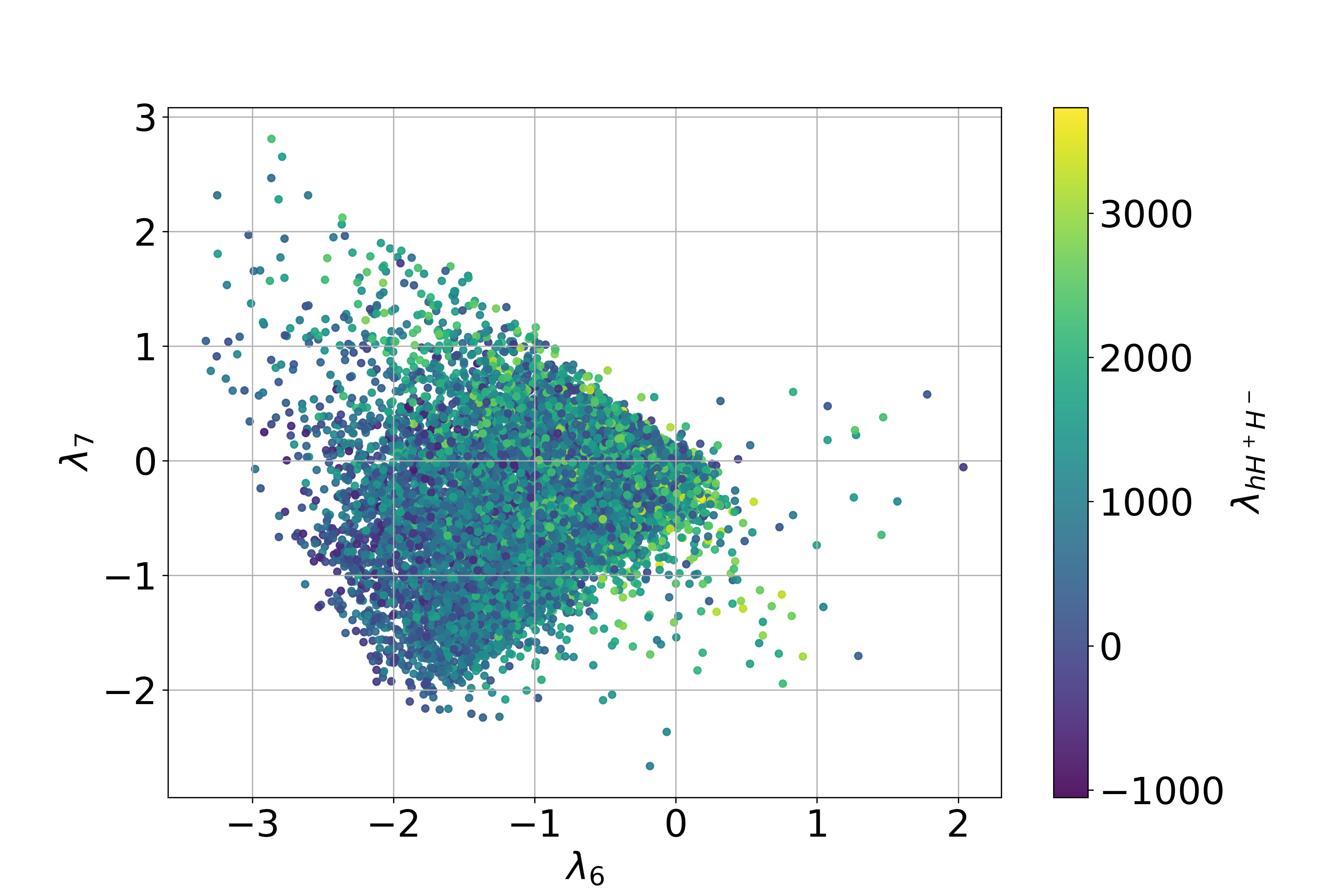}
        \caption{Variation of $\lambda_6$ and $\lambda_7$ for a random scan of points. The color bar indicates the trilinear coupling $\lambda_{h H^+H^-}$ of the SM-like Higgs boson $h$ to the charged Higgs bosons $H^{\pm}$.}
        \label{fig:l6l7_hHpHm}
    \end{subfigure}
    \begin{subfigure}{0.49\textwidth}
        \centering
        \includegraphics[width=\textwidth]{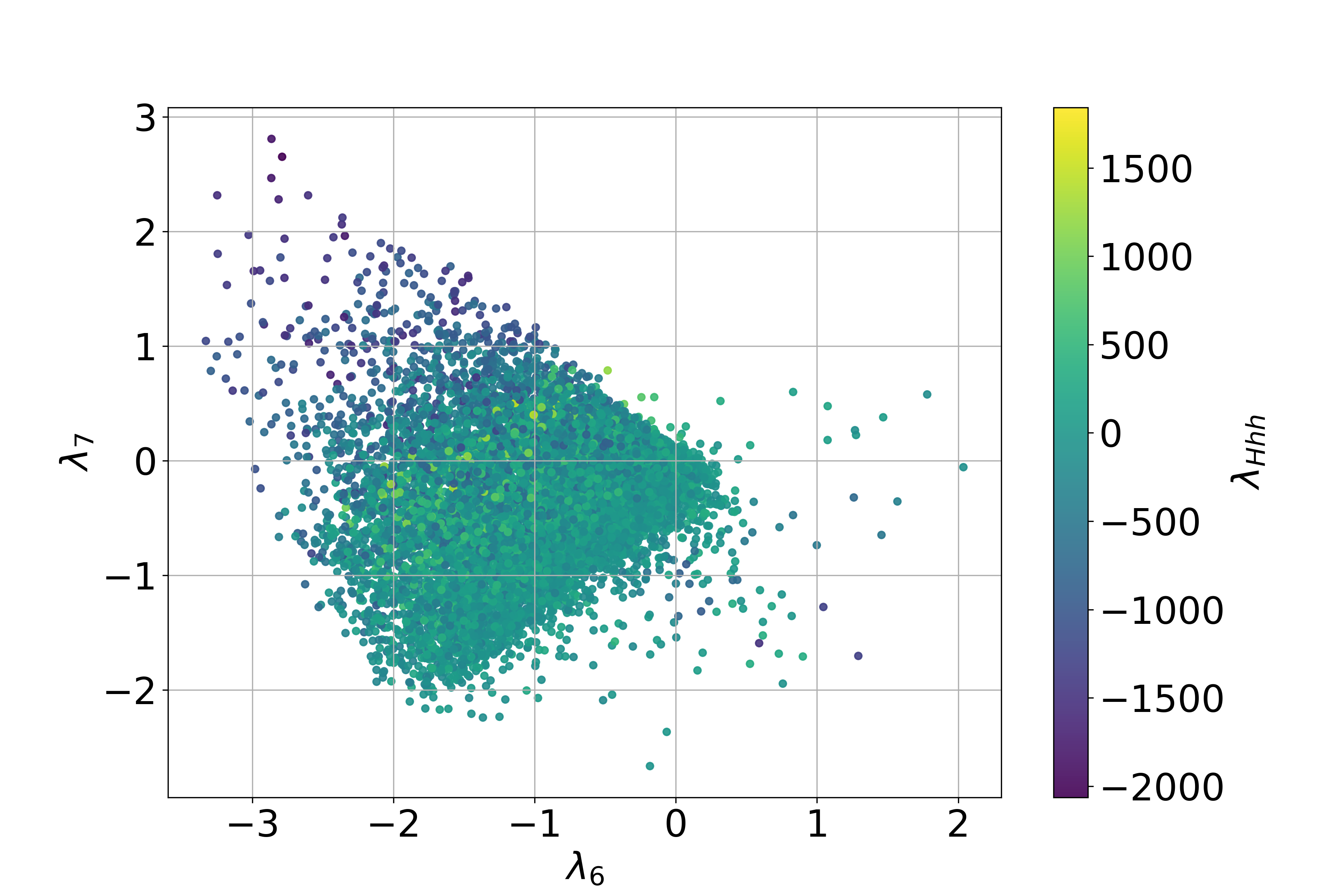}
        \caption{Variation of $\lambda_6$ and $\lambda_7$ for a random scan of points. The color bar indicates the trilinear coupling $\lambda_{H hh}$ of the heavy Higgs boson $H$ to a pair of SM-like $h$.}
        \label{fig:l6l7_Hhh}
    \end{subfigure}
    \hfill
    \begin{subfigure}{0.49\textwidth}
        \centering
        \includegraphics[width=\textwidth]{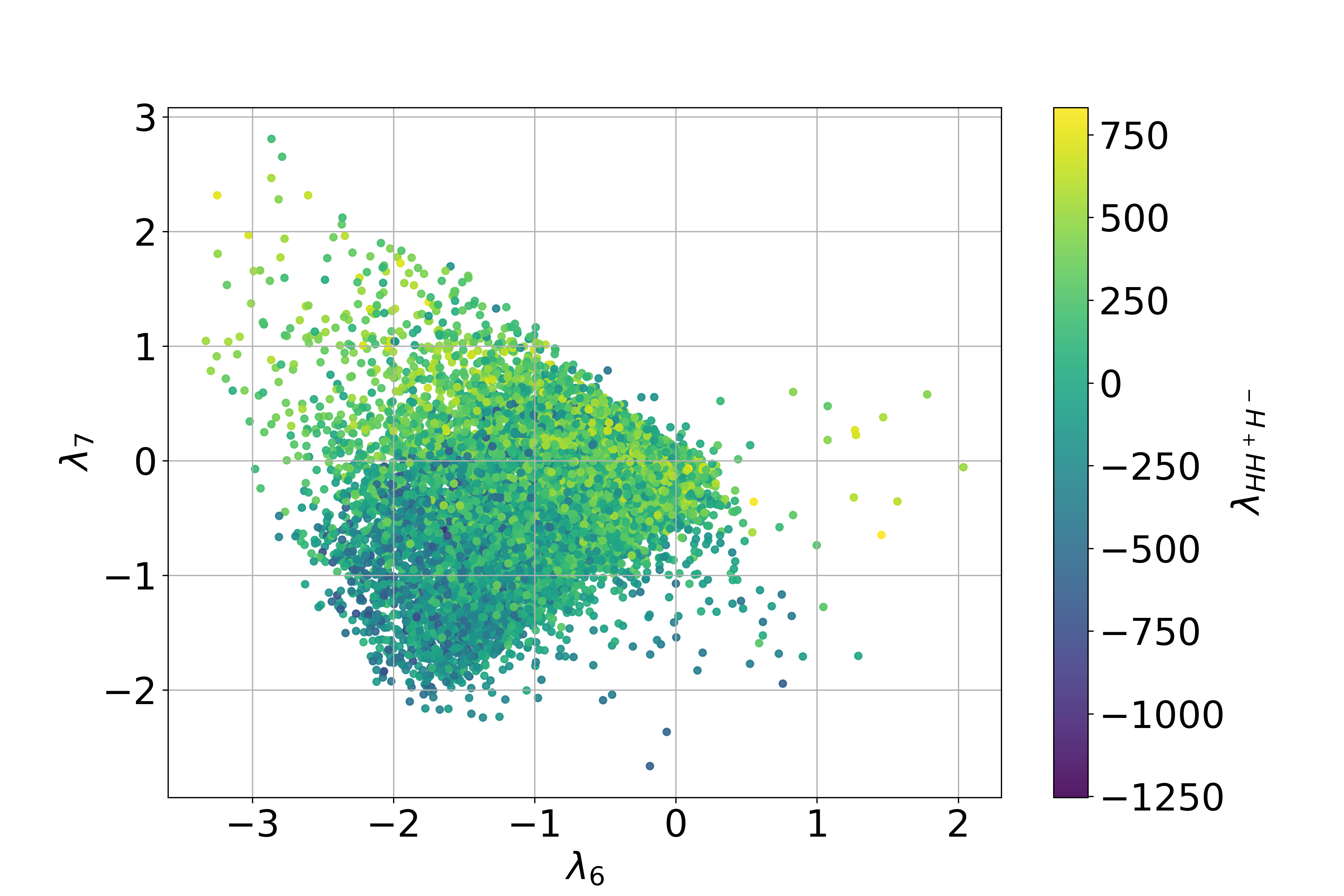}
        \caption{Variation of $\lambda_6$ and $\lambda_7$ for a random scan of points. The color bar indicates the trilinear coupling $\lambda_{H H^+H^-}$ of the heavy Higgs boson $H$ to the charged Higgs bosons $H^{\pm}$.}
        \label{fig:l6l7_HHpHm}
    \end{subfigure}
    \caption{Impact of the variation of $\lambda_6$ and $\lambda_7$ on different trilinear scalar couplings.}
    \label{fig:l6l7_scalar_coups}
\end{figure}
The plots in Fig.~\ref{fig:l6l7_scalar_coups} show how the variations of $\lambda_6$ and $\lambda_7$ affect different trilinear scalar couplings. In 
Fig.~\ref{fig:l6l7_kl}, the color bar shows the trilinear Higgs self-coupling normalized to its expected SM value, 
$\kappa_{\lambda} = \lambda_{hhh}/\lambda_{hhh}^{\mathrm{SM}}$. We observe that the SM value $\kappa_{\lambda}=1$ can easily be fulfilled by 
$\lambda_6, \lambda_7 \neq 0$, but we also see that higher (or lower) values of $\kappa_{\lambda}$ can be achieved in this situation. 
Likewise, from Figs.~\ref{fig:l6l7_hHpHm} to \ref{fig:l6l7_HHpHm} we observe how much larger (and with both signs) 
the trilinear couplings of the light SM-like-Higgs boson $h$ and the heavy Higgs boson $H$, respectively, to the charged Higgs bosons $H^{\pm}$ and of $H$ to a pair of lighter 
CP-even states $h$ may be for non-zero values for $\lambda_6$ and $\lambda_7$.

\begin{figure}[h!]
    \centering
    \begin{subfigure}{0.49\textwidth}
        \centering
        \includegraphics[width=\textwidth]{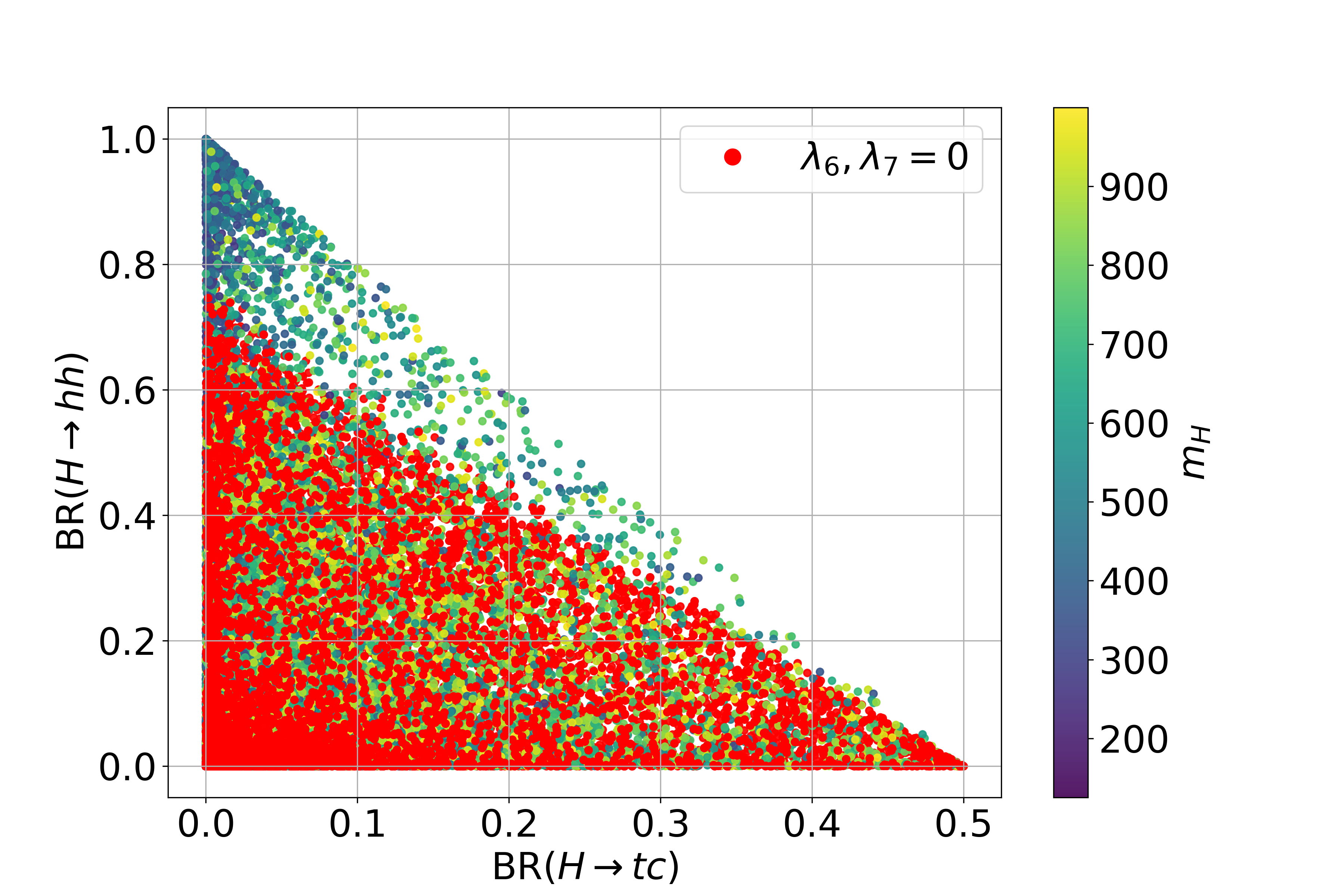}
        \caption{Branching ratio BR$(H \rightarrow hh)$ as a function of the branching ratio BR$(H \rightarrow t\bar{c})$. The colo rbar indicates the mass $m_H$ of the heavy Higgs boson $H$.}
        \label{fig:BRHhh_BRHtc_mHh}
    \end{subfigure}
    \hfill
    \begin{subfigure}{0.49\textwidth}
        \centering
        \includegraphics[width=\textwidth]{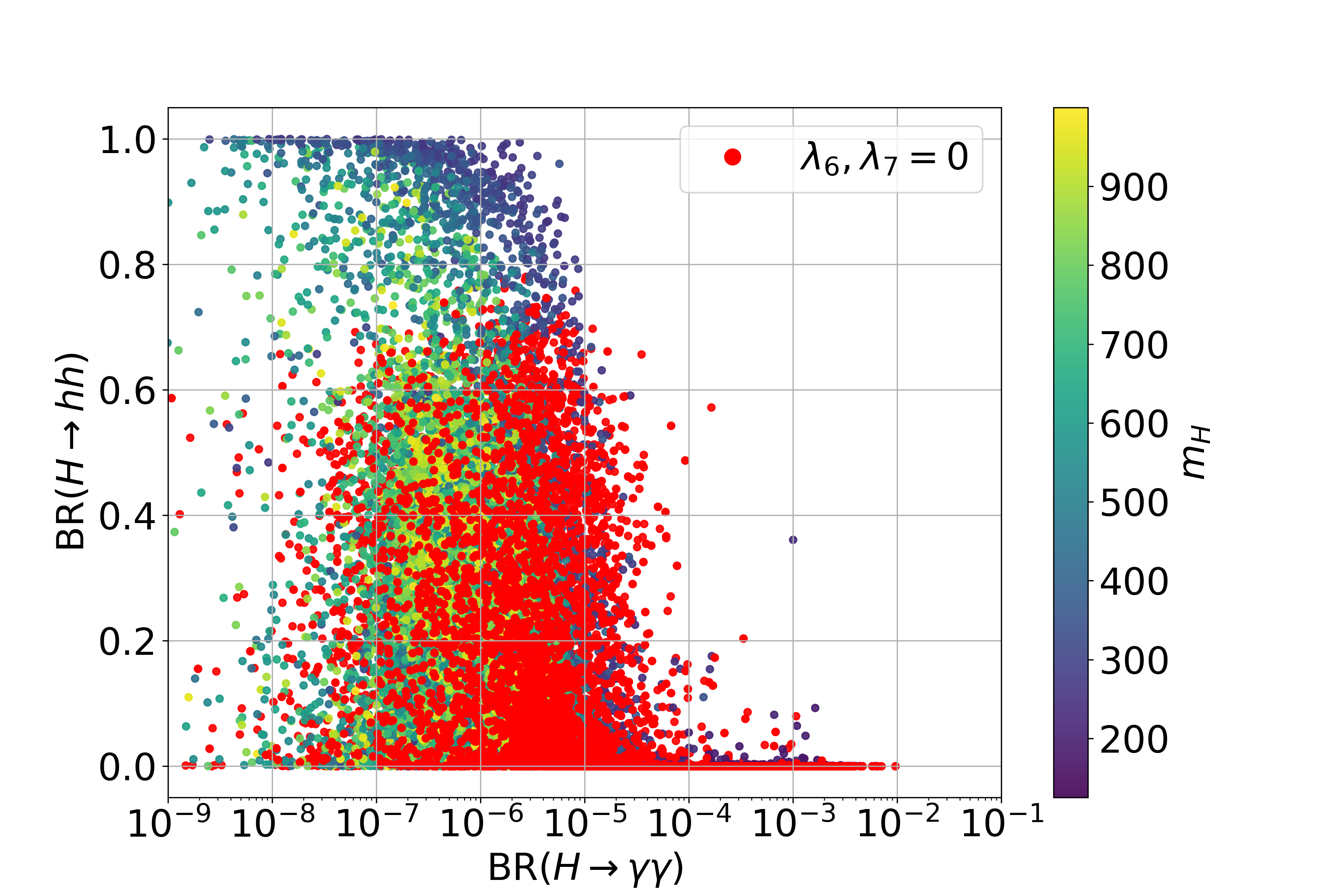}
        \caption{Branching ratio BR$(H \rightarrow hh)$ as a function of the branching ratio BR$(H \rightarrow \gamma \gamma)$. The color bar indicates the mass $m_H$ of the heavy Higgs boson $H$.}
        \label{fig:BRHhh_BRHgamgam}
    \end{subfigure}
    \caption{Impact of the variation of $\lambda_6$ and $\lambda_7$ on different branching ratios. Red points: $\lambda_6$ and $\lambda_7$ are set to zero.}
    \label{fig:BR_scalar_coups}
\end{figure}

These trilinear scalar couplings obviously affect several branching ratios of interest, such as those for $H\to hh$ and $h,H\to \gamma\gamma$
(through the charged Higgs triangle contributions to these decay amplitudes). Consider then the scatter plots shown in Fig.~\ref{fig:BRHhh_BRHtc_mHh},
where we can see that for vanishing values of $\lambda_6$ and $\lambda_7$ (red points), the parameter space is limited to BR$(H \rightarrow hh) \lesssim 0.8$ for 
$\mathrm{BR}(H \rightarrow tc )$ close to 0. However, we observe that throughout the whole range of BR$(H \rightarrow t\bar{c})$ values we can get larger values 
for BR$(H \rightarrow hh)$ if $\lambda_6$ and $\lambda_7$ are non-zero. Obviously BR$(H \rightarrow hh)\to 0$ when BR$(H \rightarrow t\bar{c})\to 0.5$ (remember that BR$(H \rightarrow t\bar{c}) = \mbox{BR}(H \rightarrow c\bar{t})$ due to no CP-violation occurring in the model), and therefore in this situation 
the FCNC interactions dominate the possible decays of $H$, suppressing all other decays. We also observe, in Fig.~\ref{fig:BRHhh_BRHgamgam}, that although
larger values of BR$(H \rightarrow hh)$ may be reached for $\lambda_6, \lambda_7 \neq 0$, this has no obvious impact on the diphoton branching ratio 
of $H$. The impact of $\lambda_6$ and $\lambda_7$ on the $HH^+H^-$ trilinear coupling is submersed in the fermionic and $W$ boson contributions to
the $H\to \gamma\gamma$ decay amplitude. In passing, we observe that the higher values of BR$(H \rightarrow hh)$ are more easily achieved for relatively
lower values of $m_H$. This is presumably due to the decays of heavier $H$ scalars being dominated by other, more likely, decay channels, such
as $H\to t\bar{t}$ or $H\to H^+H^-$.

\section{Differential Cross Sections}
\label{sec:ana}

In this section we analyse differential cross sections for the FCNC final state $t \bar c$, both as a function of the invariant mass of the two final-state quarks
and the transverse momentum $p_T$ of the single top jet. The results for a $t \bar c$ final state in our 2HDM will be compared to the SM production of a single top and a non-$b$-jet. This is done to clearly state what could be searched for in the experimental analysis.

At this point, we explicitly want to state what is done and what is not done in this section. In the first subsection, the analysis we perform is done at parton-level and hence does not take into account showering, hadronization or detector effects and background processes that potentially damp a visible signal. However, since we are interested especially in a $c$-quark in the final state, we will apply the currently used efficiencies for tagging a $c$-jet as procedure that is beyond parton-level. Moreover, we will also give a rough estimate on how all unconsidered phenomena can affect the visibility of a possible signal in the second subsection.

\subsection{Parton-Level Analysis}

The program \texttt{MadGraph5\_aMC@NLO} \cite{Alwall_2014,Alwall:2014bza} (version 3.5.6) was used to generate all differential cross sections, both for our 2HDM and for the SM, for the same final states. For the SM, we used the default ``sm-no\_b\_mass"-model 
to produce a $t j$ final state. For the 2HDM we were able to use the MadGraph model files of usual flavour-preserving models (such as Type I, II, etc)
by scaling the different quark couplings via the coupling modifiers considered earlier.
This scaling is justified, if the shape of the distributions is independent of the Yukawa sector. To show that this is the case, we first recall that we are working within the narrow-width approximation, i.e. that
\be
    \sigma(gg \rightarrow h/H/A \rightarrow f \bar f') = \sigma(gg \rightarrow h/H/A) \times \text{BR}(h/H/A \rightarrow f \bar f') \; .
\ee
These factors can be investigated separately. For the decay, we know that the decay of a spin-0 particle is isotropic, so the Yukawa coupling defines the magnitude of the BR, but not its Lorentz structure. Therefore it also does not change the shape of the final state distributions. 

In case of the production cross section, the Yukawa couplings for $t$ and $b$ quarks enter the calculation via the matrix element
\be
    \mathcal{M} = \kappa_t \mathcal{M}_t + \kappa_b \mathcal{M}_b \; ,
\ee
with the matrix element $\mathcal{M}_{t,b}$ containing only a $t$- or a $b$-quark respectively. After squaring the matrix element, the magnitude is changed by the couplings,
but due to interferences in a non-linear way. However, this does not affect the kinematics, since the only kinematic variable of a $2 \rightarrow 1$ process, 
namely $s=(p_1 + p_2)^2$, is fixed by the fact that the Higgs bosons are on-shell. This means that the shape of the tree-level distributions that can be produced
by $gg \rightarrow h/H/A$ is independent of the Yukawa sector also for the first factor. In practice, then only the PDFs govern the shape of the distributions
since the momenta of the gluons are not necessarily equal. In the laboratory frame this can cause a difference in the final state distributions, but at this point
we always use the same PDF.

To be more precise, we used the MadGraph ``2HDMtII\_NLO"-model \cite{Alwall_2014,DEGRANDE2015239} to obtain the gluon fusion
production cross sections for the different scalars, whose decays are then simulated via \texttt{MadSpin} \cite{Artoisenet:2012st} to end up in the desired final state. 
In this way we produced both SM and BSM distributions,
which are then weighted with the corresponding 
values for the signal rates computed as outlined above for each parameter point. In case of the SM, the cross section for single top
prodution is $143.07$ pb (adding the contributions from both the $s$- and $t$-channels) at NNLO~\cite{Kidonakis:2015nna}. 
This includes any other quark along the top, so that
we can study, in what follows, the misidentification of a $b$ quark as a $c$, for instance. Note that there is also 
the possibility for anti-top production, with a cross section of $86.1$ pb.  Since this effectively means 
less SM background we will go on with the ``worst case"-scenario of producing a single top. For the cross section of the additional processes 
from the  FCNC interactions we took our calculated values for each specific parameter point chosen as benchmark. 
All this information is combined in the plots shown below. 

At this stage all processes are studied at parton-level, i.e. no showering or detector effects are applied. Hence, any signal 
needs to be degraded  in order to compare it to experimental results. The inputs 
and cards for \texttt{MadGraph5\_aMC@NLO} are 
kept as defaults,  except for the Parton Distribution Function (PDF), which we chose to be \texttt{MMHT2014lo68cl}. Notice that the NNLO 
version of this PDF is used within the calculation of \texttt{SusHi}. We chose two benchmarks points, BP1 and BP2, which correspond to 
the maximum values for the signal  rates for $A$ and $H$ in Fig.~\ref{fig:FCNCsr}. The parameters, cross sections and branching ratios 
characterizing these benchmark points (BP) are shown in Tabs.~\ref{tab:params}-\ref{tab:additional_info}. Notice that for both BPs we only show the 
branching ratios for the $t \bar{c}$ final state. As already explained, the $\rho$'s contribute to 
the both FCNC branching ratios in the same way and hence we have BR$(X\to t \bar{c}) = \mathrm{BR}(X\to c \bar{t})$, for $X = A, H$. 

\begin{table}[t!]
\centering
\small
\begin{tabular}{ccccccccc}
\hline
BP & $m_H$ [GeV] & $m_A$ [GeV] & $m_{H^+}$ [GeV] & $\tan\beta$ & $\alpha$ & $m_{12}^2$ [GeV$^2$] & $\lambda_6$ & $\lambda_7$ \\
\hline
1 & 276.51 & 576.05 & 595.32 & 0.861 & -0.860 & 39644 & 0.069 & -0.201 \\
2 & 502.21 & 336.36 & 508.16 & 0.906 & -0.835 & 18341 & -0.243 & 0.330 \\
\hline
\end{tabular}
\caption{Model input parameters for the benchmark points.}
\label{tab:params}
\end{table}
\begin{table}[t!]
\centering
\small
\begin{tabular}{ccccc}
\hline
BP & Dom. $H$-channel & BR($H \rightarrow t\bar{t}$) & BR($H \rightarrow t \bar c$) & BR($H \rightarrow \gamma \gamma$)  \\
\hline
1 & BR$(t\bar{c})=0.461$ & --- & 0.461 & $2.616 \cdot 10^{-3}$ \\
2 & BR$(t\bar{c})=0.325$ & 0.252 & 0.325 & $8.524 \cdot 10^{-6}$ \\
\hline
\end{tabular}
\caption{Relevant branching ratios of heavy CP-even state $H$.}
\label{tab:brH}
\end{table}
\begin{table}[t!]
\centering
\small
\begin{tabular}{ccccccc}
\hline
BP & Dom. $A$-channel & BR($A \rightarrow t\bar{t}$) & BR($A \rightarrow t \bar c$) & BR($A \rightarrow \gamma \gamma$) \\
\hline
1 & BR$(t\bar t)=0.273$ & 0.273 & 0.268 & $1.243 \cdot 10^{-5}$ \\
2 & BR$(t\bar{c})=0.445$ & 0.082 & 0.445 & $3.624 \cdot 10^{-3}$ \\
\hline
\end{tabular}
\caption{Relevant branching ratios of pseudoscalar state $A$.}
\label{tab:brA}
\end{table}
\begin{table}[t!]
\centering
\small
\begin{tabular}{ccccccccc}
\hline
BP & Investigated Channel & $\sigma_H$ [pb] & $\sigma_A$ [pb] & $|\rho_{tt}|$ & $|\rho_{tc}|$ & $|\rho_{ct}|$ & $\Gamma_H$ [GeV] & $\Gamma_A$ [GeV] \\
\hline
1 & $H \to t\bar{c}$ & 14.673 & 5.073 & 1.133 & 3.035 & 0.290 & 0.0789 & 127.0 \\
2 & $A \to t\bar{c}$ & 3.472 & 33.436 & 0.880 & 2.650 & 0.309 & 40.76 & 1.089 \\
\hline
\end{tabular}
\caption{Gluon fusion production cross sections, $\rho$-matrix values and total widths for the two benchmark points.}
\label{tab:xsec_rho}
\end{table}
\begin{table}[t!]
\centering
\small
\begin{tabular}{ccccc}
\hline
BP & $\text{BR}(t \rightarrow ch)$ & $\delta \text{BR}(b \rightarrow s\gamma)$ & $M_{12}^s / \left[M_{12}^s\right]_{\text{SM}}$ & $M_{12}^d / \left[M_{12}^d\right]_{\text{SM}}$\\
\hline
1 & $ 6.19 \cdot 10^{-11}$ & $ 3.79 \cdot 10^{-5}$ & $1.169 $ & $1.326 $ \\
2 & $ 2.39 \cdot 10^{-11}$ & $ 3.80 \cdot 10^{-5}$ & $1.063 $ & $1.197 $ \\
\hline
\end{tabular}
\caption{Values for different constrained quantities.}
\label{tab:additional_info}
\end{table}

In Tab.~\ref{tab:additional_info} we show, for each BP, the values obtained for the observables needed to evaluate the constraints from $b\to s \gamma$ 
and $B$-meson mixing. This is done in order to compare these values to the ones that may be obtained in future measurements, and thus to estimate the 
validity of the used points. 

In this analysis we are  especially interested in the $c$-quark since we wish to take into account current $c$-tagging efficiencies. We follow the
procedure of~\cite{ATLAS:2018tmw,Aaboud_2018} where, respectively, a \textit{loose} and \textit{tight} scenario for $c$-tagging are considered.
These \textit{working points} (WPs) assume several $b$ and $c$ quark and leptonic $l$ detection efficiencies and uncertainties, as detailed in 
Tab.~\ref{tab:ctag}.
\begin{table}[htbp]
  \centering
    \begin{tabular}{l ccc ccc l}
      \hline
      WP & $\epsilon_{c}$ & $\epsilon_{b}$ & $\epsilon_{l}$ & $\delta_{c}$ & $\delta_{b}$ & $\delta_{l}$ & Literature \\
      \hline
      loose & $0.41$ & $0.25$ & $0.05$
            & $25\,\%$ & $5\,\%$ & $20\,\%$
            & \cite{Aaboud_2018} \\
      tight & $0.18$ & $0.05$ & $0.005$
            & $25\,\%$ & $5\,\%$ & $20\,\%$
            & \cite{ATLAS:2018tmw} \\
      \hline
    \end{tabular}
    \caption{LHC working points for $c$-tagging, with efficiencies $\epsilon_q$ to identify a $q$-jet as a $c$-jet and their corresponding uncertainty $\delta_q$. These WPs are taken from \cite{ATLAS:2018tmw} and \cite{Aaboud_2018}.}
    \label{tab:ctag}
\end{table}
For the sake of simplicity we wrote the efficiencies as $\epsilon_q$ and the related uncertainties as $\delta_q$. The uncertainties are 
originally taken for the loose WP, but we assume they also hold for the tight WP (the numbers are not quoted for the tight case, but
it seems reasonable to assume that they would be worse for the tight one)
Then, to produce distributions for a given 
observable $\mathcal{O}$ including the correct error, we first weigh the different bins in the following manner:
\begin{equation}
    \text{Bin}_k \equiv \frac{1}{\Delta \mathcal{O}} \sum_{q \in \{ l,c,b\}} \sigma^{\text{eff}}_{q,k} \equiv \frac{1}{\Delta \mathcal{O}} \sum_{q \in \{ l,c,b\}} \epsilon_q \left( \sigma_{\text{SM}} f^q_{\text{SM},k} + \sigma_{\text{BSM}} f^q_{\text{BSM},k}\right) \; ,
\end{equation}
where $k$ is the bin index, $\epsilon_q$ are the given efficiencies, $\sigma_{\text{SM/BSM}}$ are the cross sections for either the SM $t$ + jet 
process of $143.07$ pb or the BSM values from Tab.~\ref{tab:xsec_rho}. To correctly adapt our calculation, we need to divide by 
the bin width $\Delta \mathcal{O}$ considered in any case. Furthermore, we introduced the fraction of events containing a $q$-jet (where in this
context $q$ can be a lepton $l$ or a $c$ or $b$ quark, to account for misidentification),
\begin{equation}
    f^q_{\text{SM/BSM},k} \equiv \frac{N^q_{\text{SM/BSM},k}}{N_{\text{SM/BSM}}} \; ,
\end{equation}
for either the SM or BSM situations. The $N^q_{\text{SM/BSM},k}$ is the number of events for a $q$-jet in bin $k$ and $N_{\text{SM/BSM}}$ is the number of 
total events for either the SM or BSM processes. In order to calculate the uncertainty on each bin, we weigh the uncertainties with the fraction of the corresponding jets that are in the final \texttt{MadGraph}-output and add their squares, i.e.
\begin{equation}
    \delta \text{Bin}_k = \frac{1}{\Delta \mathcal{O}} \sqrt{\sum_{q \in \{ l,c,b\}} \left[ \delta_q \sigma^{\text{eff}}_{q,k} \right]} \; .
\end{equation}
Since the visibility of the signal will also depend on the bin width used, we will consider different cases. This will show the impact of
an improvement in the resolution of the different measurements. At this point, it needs to be said that the jets we take into account for this analysis 
have $p_T>20\;$GeV and $|\eta|<2.5$. This is due to the fact that for smaller $p_T$ there is no reliable efficiency and for $|\eta|\geq2.5$ it is not possible to tag particles, since there is no tracker for these values~\cite{ATLAS:2019bwq}. 

\begin{figure}[h!]
    \centering
    \begin{subfigure}{0.47\textwidth}
        \centering
        \includegraphics[width=\textwidth]{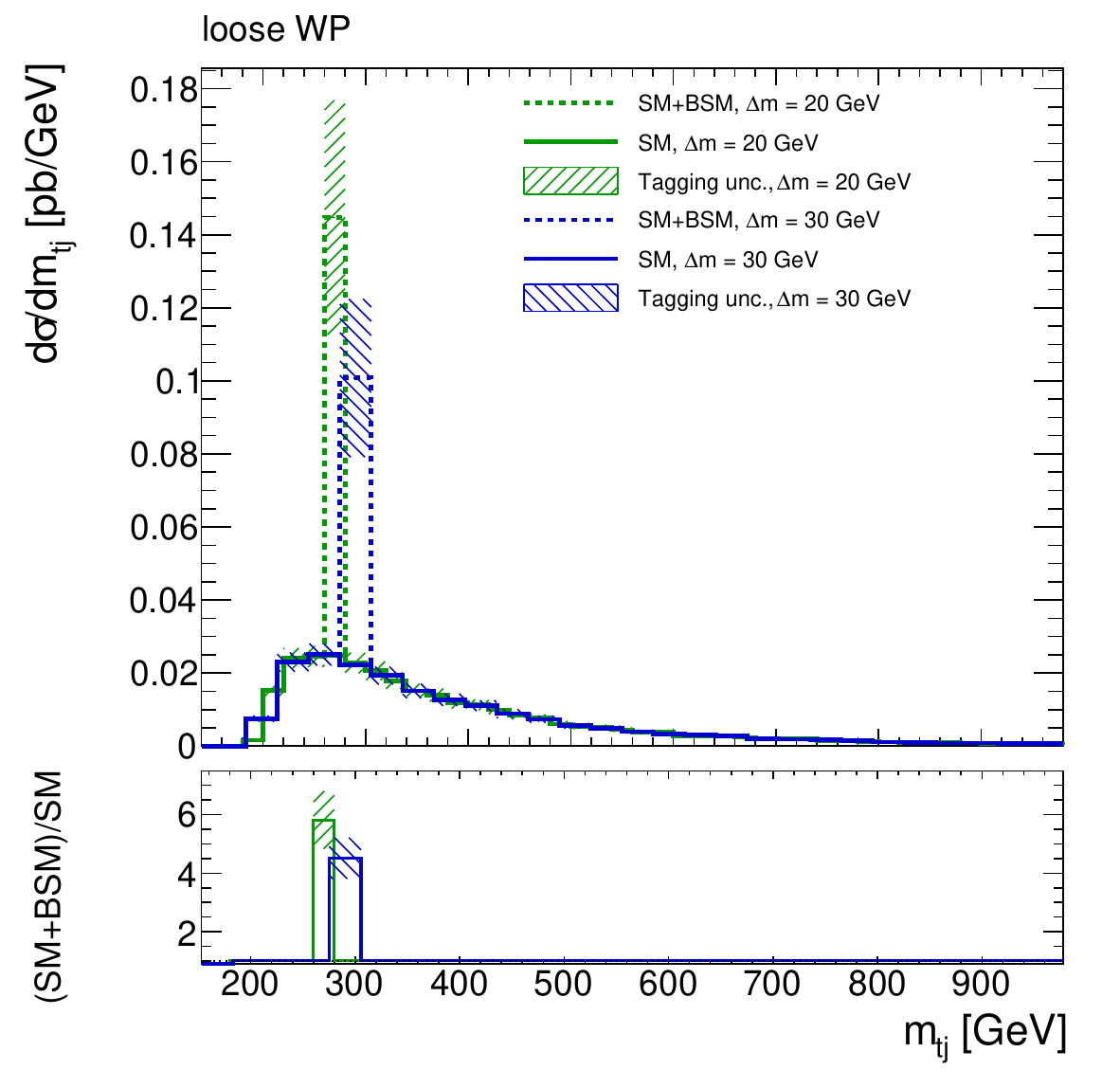}
        \caption{Differential cross section for $gg\to H\to t \bar c$ as a function of $m_{tc}$ for the loose WP. The hatched area indicates the uncertainty from $c$-tagging.}
        \label{fig:mtc_loose}
    \end{subfigure}
    \hfill
    \begin{subfigure}{0.47\textwidth}
        \centering
        \includegraphics[width=\textwidth]{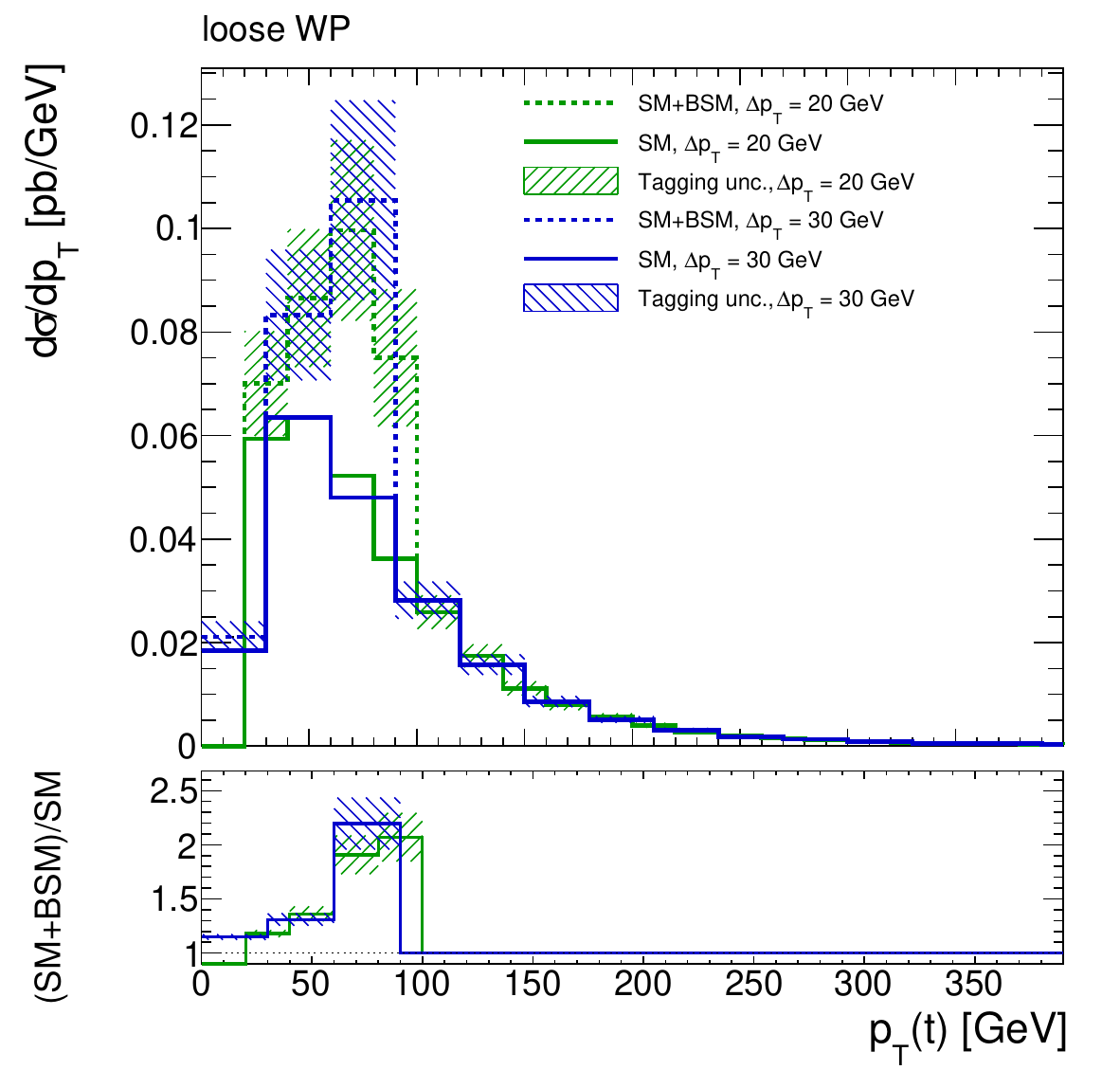}
        \caption{Differential cross section for $gg\to H\to t\bar c$ as a function of $p_T$ for the loose WP. The hatched area indicates the uncertainty from $c$-tagging.}
        \label{fig:pttc_loose}
    \end{subfigure}
    \caption{Differential cross sections for BP1, loose WP. The intermediate state is a heavy CP-even scalar $H$.}
\end{figure}

In Fig.~\ref{fig:mtc_loose} and Fig~\ref{fig:pttc_loose} the differential cross sections with respect to the invariant mass and transverse momentum of the $t$-quark are shown for BP1,
where the intermediate particle for the FCNC final state  $t \bar c$  is a heavy CP-even scalar $H$.
Both plots are done for the loose WP and different bin widths (20 and 30 GeV) since the choice of the bin width can affect the visibility of a resonance in the spectrum. 
This also helps  to compare the simulated data to the literature and points out that an improvement of the experimental data binning could be promising. For both 
choices of the bin width the invariant mass  distribution shows an enhancement at $m_H = 276.51 \;$GeV, which corresponds to the resonance of the heavy CP-even Higgs
boson. Since we consider heavy Higgs bosons with a narrow width, a decrease of the bin width results in a difference as one can also observe in the green $20\;$GeV 
lines in the above plots. For the transverse momentum $p_T$ of the $t$-quark, we can also see  an enhancement in our model compared to the SM. 
This enhancement occurs for small $p_T$ and peaks at around $90$ GeV, which is expected by momentum conservation. Assuming the $c$-quark to be massless and that the scalar 
decays at rest, the decay particles will have the same 3-momentum $\vec{p}$, so we find
\begin{equation}
    m_H = E_H = E_t + E_c = \sqrt{|\vec{p_{t}}|^2 + m_t^2} + |\vec{p}_{c}| = \sqrt{|\vec{p}|^2 + m_t^2} + |\vec{p}|\;.
\end{equation}
Isolating $|\vec{p}|$ on the left-hand side and squaring we obtain
\begin{align}
    & \quad m_H^2 -2m_H |\vec{p}| + |\vec{p}|^2 = |\vec{p}|^2 + m_t^2  \; ,\\
    \Leftrightarrow & \quad  |\vec{p}| = \frac{m_H^2 - m_t^2}{2 m_H} \; .
\end{align}
This means that the largest possible value for the transverse momentum $p_T$ is given by
\begin{equation}
     |\vec{p}^{\text{max}}_T| = \frac{m_H^2 - m_t^2}{2 m_H} \; .
     \label{eq:maxpT}
\end{equation}
For the value of $m_H$ of this benchmark this gives a rough value of $|\vec{p}^{\text{max}}_T| \approx 84.45$ GeV, which corresponds to the observed peak in Fig.~\ref{fig:pttc_loose}. If we take into account the tagging uncertainties, which originate the shading shown in the pictures above, we can still observe a significant enhancement for both observables in both used bin widths. This reassures us that there is a lot of potential to observe such a signal in these two observables, even if a further damping of the signal originating from showering hadronization and detector effects, needs to be taken into account. 

\begin{figure}[h!]
    \centering
    \begin{subfigure}{0.47\textwidth}
        \centering
        \includegraphics[width=\textwidth]{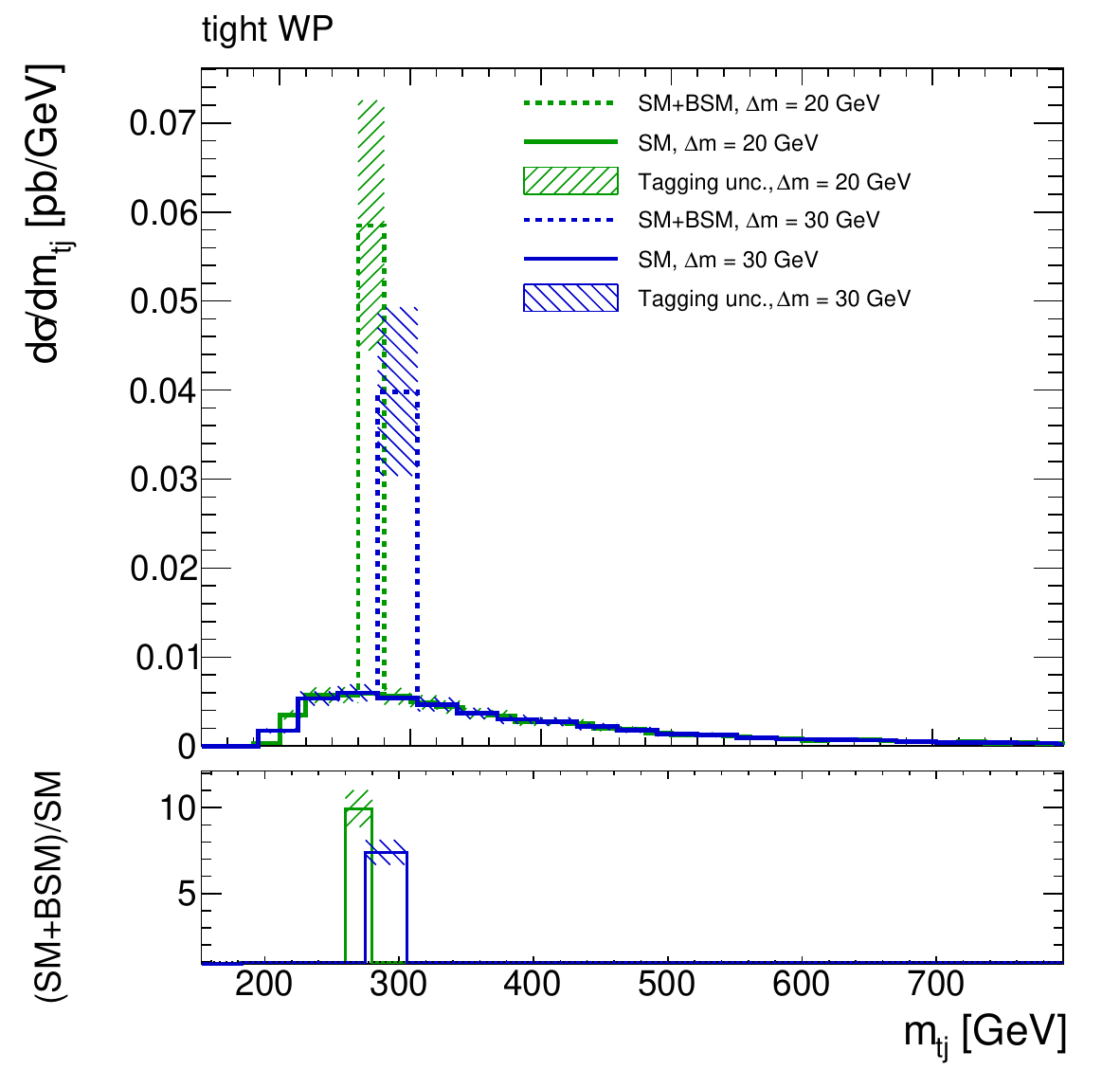}
        \caption{Differential cross section for $gg\to H\to t\bar c$ as a function of $m_{tc}$ for the loose WP. The hatched area indicates the uncertainty from $c$-tagging.}
        \label{fig:mtc_tight}
    \end{subfigure}
    \hfill
    \begin{subfigure}{0.47\textwidth}
        \centering
        \includegraphics[width=\textwidth]{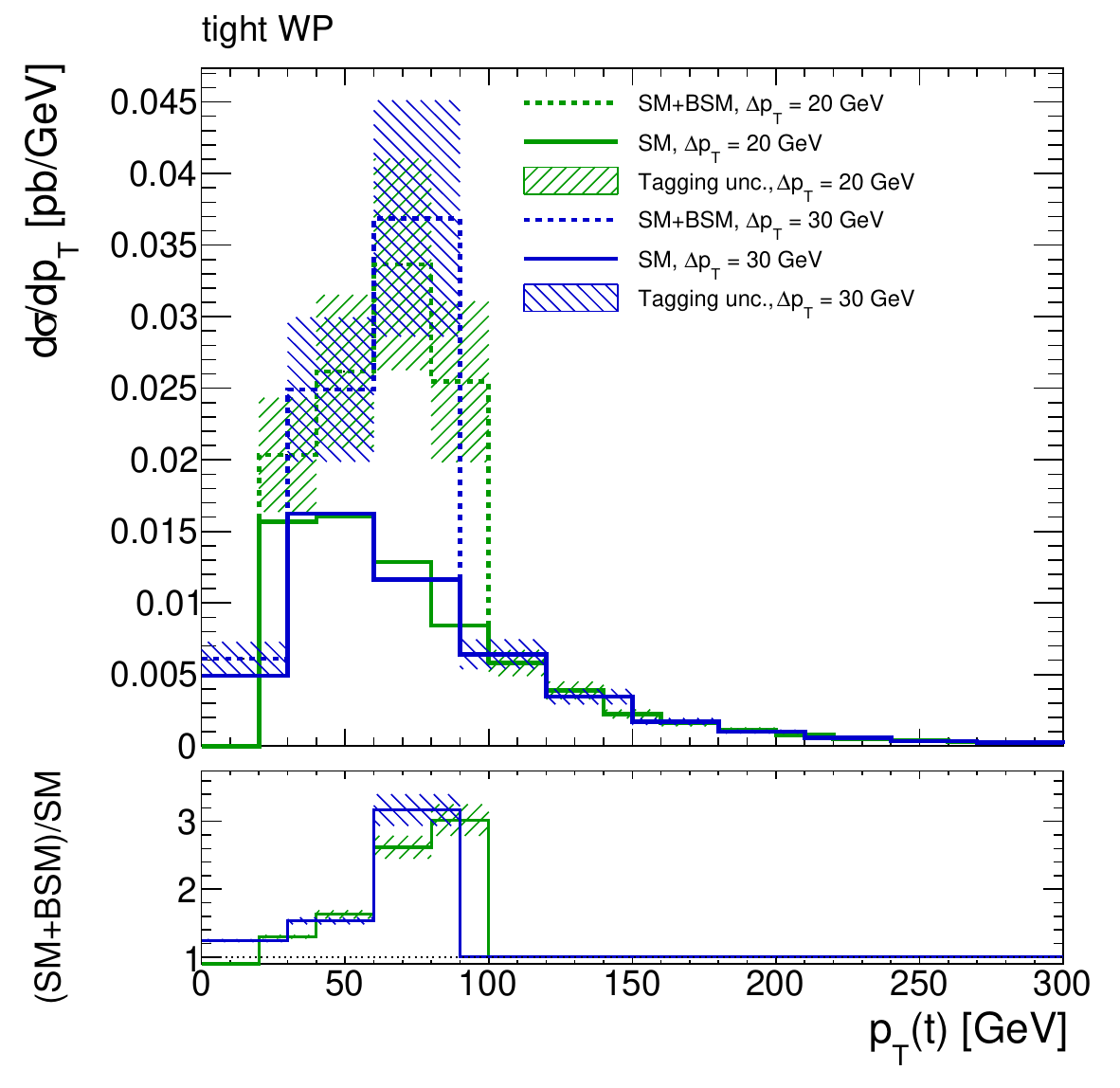}
        \caption{Differential cross section for $gg\to H\to t\bar c$ as a function of $p_T$ for the loose WP. The hatched area indicates the uncertainty from $c$-tagging.}
        \label{fig:pttc_tight}
    \end{subfigure}
    \caption{Differential cross section for BP1, tight WP. The intermediate state is a heavy CP-even scalar $H$.}
\end{figure}

For the tight WP in Fig.~\ref{fig:mtc_tight} and Fig.~\ref{fig:pttc_tight},
we can observe the same shape of distributions in $m_{tj}$ and $p_T$. The significance of the signal increases, though, since for the tight WP the enhancement factor 
compared to the SM is about  twice as large.

\begin{figure}[h!]
    \centering
    \begin{subfigure}{0.47\textwidth}
        \centering
        \includegraphics[width=\textwidth]{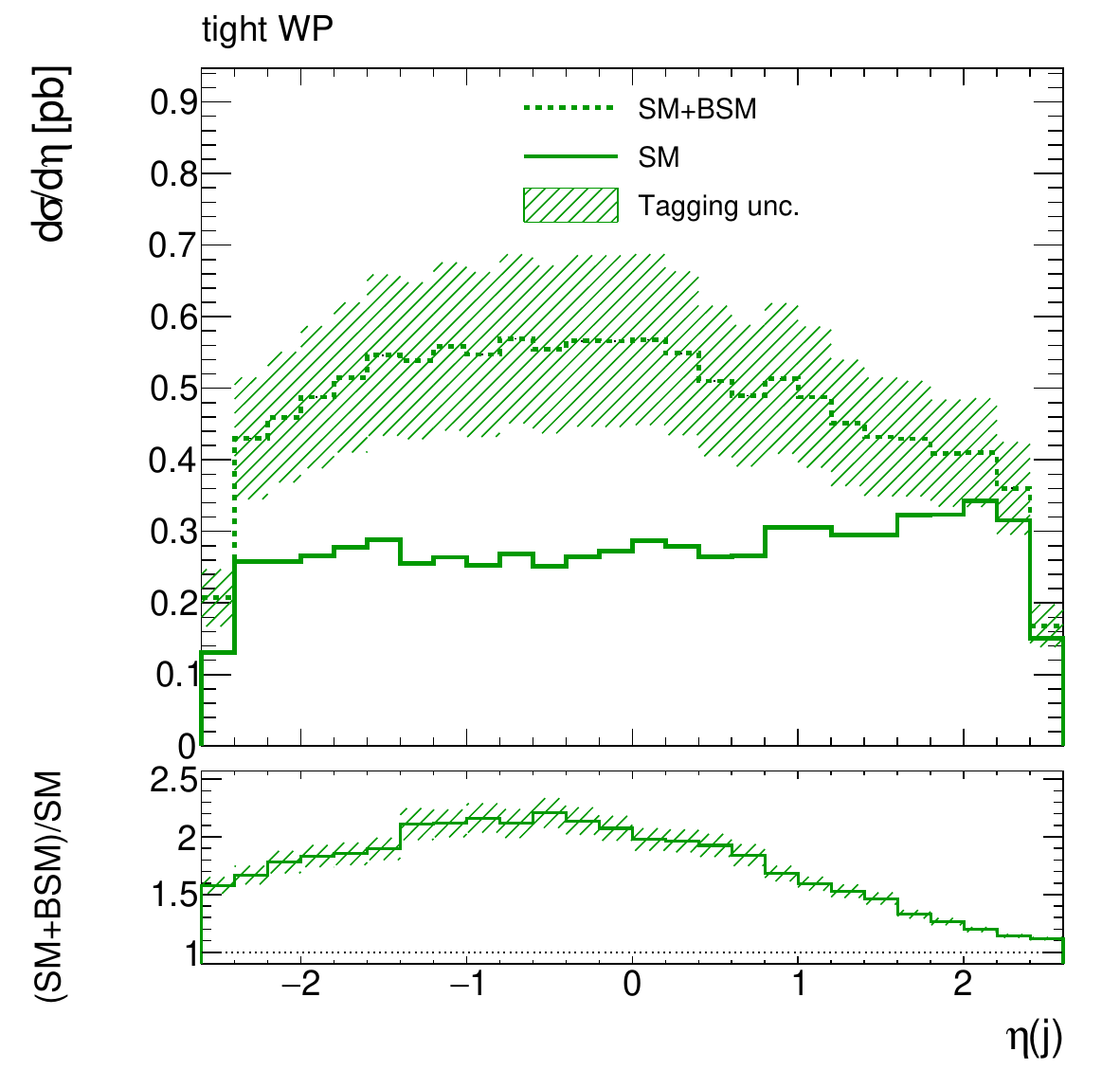}
        \caption{Differential cross section for $gg\to H\to t\bar c$ as a function of $\eta (j)$ for the tight WP.  The hatched area indicates the uncertainty from $c$-tagging.}
        \label{fig:eta_H_c_tight_noAddEff}
    \end{subfigure}
    \hfill
    \begin{subfigure}{0.47\textwidth}
        \centering
        \includegraphics[width=\textwidth]{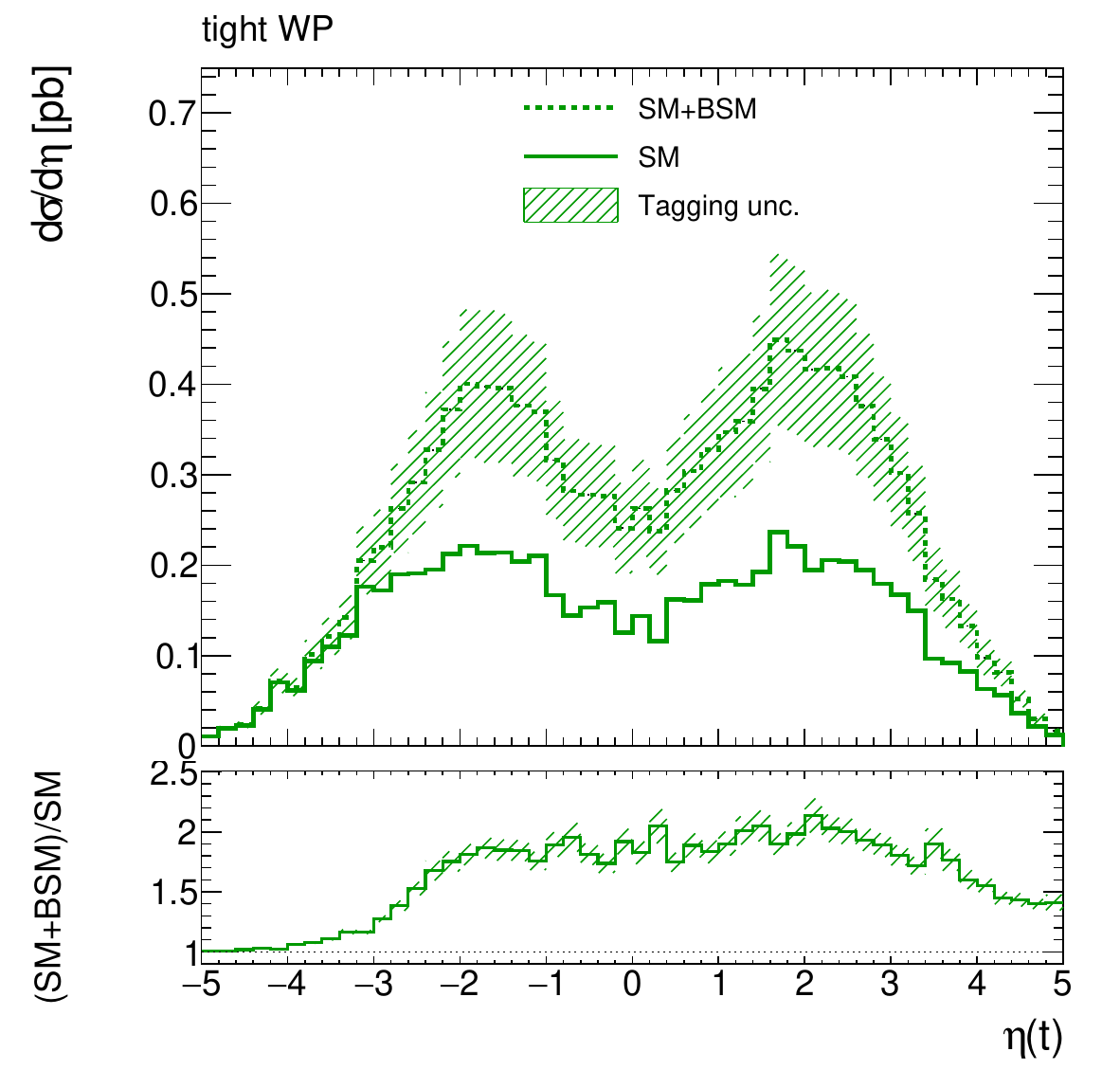}
        \caption{Differential cross section for $gg\to H\to t\bar c$ as a function of $\eta (t)$ for the tight WP.  The hatched area indicates the uncertainty from $c$-tagging.}
        \label{fig:eta_H_t_tight_noAddEff}
    \end{subfigure}
    \caption{Differential cross section for BP1, tight WP. The intermediate state is a heavy CP-even scalar $H$.}
\end{figure}

 For the sake of completeness, and to be able to describe the full kinematics of the process, let us now discuss the differential distributions with respect to the azimuthal 
 angle $\phi$ and the pseudo rapidity $\eta$. Since all the decays we are considering possess a rotational symmetry with respect to the beam axis, the cross section as a function
 of the azimuthal angle $\phi$ is expected to be uniformly distributed, which we verified in our calculations. The distribution in the pseudorapidity $\eta$ basically describes the 
 longitudinal part of the kinematics, which we have not covered so far. Since the difference between the loose and tight WP only shows up in the significance of the signal,
 and therefore on the total cross section, but not in the shape of the distributions, we only present distributions for $\eta$ in the tight WP case in what follows. 
We observe differences between the $\eta$-distributions of the jet $j$ and the top quark $t$, and therefore both of those distributions are shown in Fig.~\ref{fig:eta_H_c_tight_noAddEff} and Fig.~\ref{fig:eta_H_t_tight_noAddEff}.
We observe a general enhancement for the central values of $|\eta| \lesssim 2.5$. For the $\eta(j)$-distribution this is due to the fact that our events are restricted to 
this pseudorapidity region due to the cuts applied for pre-selection of taggable jets. For the top jets, no such cut on the pseudorapidity $\eta(t)$ is applied,
but the central values are still favored, since the distribution of the rapidity is centered, as we will explain below (this occurs especially for the FCNC signal). 
We also show in the plots the ratio of SM + BSM over SM signals, which also shows that the enhancement is largest for smaller values of $|\eta|$. This is due to the way 
the different parts of the distribution are produced. The SM background mainly consists of $tj$ originating from $t$-channel production and only barely from the $s$-channel, 
whereas the signal is a pure $s$-channel, since it comes from the decay of a heavy scalar $H$ (for an intermediate pseudoscalar $A$ the conclusion would be the same, see below). 
Let us now consider the kinematic differences between the jet $j$ and that of the top quark, beginning with the pseudorapidity of the light jet, $\eta(j)$. 
Since the structure of the propagators is given by 
\begin{equation}
    s\text{-channel} \sim \frac{1}{s - m^2} \; , \qquad t\text{-channel} \sim \frac{1}{t - m^2}\;,
\end{equation}
where, for an initial beam 4-momentum $p_1$ and the 4-momentum of $j$, we have $t = -2p_1p_j\leq 0$ (by definition) for massless particles. Therefore, small values of $|t|$ are
favored. This means that for the $t$-channel scattering in the forward direction is preferred. In general, this implies that larger values of $|\eta|$ are obtained in the $t$-channel.
However, for an $s$-channel the distribution of $\eta$ generally peaks around $\eta \approx 0$. This is due to the fact that the decays are isotropic, and hence the events are 
uniformly distributed in $\cos(\theta)$ ($\theta$ is the angle the jet $j$ makes with the beam direction). That is, we can write $\mathrm{d}N/\mathrm{d}\cos(\theta) = \text{constant}$. 
Since the relation between $\cos(\theta)$ and $\eta$ is given by $\cos(\theta) = \tanh(\eta)$ \cite{10.1093/ptep/ptac097}, we can see that
\begin{equation}
    \frac{\mathrm{d}N}{\mathrm{d}\eta} = \frac{\mathrm{d}N}{\mathrm{d}\cos(\theta)}\frac{\mathrm{d}\cos(\theta)}{\mathrm{d}\eta} \,\propto \frac{1}{\cosh^2(\eta)} \; ,
    \label{eq:PeakInEtaMassless}
\end{equation}
which peaks around $\eta \approx 0$. Thus we can understand the preference for central values of $\eta$ displayed in Fig.~\ref{fig:eta_H_c_tight_noAddEff}.

For the distribution of $\eta(t)$ similar arguments apply, with the difference that we have a massive particle from the SM background and the additional $s$-channel signal. This 
requires a more careful treatment of the fact that the pseudorapidity $\eta$ is plotted in the lab frame. For a boost in longitudinal direction the rapidity $y$ is used, since the rapidities of the particle and the boost simply add up. For a massless particle $\eta$ and $y$ coincide, whereas for massive particles the relation 
\begin{equation}
    \sinh(\eta) = \frac{\sqrt{m^2 + p^2_T}}{p_T}\sinh(y) \equiv \frac{m_T}{p_T}\sinh(y) \;,
\end{equation}
holds. Therefore, the distribution of the events with respect to $\eta$ is given by
\begin{align}
    \frac{\mathrm{d}N}{\mathrm{d}\eta} &= \frac{\mathrm{d}N}{\mathrm{d}y}\frac{\mathrm{d}y}{\mathrm{d}\eta} = \frac{p_T \cosh(\eta)}{m_T \cosh(y)} \frac{\mathrm{d}N}{\mathrm{d}y} = \frac{p_T \cosh(\eta)}{m_T \sqrt{1+\sinh^2(y)}} \frac{\mathrm{d}N}{\mathrm{d}y} \\
    &=  \frac{p_T \cosh(\eta)}{\sqrt{m^2_T + m^2_T\left[ \frac{p^2_T}{m^2_T} \sinh^2(\eta) \right]}} \frac{\mathrm{d}N}{\mathrm{d}y} = \frac{p_T \cosh(\eta)}{\sqrt{\left(m^2 + p^2_T \right) + p^2_T \sinh^2(\eta) }} \frac{\mathrm{d}N}{\mathrm{d}y} \\
    &= \frac{p_T \cosh(\eta)}{\sqrt{m^2 + p^2_T \cosh^2(\eta) }} \frac{\mathrm{d}N}{\mathrm{d}y} \equiv J(\eta, p_T) \frac{\mathrm{d}N}{\mathrm{d}y} \; .
    \label{eq:PeakInEtaMass}
\end{align}
Note that $\mathrm{d}N/\mathrm{d}y$ is a function in principle determined by the PDFs used. However, since we assume that the colliding particles are identical and have the same energy, this implies
that $\mathrm{d}N/\mathrm{d}y$ is independent of the sign of $y$ and hence symmetric around $y=0$. Additionally, it is statistically favored that the partial momenta of the colliding partons are 
roughly equal, since the PDFs are suppressed for large momentum fractions, so $\mathrm{d}N/\mathrm{d}y$ should also have a maximum at $y=0$. With this information, we can also give an explanation 
for the two maxima observed in Fig.~\ref{fig:eta_H_t_tight_noAddEff}. Due to the additional factor in Eq.~(\ref{eq:PeakInEtaMass}), the distribution of $\eta(t)$ is suppressed 
at $\eta=0$ for both signal and SM background. This is because $J(\eta,p_T)$ possesses a minimum $p_T/m_T < 1$ at $\eta = 0$ for any $p_T$, and increases monotonically with $|\eta|$
towards unity. Together with the decrease of $\mathrm{d}N/\mathrm{d}y$ for large $|y|$, this leads to the two maxima observed.

\begin{figure}[h!]
    \centering
    \begin{subfigure}{0.47\textwidth}
        \centering
        \includegraphics[width=\textwidth]{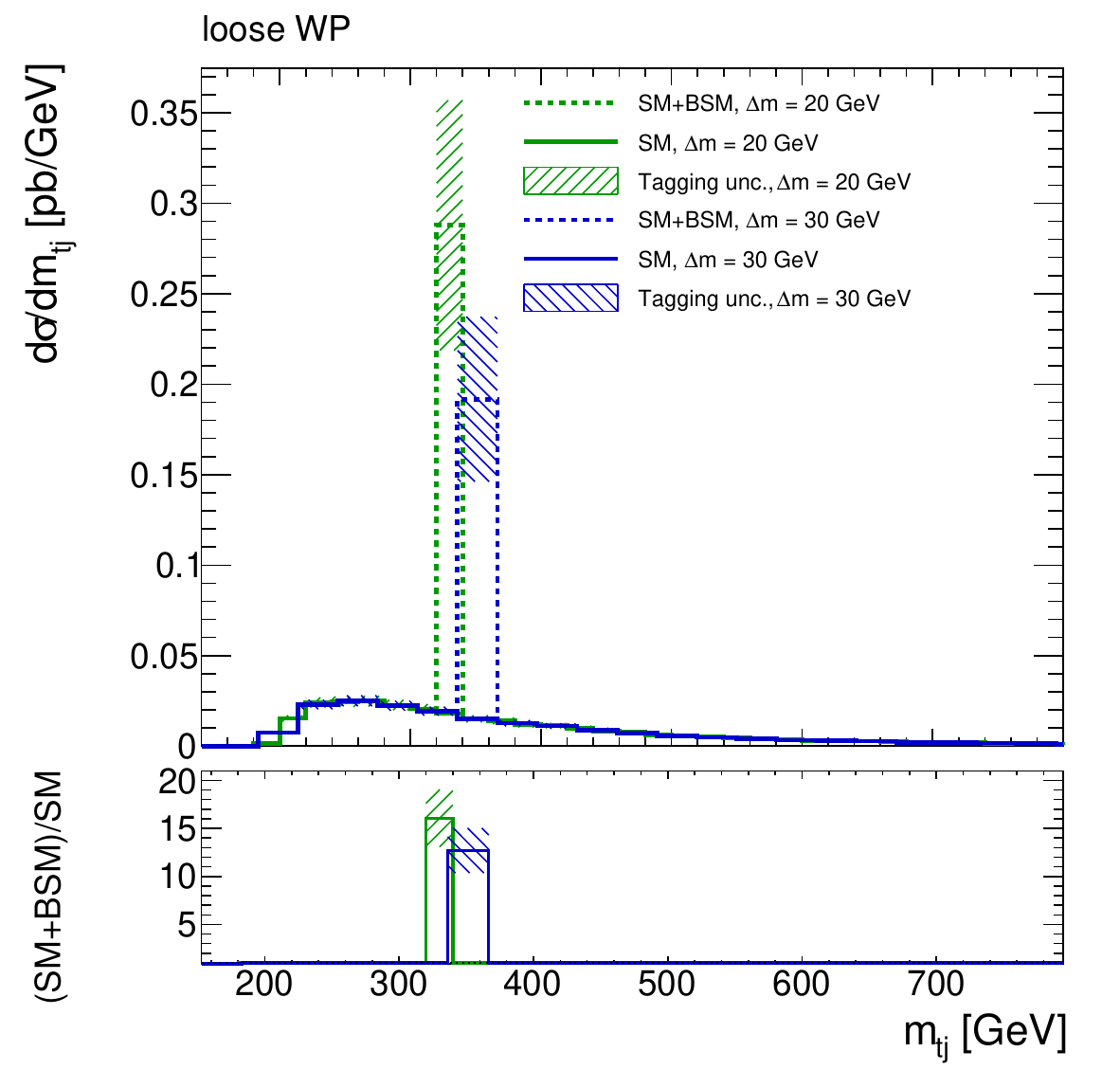}
        \caption{Differential cross section for $gg\to A\to t\bar c$ as a function of $m_{tc}$ for the loose WP.  The hatched area indicates the uncertainty from $c$-tagging.}
        \label{fig:mtc_A_loose}
    \end{subfigure}
    \hfill
    \begin{subfigure}{0.47\textwidth}
        \centering
        \includegraphics[width=\textwidth]{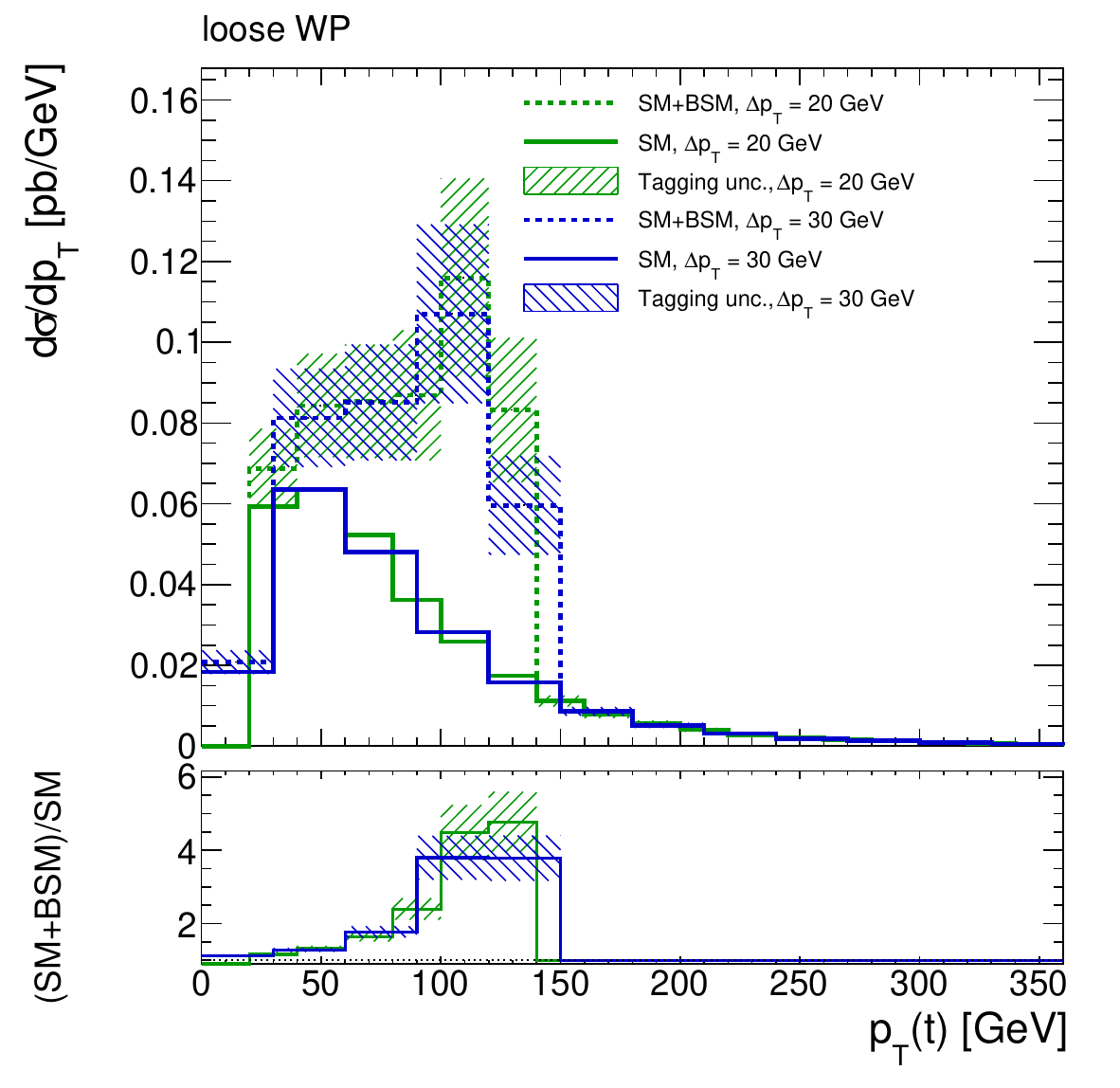}
        \caption{Differential cross section for $gg\to A\to t\bar c$ as a function of $p_T$ for the loose WP. The hatched area indicates the uncertainty from $c$-tagging.}
        \label{fig:pttc_A_loose}
    \end{subfigure}
    \caption{Differential cross section for BP2, loose WP. The intermediate state is a heavy CP-odd pseudoscalar $A$.}
\end{figure}

The same analysis of the parton-level differential cross sections can be done for BP2 where we have the pseudoscalar Higgs boson $A$ as the intermediate particle for the FCNC final
state $tc$.  Again we show results for both loose and tight WP with bin widths of $20$ GeV and $30$ GeV. In Fig.~\ref{fig:mtc_A_loose} and Fig~\ref{fig:pttc_A_loose} the differential cross sections
with respect to the invariant mass and transverse momentum are shown for BP2 for the two different binnings considered.
Notice how the enhancement in the invariant mass distribution is even larger for both choices of the bin width. This is due to the fact, that in the 2HDM in general, 
the cross section for producing a 
CP-odd scalar in gluon fusion is larger than the corresponding cross section for the production of a CP-even scalar particle, as already stated above. Again we 
observe that the resonance is visible for the exact 
mass $m_A=336.36$~GeV of BP2. The $p_T$ is enhanced slightly below the value of $p^{\text{max}}_T \approx 123.95$ GeV, which is obtained by replacing 
$m_H$ by $m_A$ in Eq.~(\ref{eq:maxpT}).

\begin{figure}[h!]
    \centering
    \begin{subfigure}{0.47\textwidth}
        \centering
        \includegraphics[width=\textwidth]{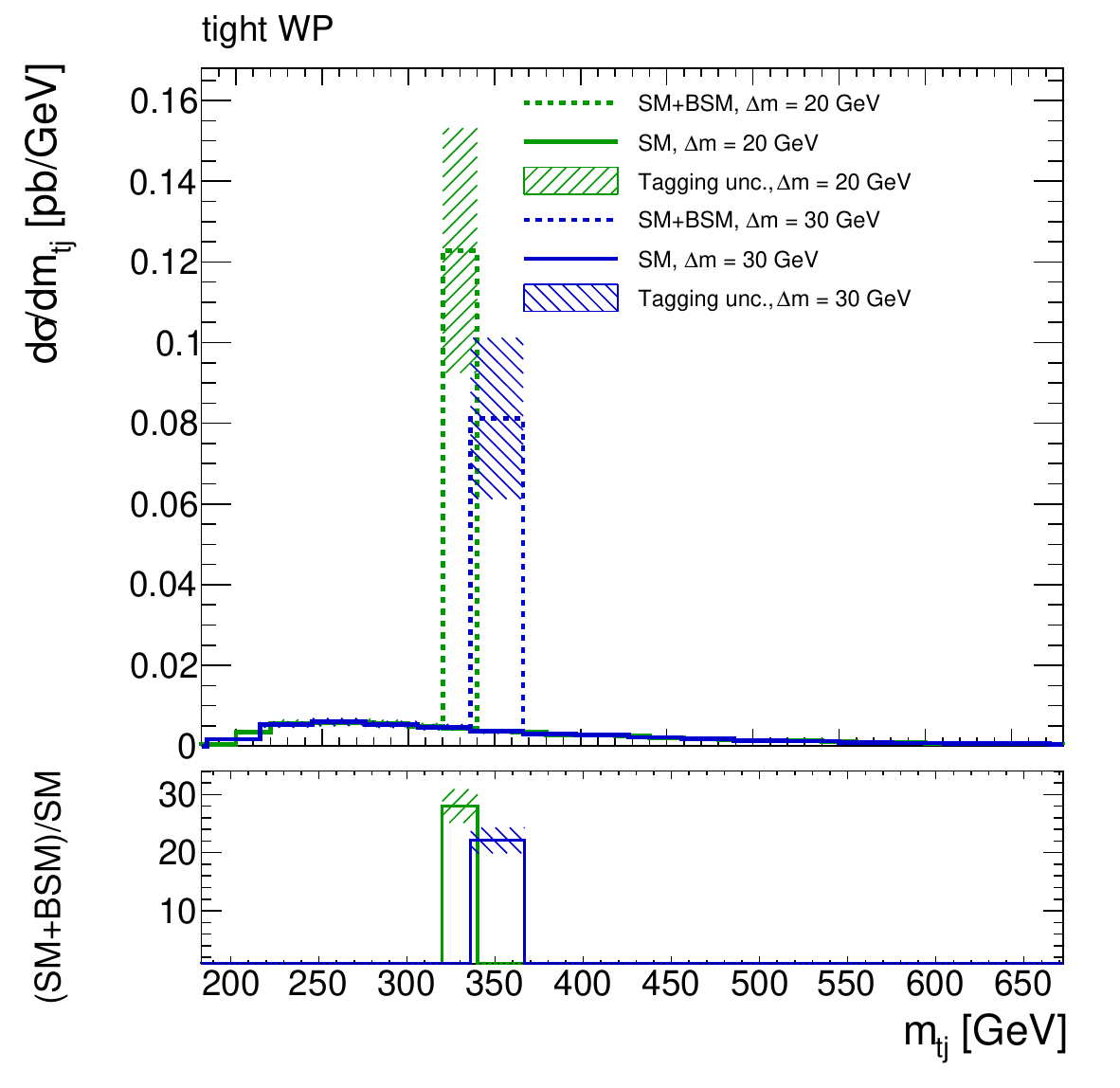}
        \caption{Differential cross section for $gg\to A\to t\bar c$ as a function of $m_{tc}$ for the tight WP.  The hatched area indicates the uncertainty from $c$-tagging.}
        \label{fig:mtc_A_tight}
    \end{subfigure}
    \hfill
    \begin{subfigure}{0.47\textwidth}
        \centering
        \includegraphics[width=\textwidth]{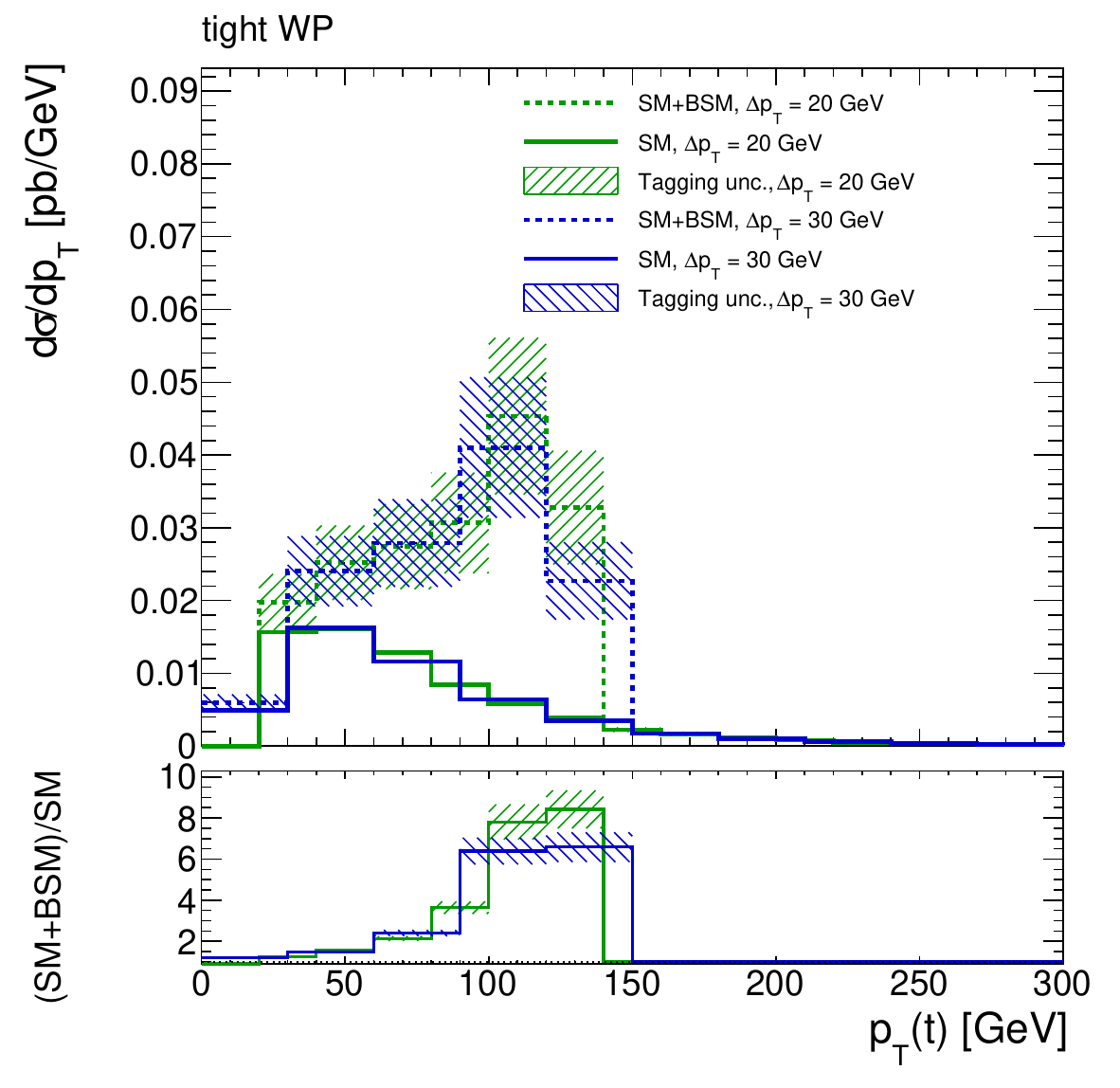}
        \caption{Differential cross section for $gg\to A\to t\bar c$ as a function of $p_T$ for the tight WP. The hatched area indicates the uncertainty from $c$-tagging.}
        \label{fig:pttc_A_tight}
    \end{subfigure}
    \caption{Differential cross section for BP2, tight WP. The intermediate state is a heavy CP-odd pseudoscalar $A$.}
\end{figure}

\begin{figure}[t!]
    \centering
    \begin{subfigure}{0.47\textwidth}
        \centering
        \includegraphics[width=\textwidth]{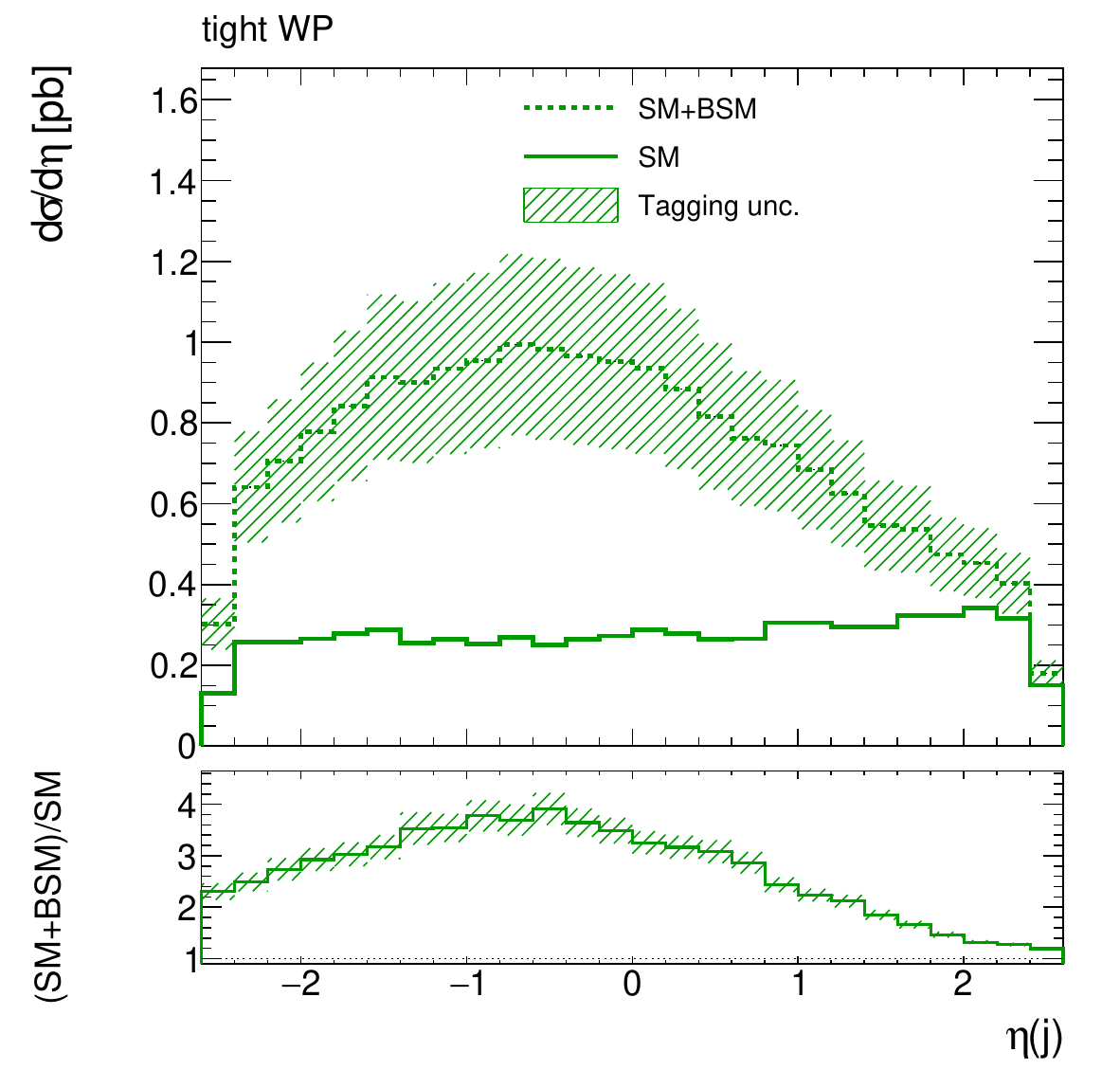}
        \caption{Differential cross section for $gg\to A\to t\bar c$ as a function of $\eta (j)$ for the tight WP.  The hatched area indicates the uncertainty from $c$-tagging.}
        \label{fig:eta_A_c_tight_noAddEff}
    \end{subfigure}
    \hfill
    \begin{subfigure}{0.47\textwidth}
        \centering
        \includegraphics[width=\textwidth]{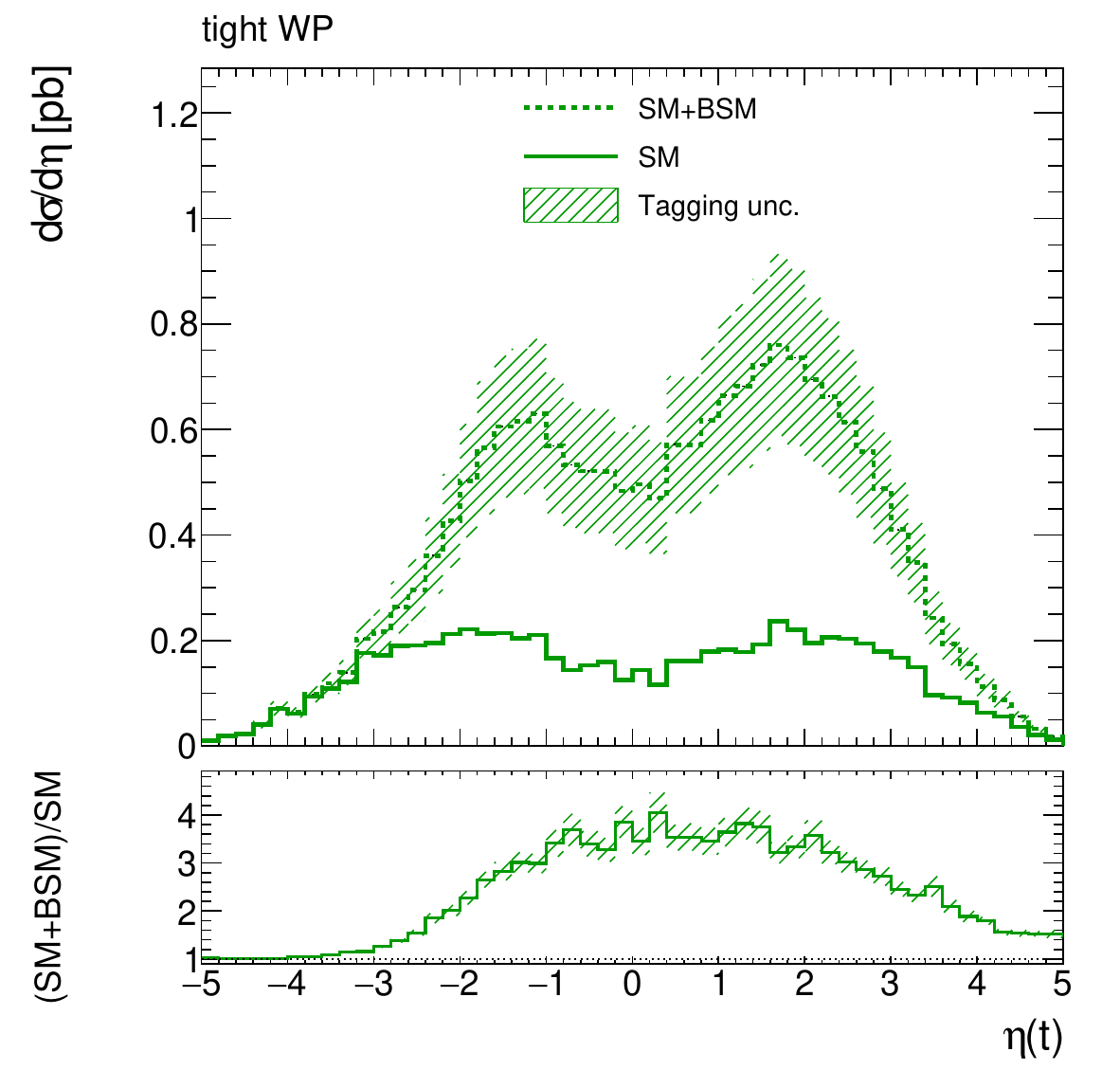}
        \caption{Differential cross section for $gg\to A\to t\bar c$ as a function of $\eta (t)$ for the tight WP.  The hatched area indicates the uncertainty from $c$-tagging.}
        \label{fig:eta_A_t_tight_noAddEff}
    \end{subfigure}
    \caption{Differential cross section for BP2, tight WP. The intermediate state is a heavy CP-odd pseudoscalar $A$.}
\end{figure}

Repeating the analysis for the tight WP, we  again observe a larger enhancement, as can be seen in Fig.~\ref{fig:mtc_A_tight} and Fig.~\ref{fig:pttc_A_tight}.
Moreover, we analysed the distributions of $\eta(j)$ and $\eta(t)$ given in Fig.~\ref{fig:eta_A_c_tight_noAddEff} and Fig.~\ref{fig:eta_A_t_tight_noAddEff}.
Here we can observe a similar behavior to the case for the CP-even heavy Higgs boson $H$. Again,  the size of the additional contribution from the $A$ production and 
FCNC decay seems promising to observe a signal in the real detector, or at least motivates searches in the final state considered.

The simulations for the different benchmark points therefore show that for the CP-conserving 2HDM with FCNC in the up sector it is possible to have resonances in the distribution of a single 
$t$-quark and a non-$b$-jet final state. This, should motivate a search for these resonances in flavor-changing final states like $t \bar c$. We showed that significant enhancements can occur in 
different observables at parton-level, which raises the possibility that this should also be possible in a real detector. Moreover, we also showed that an improvement on the efficiency of $c$-tagging 
and the resolution of different observables of the final states considered can be beneficial to obtain more significant results and discover more narrow resonances, further excluding parts of 
the parameter space. However, it should be reminded that we chose BPs corresponding to maximal values of cross section times FCNC branching ratios, for both intermediate $A$ and $H$. Hence,  
Figs.~\ref{fig:mtc_loose}-\ref{fig:pttc_A_tight} are a maximal scenario, and for the remainder of the parameter space the FCNC signal would not be as visible as shown ,for instance, in
Fig.~\ref{fig:mtc_A_tight}, even at parton level. On the other hand, the benchmark points chosen originate from a random scan of the parameter space, so there is always the possibility that 
there are other parameter points with an even higher significance.

\subsection{From Parton to Detector Level}

In the previous section, we already have taken into account $c$-tagging and the corresponding uncertainties of that process, mostly  
through misidentification of jets.  Here, we will focus on all the other parts that are missing to get a result that is roughly comparable 
to an experimental result.  Since this procedure is intended to provide an estimate of the expected sensitivity rather than a full detector-level 
analysis, we only propagate the uncertainties associated with the $c$-tagging efficiencies. We begin with the Gaussian smearing of the momenta of jets, 
which is typically parametrized by the jet energy resolution (JER)~\cite{2021},
\begin{equation}
    \frac{\sigma(p_T)}{p_T} = \frac{N}{p_T} \oplus \frac{S}{\sqrt{p_T}} \oplus C \; .
    \label{eq:JER}
\end{equation}
The different terms are the noise contributions $N$, originating from electronics or pile-up, the stochastic fluctuations $S$ in the shower development and the constant term $C$, which reflects 
miscalibration or dead material in detectors, for instance. The $\oplus$ denotes that the different terms are added in quadrature. Since $C$ does not depend on $\sqrt{s}$ or the pile-up, we assume that we
can take the measured value of $C = 0.030$ from the 8 TeV measurement \cite{2020}. Additionally, $C$ is the least important parameter for $p_T$ uncertainties in most of the considered range. 
From the values for the JER given in the abstract of reference \cite{2021}, we can obtain $N \approx 2.635$ and $S \approx 0.887$.

Before the detector smearing of the jets, we have to take into account showering and hadronization effects. The reason for applying these effects before is the fact
that the jets will shower and hadronize 
before they reach the detector. They induce not just a multiplicative change in $p_T$, but rather a shift in its value, and therefore the shape of the $p_T$
distribution is changed. For the showering, we 
follow the methods used in \cite{Buckley_2011,Dasgupta_2008,Dasgupta_2015}, simplified to a single-emission form. These methods are used to calculate the loss 
of energy originating from final-state radiation 
(FSR) out of the jet cone. They additionally take into account the fact that these losses of energy are not equally distributed over all jets -- indeed, a few 
jets have larger losses but most jets only have 
small losses of energy. In the end, this results in a mean energy loss of about $5\%$. Note that, in principle, there is also initial-state radiation (ISR). 
This enters numerically via the rescaling of the cross section to NNLO, but the kinematic effects, that would originate from an additional jet, will be neglected in this estimation. 
As for the hadronization of the quarks, this is taken into account by shifting the transverse momentum $p_T$ with a constant value of 
$0.5\,\mathrm{GeV}/R = 1.25\,$GeV for a jet radius $R = 0.4$,
following Eq.~(4.1) of \cite{Dasgupta_2008}. Energy losses due to neutrinos are small and also known for $b$-jets originating from the decay 
of a top-quark. They are roughly canceled in the ratio (SM+BSM)/SM,
since the $b$-jets are there for all the processes, and the overall effect would be smaller than 0.1\% of the total jet energy in the end.

Since we have a top quark in the final state, we also need to ``smear" its energy distribution. For the sake of simplicity we do this by applying a Gaussian smearing such that the resolution of 
$m_{tj}$ is $12\%$, which refers to the value for a $t \bar t$ system at $400$ GeV with one leptonically decaying $t$-quark \cite{Aad_2026}.
 
 After taking into account the smearing and shifting of different distributions, we also estimate the loss of events occurring when transitioning from a parton-level 
 simulation to one where the detector is taken into account. This efficiency can be estimated from the Run 2 luminosity $\mathcal{L}=140.1\;\text{fb}^{-1}$,
 and the corresponding cross section for the $tq$ final state, $\sigma (pp\to tq) = 137$ pb \cite{2024}. This would lead to roughly 19 million events, but in the signal region 
 considered in this reference, there are only $169000$ events, which yields an efficiency of
\begin{equation}
    \epsilon_{\text{ATLAS}} \approx 0.0088 \; .
\end{equation}
This efficiency also contains the case where $j$ is not reconstructed as a jet, i.e. $p_T < 30\;$GeV or $|\eta|\geq 4.5$, either from the beginning or after 
the effects discussed above. These criteria are tested for every jet candidate such that in the end only $j$ that are jets are considered. In order to avoid double
counting, this acceptance is divided out of $\epsilon_\text{ATLAS}$ in the code beforehand. 
Finally, we also include an estimate for the different backgrounds, such as $t \bar t$ or $tW$. The backgrounds considered are listed in Tab.~6 of \cite{2024},
with the number of events (post-fit) for each of them. Assuming that these backgrounds have the same behavior as the SM processes, we can calculate a scaling 
factor from the numbers in this table. With this factor of $f = 814000/169000 \approx 4.82$, we scale up our SM contribution. 

\begin{figure}[h!]
    \centering
    \begin{subfigure}{0.47\textwidth}
        \centering
        \includegraphics[width=\textwidth]{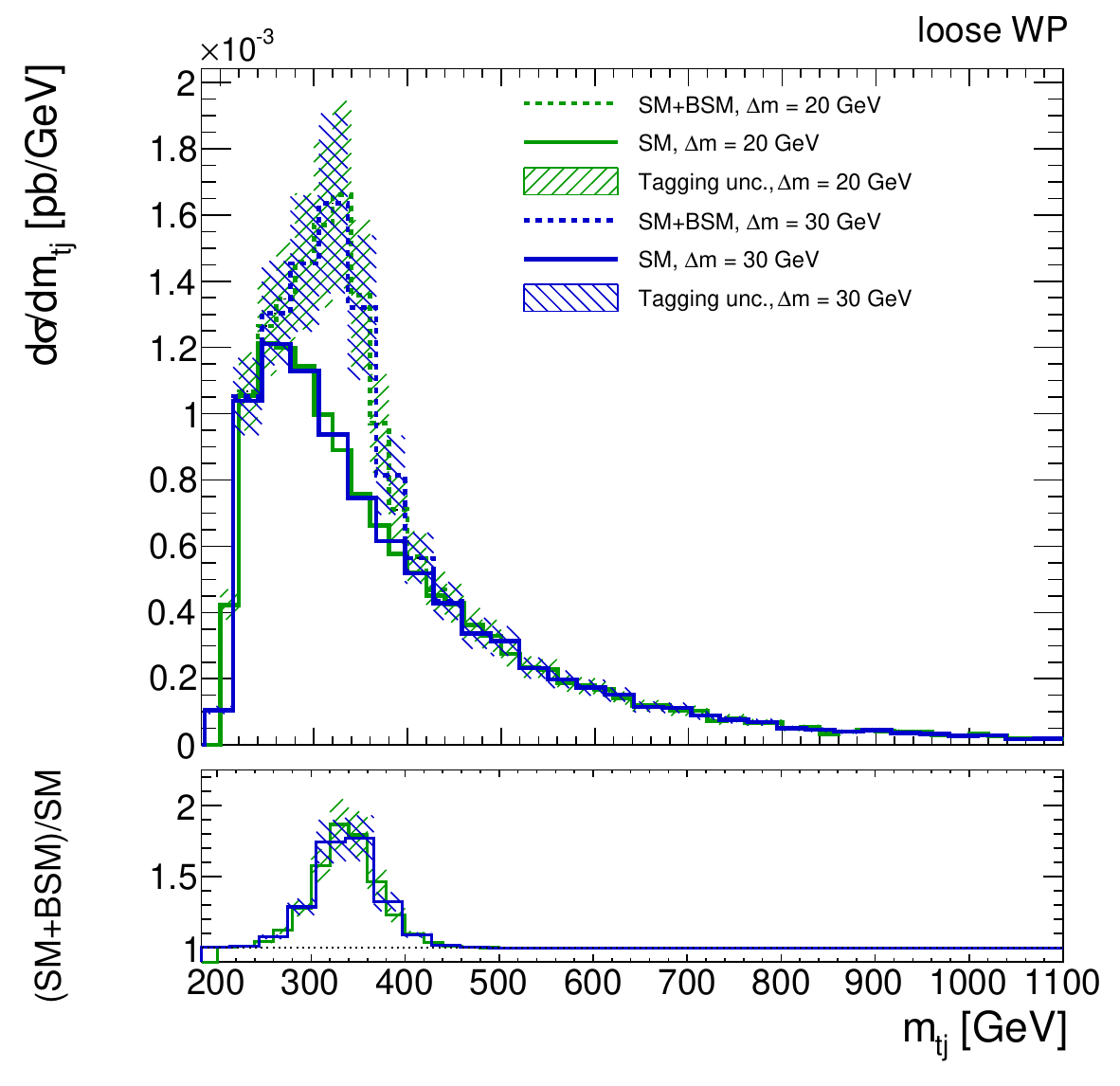}
        \caption{Differential cross section for $gg\to A\to t\bar c$ as a function of $m_{tj}$ for the loose WP. The hatched area indicates the uncertainty from $c$-tagging.}
        \label{fig:Expmtj_loose}
    \end{subfigure}
    \hfill
    \begin{subfigure}{0.47\textwidth}
        \centering
        \includegraphics[width=\textwidth]{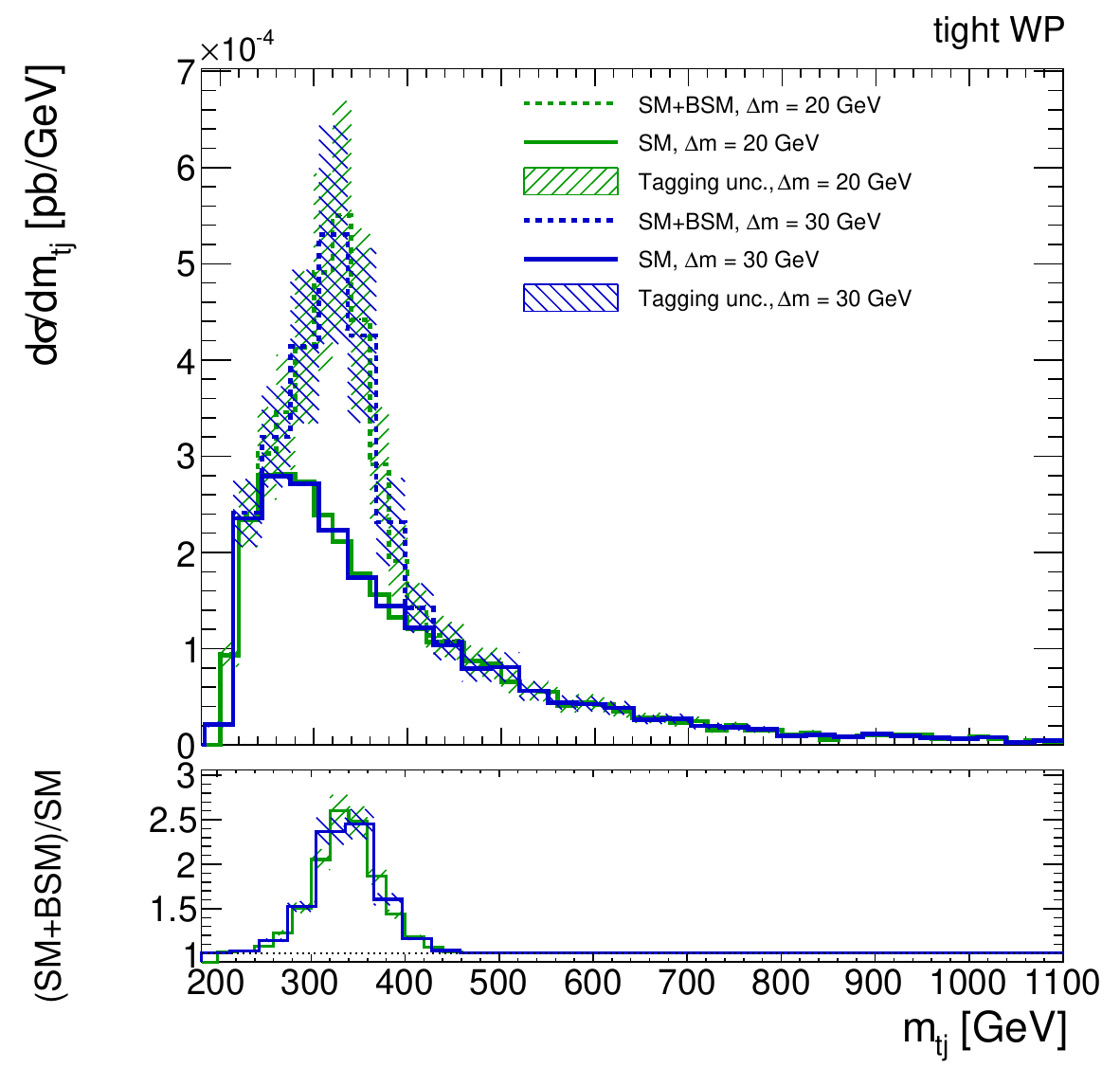}
        \caption{Differential cross section for $gg\to A\to t\bar c$ as a function of $m_{tj}$ for the tight WP. The hatched area indicates the uncertainty from $c$-tagging.}
        \label{fig:Expmtj_tight}
    \end{subfigure}
    \caption{Differential cross section for BP2, with $A$ as an intermediate state. Showering and hadronization, detector and background effects estimates taken into account.}
\end{figure}

Given the rough estimations above, we plot the invariant mass $m_{tj}$ of the $t$-quark and the jet with an intermediate pseudoscalar for the loose and tight WPs in Figs.~\ref{fig:Expmtj_loose} and \ref{fig:Expmtj_tight}.
These plots should be compared with those of Figs.~\ref{fig:mtc_A_loose} and~\ref{fig:mtc_A_tight}.
As can be observed, the resonant peak is strongly damped compared to the parton level distributions. Nonetheless, the rough estimate we performed 
still shows that a sizable contribution in the invariant mass spectrum is present, which in principle can be visible experimentally for both shown bin widths.

In order to close this section let us explicitly list what was done in this and the previous subsections and which assumptions we made starting 
from the parton level distributions. These are listed in Tab.~\ref{tab:Assumptions}.
\begin{table}
    \centering
    \begin{minipage}[t]{0.49\textwidth}
    \centering
    \resizebox{\linewidth}{!}{%
    \begin{tabular}[t]{lcl}
         \hline\hline
         Procedure/Assumption & Included & Implementation \\
         \hline\hline
         $c$-tagging efficiency & \ding{51} & as in previous subsection \\
         $c$-tagging uncertainty & \ding{51} & as in previous subsection \\
         \hline
         Out-of-cone FSR & \ding{51} & single emission \\
         Hadronisation correction & \ding{51} & constant shift of $1.25\,$GeV \\
         JER & \ding{51} & Gaussian smearing \\
         Top momentum resolution & \ding{51} & Gaussian smearing ($12\,\%$ in $m_{tj}$) \\
         Flavour-dependent jet response & \ding{55} & neglected \\
         JES/JER uncertainty & \ding{55} & neglected \\
         Pile-up & \ding{55} & only via $N$ (c.f. Eq.~\ref{eq:JER}) \\
         ISR / additional jets & \ding{55} & neglected \\
         Full detector simulation & \ding{55} & smearing and shifts \\
         \hline\hline
    \end{tabular}}
    \end{minipage}%
    \hfill
    \begin{minipage}[t]{0.49\textwidth}
    \centering
    \resizebox{\linewidth}{!}{%
    \begin{tabular}[t]{lcl}
         \hline\hline
         Procedure/Assumption & Included & Implementation \\
         \hline\hline
         Tagging acceptance & \ding{51} & as in previous subsection \\
         Charge-conjugate process ($\bar t c$) & \ding{55} & not considered \\
         \hline
         Jet acceptance & \ding{51} & $p_T > 30\,$GeV, $|\eta| < 4.5$ \\
         Selection efficiency & \ding{51} & $\epsilon_\text{ATLAS}$ \\
         Top decay & \ding{55} & contained in $\epsilon_\text{ATLAS}$ \\
         \hline
         Additional backgrounds & \ding{51} & scaling factor $f$ \\
         Simulated background samples & \ding{55} & replaced by $f$ \\
         Background normalisation unc. & \ding{55} & neglected \\
         Theory uncertainties & \ding{55} & neglected \\
         Mass window cut & \ding{55} & not applied \\
         Multivariate analysis & \ding{55} & not applied \\
         \hline\hline
    \end{tabular}}
    \end{minipage}
    \caption{Procedures and assumptions of a realistic analysis and the way it is implemented in this analysis.}
    \label{tab:Assumptions}
\end{table}
As pointed out in the beginning of this subsection, we made several simplifications and assumptions in our further analysis, instead of simulating showering, 
hadronization and detector effects as well as all backgrounds with a MC simulator, which is beyond the scope of this work. Hence, the final plots should be 
understood as an estimate of what one would observe in a real experiment.

\section{Conclusions}
\label{sec:conclusion}

In this paper we analysed a 2HDM with FCNCs in the up-quark sector.
There are substantial experimental results on FCNCs in the down-quark sector (such as $B$ and $K$ meson mass differences,
for instance) but the possibility of up-sector FCNCs, in particular those involving the top quark, are much less constrained. 
This raises the possibility of new and interesting discovery channels for new scalar particles, such as a heavy CP-even state,
$H$, or a pseudoscalar $A$, decaying to a top and a $u$ or $c$ quark. This final state would appear as a resonance, potentially
giving a clear signal above the expected SM QCD backgrounds. Within the 2HDM we considered, the couplings of $H$/$A$ to down quarks,
gauge bosons or leptons can be ``tuned" to suppress many decay channels, such that the FCNC decays $H,A \to t\bar{c} + c\bar{t}$
become the dominant ones. An interesting possbility then arises: if the scalar/pseudoscalar masses lie between the top mass and twice its value, 
it is possible to find regions of the parameter space of the model for which the FCNC branching ratios are close to 100\% 
and the gluon fusion production cross sections of $H$ or $A$ are substantially enhanced. The Yukawa couplings necessary for these enhancements
of branching ratios and production cross section are entirely allowed by the several experimental and theoretical constraints 
that the model must satisfy. In particular, limits stemming from the non-observation of FCNC decays of the form $t\to hc$ or $t\to hu$
are easily satisfied close to the alignment limit, wherein the $h$ scalar of the 2HDM, with mass of 125 GeV, behaves very much like the SM Higgs.
And in this limit the top Yukawa couplings $\rho_{tt}$, $\rho_{tc}$ and $\rho_{ct}$, described in Section~\ref{sec:Model}, are not
strongly constrained, even by bounds in observables like $b\to s \gamma$ or $B$-$\bar{B}$ mixing. 

With this interesting possibility allowed by the model we performed a large parameter space scan, complying with a host of bounds: Higgs precision data 
and limits from LHC searches for extra scalars, using \texttt{HiggsTools}; bounds on the scalar sector, such as unitarity, boundedness from below and 
minimum stability, verified with \texttt{ScannerS}; and bounds on the flavour sector, such as the aforementioned limits from FCNC top decays, 
$b\to s \gamma$ and $B$-$\bar{B}$ mixing, which we computed ourselves. The resulting parameter scan was then used to plot signal rates
for several final states of the neutral intermediate particles $A$ and $H$, from which we extracted benchmark points, dictated by a criterium 
of maximal values for $\sigma(gg\to A,H) \mathrm{BR}(A,H\to tc)$, for which we proceeded to analyse differential cross sections. We showed that 
substantial enhancements over top + charm production in the SM are possible within the 2HDM we chose, with clear signals being shown in 
the cross sections as functions of the invariant mass of the dijet system of a top and charm quark, or in the top transverse momentum distribution.
The significance of these signals will depend severely on experimental details such as the binning achievable at the LHC for both the dijet invariant mass 
and the transverse momentum; crucially, and obviously, the results will be greatly enhanced the larger the efficiency of $c$-tagging algorithms is.
This indeed is a possible takeaway from our work:  another compelling reason to further develop these algorithms, as they would bring great 
clarity to the analysis of these possible decay channels. We endeavoured to estimate other experimental uncertainties, such as detector effects
leading the jet misidentification and energy misestimation; hadronization and jet smearing; and background relevance. A complete study considering all
backgrounds was performed in~\cite{Altunkaynak_2015}, which also analysed very thoroughly the possibility of FCNC decays of heavy scalars/pseudoscalars.
Our work distinguishes from that reference in that we undertook a more thorough scan of the model's parameter space, having included non-zero values for
the $\lambda_6$ and $\lambda_7$ couplings and considering no special mass relations between the extra scalars of the model (the authors of~\cite{Altunkaynak_2015}
imposed the restriction $m_H = m_A = m_{H^\pm}$ to more easily comply with electroweak precision constraints). We also included larger intervals for 
the several Yukawa couplings of the model and a full scan of $\cos(\beta-\alpha)$, instead of only two values for this variable. 
Last but not least we considered the most recent bounds from the Higgs and other experimental data. A full dedicated study of these benchmarks, with more detail than the estimates we performed of detector and event reconstruction
uncertainties, is therefore desired, and something we urge our experimental colleagues to consider. 

Of course, our strategy of picking two benchmarks for which the signal rates $\sigma(gg\to A,H) \mathrm{BR}(A,H\to tc)$ have maximal values may be criticised as
too optimistic, but our purpose with this work is to motivate our experimental colleagues to look into this potential, and highly unusual, search channel for
extra particles. Within this model, it is entirely possible that the FCNC decays of $A$ or $H$ are the dominant decay channels for these particles, with other
decays highly suppressed. These particles may therefore be impossible to discover in the usual search channels, namely $ZZ$, $WW$, $hh$ (for $H$), $Zh$ (for $A$),
$b\bar{b}$ and $\tau^+\tau^-$ (for both). Even decays to top pairs might be impossible to observe if these particles have masses lower than $2m_t$. But
if they are heavier than about the top mass, FCNC decays to a single top plus another up-type quark become relevant, and may be dominant, with 
the added exciting possibility of enhanced production cross sections. Complimentary decays of these particles, to 
$\gamma\gamma$, for instance, could also become relevant, since other channels are suppressed.
Non-observation of this signal at the LHC can therefore be used to impose constraints on 
the FCNC Yukawa couplings and help exclude portions of the parameter space of the 2HDM herein considered.

\subsection*{Acknowledgments:} 

We thank our colleagues Wei-Shu Hou and Mohamed Krab for useful discussions. 
PMF is supported by \textit{Funda\c c\~ao para a Ci\^encia e a Tecnologia} under contract
UIDP/00618/2025, UIDB/00618/2025  and through the PRR (Recovery and Resilience
Plan), within the scope of the investment “RE-C06-i06 - Science Plus Capacity Building”, measure 
``RE-C06-i06.m02 - Reinforcement of financing for International Partnerships in Science,
Technology and Innovation of the PRR”, under the project with the reference 2024.03328.CERN.
M.M. and M.S. acknowledge the financial support by BMFTR under grant agreement 05H24VKB.

\appendix

\section{Potential Parameters}
\label{sec:potp}

Due to the fact that we keep $\lambda_6 \neq 0 \neq \lambda_7$, the calculation of the potential parameters in Eq.~(\ref{eq:pot}) has to be 
modified~\cite{Gunion:2002zf} when compared to the usual 
expressions with $\lambda_6 = \lambda_7 = 0$. Below we list the different potential parameters as a function of the inputs in 
Eq.~(\ref{eq:inputParams}):
\ba
\lambda_1 &=& \frac{1}{2}\Bigg[
   -3\lambda_6 t_\beta
   + \lambda_7 t_\beta^3
   + \frac{m_h^2+m_H^2+(m_H^2-m_h^2)c_{2\alpha}}
          {v^2 c_\beta^2}
   - \frac{2m_{12}^2 t_\beta}
          {v^2 c_\beta^2}
\Bigg], \\[1ex]
\lambda_2 &=& \frac{1}{2}\Bigg[
   -(\lambda_6+3\lambda_7)\frac{c_\beta}{s_\beta}
   + \frac{m_h^2+m_H^2+(m_h^2-m_H^2)c_{2\alpha}}
          {v^2 s_\beta^2}
   + \frac{(-2m_{12}^2+v^2\lambda_6)c_\beta}
          {v^2 s_\beta^3}
\Bigg], \\[1ex]
\lambda_3 &=& -\frac{
   4m_{12}^2
   + v^2(\lambda_6+\lambda_7)
   - 5v^2(\lambda_6-\lambda_7)c_{2\beta}
   + 2(m_h^2-m_H^2)s_{2\alpha}
   - 4m_{H^\pm}^2 s_{2\beta}}
   {4v^2 s_\beta c_\beta}, \\[1ex]
\lambda_4 &=& \frac{
   2m_A^2
   - 4m_{H^\pm}^2
   - v^2\lambda_6\frac{c_\beta}{s_\beta}
   + \frac{2m_{12}^2}{s_\beta c_\beta}
   - v^2\lambda_7 t_\beta}
   {2v^2}, \\[1ex]
\lambda_5 &=& -\frac{\lambda_6}{2}\frac{c_\beta}{s_\beta}
   + \frac{-m_A^2+\dfrac{m_{12}^2}{s_\beta c_\beta}}{v^2}
   - \frac{\lambda_7}{2}t_\beta .
\ea
We use the abbreviations $s_x \equiv \sin{(x)}, c_x \equiv \cos{(x)}$ and $ t_x \equiv \tan{(x)}$. For $\lambda_6 = \lambda_7 = 0$ these expressions 
coincide with those given in \cite{Branco:2011iw}. The minimum conditions are given by \cite{Branco:2011iw}
\ba
    m_{11}^2 &=
m_{12}^2 t_\beta
-\frac{v^2}{2}
\left(
\lambda_1 c_\beta^2
+\lambda_{345}s_\beta^2
\right)
-\frac{v^2}{2}
\left(
3\lambda_6 c_\beta s_\beta
+\lambda_7\frac{s_\beta^3}{c_\beta}
\right),\\[1ex]
m_{22}^2 &=
m_{12}^2 \frac{1}{t_\beta}
-\frac{v^2}{2}
\left(
\lambda_2 s_\beta^2
+\lambda_{345}c_\beta^2
\right)
-\frac{v^2}{2}
\left(
3\lambda_7 c_\beta s_\beta
+\lambda_6\frac{c_\beta^3}{s_\beta}
\right),
\ea
where $\lambda_{345} \equiv \lambda_3 + \lambda_4 + \lambda_5$ and it is already assumed that all parameters are real.

\section{Trilinear Scalar Couplings}

For the sake of completeness, the different trilinear couplings that are used within this work are given in this subsection. The SM-like Higgs boson is 
denoted as $h$, the CP-even heavy scalar as $H$, the CP-odd pseudocalar as $A$ and the charged Higgs boson will be denoted as $H^{\pm}$. Using the 
abbreviations for $s_x, c_x, t_x$ and $\lambda_{345}$ as in the previous appendix, the trilinear scalar couplings read
\begin{align}
\lambda_{hH^+H^-}
&=
v \Bigg[
c_\alpha \Big(
\lambda_7 c_\beta^3
+ (\lambda_2-\lambda_4-\lambda_5)c_\beta^2 s_\beta
+ (\lambda_6-2\lambda_7)c_\beta s_\beta^2
+ \lambda_3 s_\beta^3
\Big)
\nonumber \\
&\qquad
- s_\alpha \Big(
\lambda_3 c_\beta^3
+ (-2\lambda_6+\lambda_7)c_\beta^2 s_\beta
+ (\lambda_1-\lambda_4-\lambda_5)c_\beta s_\beta^2
+ \lambda_5 s_\beta^3
\Big)
\Bigg],
\\[1ex]
\lambda_{HH^+H^-}
&=
v \Bigg[
 s_\alpha \Big(
\lambda_7 c_\beta^3
+ (\lambda_2-\lambda_4-\lambda_5)c_\beta^2 s_\beta
+ (\lambda_6-2\lambda_7)c_\beta s_\beta^2
+ \lambda_3 s_\beta^3
\Big)
\nonumber \\
&\qquad
+ c_\alpha \Big(
\lambda_3 c_\beta^3
+ (-2\lambda_6+\lambda_7)c_\beta^2 s_\beta
+ (\lambda_1-\lambda_4-\lambda_5)c_\beta s_\beta^2
+ \lambda_5 s_\beta^3
\Big)
\Bigg],
\\[1ex]
\lambda_{hhh}
&=
3 v \Big[
 c_\alpha^3(\lambda_7 c_\beta + \lambda_2 s_\beta)
- c_\alpha s_\alpha^2(3\lambda_6 c_\beta + (\lambda_3+\lambda_4+\lambda_5)s_\beta)
\nonumber \\
&\qquad
- s_\alpha^3(\lambda_1 c_\beta + \lambda_6 s_\beta)
+ c_\alpha^2 s_\alpha((\lambda_3+\lambda_4+\lambda_5)c_\beta + 3\lambda_7 s_\beta)
\Big],
\\[1ex]
\lambda_{Hhh}
&=
\frac{v}{4}
\Big[ -3\cos(3\alpha)
\Big(
\cos\beta\,(\lambda_1-\lambda_{345})
+\sin\beta\,(\lambda_6-3\lambda_7)
\Big)
\nonumber\\
&\qquad+\cos\alpha
\Big(
\cos\beta\,(3\lambda_1+\lambda_{345})
+3\sin\beta\,(\lambda_6+\lambda_7)
\Big)
\nonumber\\
&\qquad+3\sin(3\alpha)
\Big(
\sin\beta\,(\lambda_2-\lambda_{345})
+\cos\beta\,(\lambda_7-3\lambda_6)
\Big)
\nonumber\\
&\qquad+\sin\alpha
\Big(
\sin\beta\,(3\lambda_2+\lambda_{345})
+3\cos\beta\,(\lambda_6+\lambda_7)
\Big)
\Big],
\\[1ex]
\lambda_{HHh}
&=
\frac{v}{4}
\Big[-3\sin(3\alpha)
\Big(
\cos\beta\,(\lambda_1-\lambda_{345})
+\sin\beta\,(\lambda_6-3\lambda_7)
\Big)
\nonumber\\
&\qquad-\sin\alpha
\Big(
\cos\beta\,(3\lambda_1+\lambda_{345})
+3\sin\beta\,(\lambda_6+\lambda_7)
\Big)
\nonumber\\
&\qquad+3\cos(3\alpha)
\Big(
\sin\beta\,(\lambda_{345}-\lambda_2)
+\cos\beta\,(3\lambda_6-\lambda_7)
\Big)
\nonumber\\
&\qquad+\cos\alpha
\Big(
\sin\beta\,(3\lambda_2+\lambda_{345})
+3\cos\beta\,(\lambda_6+\lambda_7)
\Big)
\Big],
\\[1ex]
\lambda_{AAh}
&=
 v \Bigg[
 c_\alpha \Big(
\lambda_7 c_\beta^3
+ (\lambda_2-2\lambda_5)c_\beta^2 s_\beta
+ (\lambda_6-2\lambda_7)c_\beta s_\beta^2
+ (\lambda_3+\lambda_4-\lambda_5)s_\beta^3
\Big)
\nonumber \\
&\qquad
- s_\alpha \Big(
(\lambda_3+\lambda_4-\lambda_5)c_\beta^3
+ (-2\lambda_6+\lambda_7)c_\beta^2 s_\beta
+ (\lambda_1-2\lambda_5)c_\beta s_\beta^2
+ \lambda_6 s_\beta^3
\Big)
\Bigg],
\\[1ex]
\lambda_{AAH}
&=
v \Bigg[
 s_\alpha \Big(
\lambda_7 c_\beta^3
+ (\lambda_2-2\lambda_5)c_\beta^2 s_\beta
+ (\lambda_6-2\lambda_7)c_\beta s_\beta^2
+ (\lambda_3+\lambda_4-\lambda_5)s_\beta^3
\Big)
\nonumber \\
&\qquad
+ c_\alpha \Big(
(\lambda_3+\lambda_4-\lambda_5)c_\beta^3
+ (-2\lambda_6+\lambda_7)c_\beta^2 s_\beta
+ (\lambda_1-2\lambda_5)c_\beta s_\beta^2
+ \lambda_6 s_\beta^3
\Big)
\Bigg].
\end{align}

\section{Integral Formulae}
\label{app:IntegralFormulae}

In this subsection we list the integrals used in the calculation of Sec.~\ref{sec:constraints}.
\ba
I_3(x) &=
\begin{cases}
\dfrac{1}{6}, & x = 0, \\[6pt]
\dfrac{x^2 - 5x - 2}{12(x-1)^3}
+ \dfrac{x\ln(x)}{2(x-1)^4}, & x \neq 0,
\end{cases}
\\[12pt]
I_4(x) &=
\begin{cases}
0, & x = 0, \\[6pt]
\dfrac{x-3}{2(x-1)^2}
+ \dfrac{\ln(x)}{(x-1)^3}, & x \neq 0,
\end{cases}
\\[12pt]
I_5(x) &=
\begin{cases}
\dfrac{7}{36}, & x = 0, \\[6pt]
\dfrac{8x^2 + 5x - 7}{36(x-1)^3}
+ \dfrac{(2x-3x^2)\ln(x)}{6(x-1)^4}, & x \neq 0,
\end{cases}
\\[12pt]
I_6(x) &=
\begin{cases}
0, & x = 0, \\[6pt]
\dfrac{5x-3}{6(x-1)^2}
+ \dfrac{(2-3x)\ln(x)}{3(x-1)^3}, & x \neq 0.
\end{cases}
\ea

\section{Cross-Checks for the $b\to s \gamma$ Constraint}
\label{app:EnomotoFormula}

In order to cross-check our results for the $b\to s \gamma$ constraint, we compared our approach with the formulae from~\cite{Enomoto:2015wbn}: 
since their calculation, as it is implemented, does not consider the $c$ quarks inside the loops, we first investigate the validity of different 
parameter regions for the approach of~\cite{Enomoto:2015wbn}~\footnote{Ref.~\cite{Enomoto:2015wbn} also does not include the contributions to
$b\to s \gamma$ from the FCNC interactions of the neutral scalars, which we have verified to be much smaller than the contributions from the
charged scalars.}. From Eqs.~(\ref{eq:C7p})-(\ref{eq:dC8}), we can estimate the importance of the charm quark
in a flavor-changing model by calculating the ratio of the $c$-loop contribution over the $t$-loop one for each of the different integrals. Since we only 
have FCNCs in the up-type sector, we only have to consider ratios where $L^C_{\alpha j}$ are considered. The global prefactor of 
$-v^2/(4V^*_{ts}V^{\phantom*}_{tb}m^2_{H^{\pm}})$ will always cancel in this ratio. As an example, consider the $I_3$-contribution in $\Delta C_8$, 
to cover the most complex case. Using $x_q= m^2_q/m^2_{H^+}$ we find
\ba
    R_{I_3} &=& \frac{L^C_{cs} L^C_{cb} I_3 \left( x_c \right)}{L^C_{ts} L^C_{tb} I_3 \left( x_t \right)}
    \nonumber \\
    &=& \frac{\left( \rho_{cc} V_{cs} + \rho_{tc} V_{ts} \right) \left( \rho_{cc} V_{cb} + \rho_{tc} V_{tb} \right) I_3\left( x_c \right)}{\left( \rho_{ct} V_{cs} + \rho_{tt} V_{ts} \right) \left( \rho_{ct} V_{cb} + \rho_{tt} V_{tb} \right) I_3\left( x_t \right)}
    \nonumber \\ 
    &\approx& \frac{\rho_{cc}  \rho_{tc}  I_3\left( x_c \right)}{ \rho_{ct}   \rho_{tt}  I_3\left( x_t \right)} \; ,
\ea
where we used the approximation of the off-diagonal elements
of the CKM matrix being much smaller than the diagonal ones. Starting from this ratio, we can formulate a condition that quantifies the importance of the $c$-loop. For a negligible contribution, this ratio needs to be much smaller than one, so we find in this case
\ba
    \left| \frac{\rho_{cc}\rho_{tc}}{\rho_{tt}\rho_{ct}} \right| \ll \frac{I_3(x_t)}{I_3(x_c)} .
    \label{eq:valc}
\ea
If this condition is not fulfilled, this does not necessarily mean that a formula neglecting the $c$-loop is invalid, but the similarity of the results cannot be guaranteed. The cases of the other integrals are analogue. Note that the $u$-loop is not present since we artificially set its FCNC coupling to zero.

The $b\to s \gamma$ formula from \cite{Enomoto:2015wbn} is evaluated at the renormalization scale $\mu_t = 160$ GeV at NLO. It is expressed as a 
function of the Wilson coefficients $C_7$ and $C_8$, such that
\begin{align}
  & \delta {\rm BR}(b\to s\gamma)  = 10^{-4} \times \left( \frac{r_V^{\,}}{0.9626_{\,}} \right) \text{Re}
 \Bigg [
 -8.100\, \mathcal C_7^\text{LO} -2.509\, \mathcal C_8^\text{LO} +2.767\, \mathcal C_7^\text{LO} \mathcal C_8^{\text{LO}*}  \notag \\
 & \hspace{6em}  + 5.348 \left|\mathcal C_7^\text{LO} \right|^2 +0.890\, \left|\mathcal C_8^\text{LO}\right|^2 -0.085\, \mathcal C_7^\text{NLO} -0.025\, \mathcal C_8^\text{NLO}  \\
 & \hspace{6em}  +0.095\, \mathcal C_7^\text{LO} \mathcal C_7^\text{NLO*} +0.008\, \mathcal C_8^\text{LO} \mathcal C_8^\text{NLO*}
    +0.028\, \left( \mathcal C_7^\text{LO} \mathcal C_8^\text{NLO*} +\mathcal C_7^\text{NLO} \mathcal C_8^\text{LO*} \right)
 \Bigg] \,, \notag
 \label{Eq:bsgammaTHDM}
\end{align}
with 
\begin{align}
 r_V \equiv \left| \frac{V_{ts}^*V_{tb}}{V_{cb}} \right|^2\simeq  0.964\,.
\end{align}
For the 2HDM the expressions for $\mathcal{C}_i^{\rm LO}$ and $\mathcal{C}_i^{\rm NLO}$ (i=7, 8) are 
\ba
\vspace{0.3cm}
 \mathcal C_i^\text{LO} &=& \tfrac13 \Tilde{\xi}^A_u \Tilde{\xi}^{A \dagger}_u   \, G_1^i (y_{H^\pm}^t) + \Tilde{\xi}^{A \dagger}_u \,
 \xi^{A}_d \, G_2^i (y_{H^\pm}^t) \,,
 \\  
\vspace{0.3cm}
 \mathcal C_i^\text{NLO} &=&  \tilde \xi^A_u \tilde \xi^{A \dagger}_u \, C_1^i (y_{H^\pm}^t) + \tilde \xi^{A \dagger}_u \,\xi^{A}_d \, C_2^i (y_{H^\pm}^t) +  \nonumber \\ && \Bigl[ \tilde \xi^A_u \tilde \xi^{A \dagger}_u D_1^i (y_{H^\pm}^t)  +
 \tilde \xi^{A  \dagger}_u \,\xi^{A}_d D_2^i (y_{H^\pm}^t) \Bigr] \ln \frac{\mu_t^2}{m_{H^\pm}^2} \,, \phantom{xxxxxx}
\ea
depending on the variable $y_{H^\pm}^t \equiv m_t^2/m_{H^\pm}^2$ and on the
loop functions $G_a^i$, and $C_a^i$ which may be found in
Appendix 5.1 of~\cite{Enomoto:2015wbn}. $\tilde \xi^A_u$ and $\tilde \xi^{A \dagger}_u$ are defined in Eq.~\ref{eq:ModXiA} since they differ from the 
$\xi^A$ ``coupling modifiers" of the Yukawa interactions of the pseudoscalar $A$, defined in Eq.~(2.6) of~\cite{Enomoto:2015wbn}. These coefficients
also contribute to the $H^\pm ff'$-interactions. For a given fermion $f$ the interaction with the pseudoscalar Higgs boson $A$ may be written as
\be
 \mathcal{L} \,=\, \frac{m_f}{v}\,i\,\xi^A_f \,A\,\bar{f} \,P_R\,f\; + \; \text{h.c.} \; .
\ee
We will only be interested in the contributions to $b\rightarrow s \gamma$ from the third generation.
Since the focus of this paper will be on the FCNCs in the top sector, the $\rho$-matrices of the down-quark and leptonic sector are understood to be
diagonal. Comparing the above equation with Eq.~\eqref{eq:Arho}, we then obtain, for the $\xi$ coupling modifiers, the
following expressions:
\be
\xi^A_{d}\,=\,-\,\frac{v}{\sqrt{2}}\frac{\rho_{bb}}{m_b} \;\;\; , \;\;\; 
\xi^A_{l}\,=\,\frac{v}{\sqrt{2}}\frac{\rho_{\tau \tau}}{m_{\tau}}\,.
\ee
For the non-diagonal top sector, the $\xi^A$ no longer coincide with the coefficients $\Tilde{\xi}^A_u$ used in the calculation of the $H^\pm$-interactions. These factors can be written as (cf. Eq.~(7) of \cite{Altunkaynak_2015})
\be
  \tilde{\xi}^A_u \equiv \frac{v}{\sqrt{2} m_t} \left( \rho_{tt}^* + \frac{V_{cb}\rho_{ct}^*}{V_{tb}} \right) \; , \qquad \tilde{\xi}^{A \dagger}_u \equiv \frac{v}{\sqrt{2} m_t} \left( \rho_{tt} + \frac{V_{cs}^*\rho_{ct}^*}{V_{ts}^*} \right) \; .
  \label{eq:ModXiA}
\ee
Note that due to the off-diagonal nature of $\tilde \xi^A_u$, the quantities used here are not only conjugated but the CKM-matrix off-diagonal 
elements must also be taken into account. However, in our model the $\rho$-matrices are real and hence the complex conjugation can be dropped. 
Given these formula we indeed found agreement between our formulae for the $b \rightarrow s \gamma $ constraint and the calculation of~\cite{Enomoto:2015wbn},
for all of our points which satisfy the condition of Eq.~\eqref{eq:valc} (which, recall, is the region of validity of the approximations 
of~\cite{Enomoto:2015wbn}).

\printbibliography

\end{document}